\documentclass[preprint, superscriptaddress,amsmath, nofootinbib]{revtex4-1}

\pdfoutput=1
\usepackage{array}[=2016-10-06]
\usepackage{dcolumn}% Align table columns on decimal point
\usepackage{bm}% bold math
\usepackage{graphicx}% Include figure files
\usepackage{amssymb,amsmath}
\usepackage{multirow}
\usepackage{units,changes}
\usepackage{color,url}
\usepackage{tabu}
\usepackage[colorlinks=true,urlcolor=blue,anchorcolor=blue
,citecolor=blue,filecolor=blue,linkcolor=blue,menucolor=blue
,linktocpage=true,pdfproducer=medialab,pdfa=true]{hyperref}
\usepackage{colordvi}
\usepackage{subcaption}
\def\beqa{\begin{eqnarray}}
\def\eeqa{\end{eqnarray}}

\usepackage{soul}
\usepackage{slashed}
\usepackage{multirow}
\usepackage{amsmath,booktabs}
\usepackage{tabularx}  % 支持 tabularx 环境和 X 列
\usepackage[a4paper,margin=1.6cm]{geometry}
\usepackage{makecell}

\begin{document}
%\preprint{CPTNP-2026-xxx}

\title{Probing up‑flavoured portal dark QCD at the energy and intensity frontiers}
\def\slash#1{#1\!\!\!/}

\author{Chih-Ting Lu}
\email{ctlu@njnu.edu.cn}
\affiliation{Department of Physics and Institute of Theoretical Physics, Nanjing Normal University, Nanjing, 210023, P. R. China}
\affiliation{Nanjing Key Laboratory of Particle Physics and Astrophysics, Nanjing, 210023, China}

\author{Hanxin Shen}
\email{241002031@njnu.edu.cn}
\affiliation{Department of Physics and Institute of Theoretical Physics, Nanjing Normal University, Nanjing, 210023, P. R. China}

\begin{abstract}

A confining dark sector motivated by asymmetric dark matter can
give rise to rich collider and flavour phenomenology through a
heavy scalar mediator. In this work, we investigate a QCD-like
dark sector coupled to right-handed up-type quarks, considering
both unflavoured and flavoured scenarios. The flavour structure
of the portal governs not only the production of dark quarks
but also the decay modes and lifetime hierarchies of dark pions,
leading to distinct long-lived particle signatures.
We reinterpret existing searches for emerging jets and displaced
showers in the CMS muon system at the LHC and investigate the
prospects of dedicated far detectors. We further develop semivisible emerging jet (SVEJ) search strategies at the high-luminosity LHC (HL-LHC), distinguishing
event topologies with and without top quarks. 
For mediator pair production in flavoured benchmarks, the projected mediator 
mass reach extends to approximately $2.1~\mathrm{TeV}$ for SVEJ searches under the adopted background assumptions and $2.2~\mathrm{TeV}$ for far
detectors under idealized background-free conditions.
We also examine the constraints from
$D^0$--$\bar{D}^0$ mixing, assess the sensitivity of rare
$B$-meson decays, and explore exotic top quark decays as an
additional production mechanism for dark showers.
We find that the relative sensitivity of these probes depends
strongly on the portal flavour structure, with charm mixing
providing stringent constraints on up-charm flavour violation.
Our results highlight the complementarity of searches at the
energy and intensity frontiers in probing the flavour structure
of confining dark sectors. 

\end{abstract}

\maketitle

\newpage 
\section{Introduction}

% \begin{itemize} 
% \item Briefly introduce the dark matter and matter-antimatter asymmetry issues and review their current status.
% \item Mention why the t-channel scalar mediator dark QCD as an asymmetric dark matter model can simultaneously explain both dark matter and matter-antimatter asymmetry issues. 
% \item Why do we specifically explore the up-flavoured portal dark QCD in this work? 
% \item Briefly mention that we will consider long-lived dark pions in the tracker system, CMS muon system, and far detectors at the energy frontier and a few flavour physics observations at the intensity frontier.   
% \end{itemize}

% The remainder of this paper is organized as follows. In Sec.~\ref{sec:model}, we introduce the up‑flavoured portal dark QCD model and several benchmark scenarios that illustrate its structure. Section~\ref{sec:lhc} presents a sensitivity study for various dark shower signatures at the LHC and in far detectors, considering different flavoured dark sector structures. Other constraints from relevant flavour physics observables are discussed in Sec.~\ref{sec:constraint}. Finally, we summarize our findings in Sec.~\ref{sec:conclusion}. 

The nature of dark matter (DM) and the origin of the matter--antimatter
asymmetry of the Universe remain two of the most pressing open
questions in particle physics and cosmology. The Standard Model (SM)
cannot account for the observed baryon asymmetry, and the particle
nature of DM is unknown. Planck measurements show that the cold DM
energy density is about five times the baryonic energy
density~\cite{Planck:2018vyg}. In the conventional Weakly Interacting Massive Particles (WIMP) picture~\cite{Zurek:2013wia,Arcadi:2024ukq}, the DM
abundance is set by freeze-out and the baryon abundance by an unrelated
mechanism, so the similar magnitudes of the two densities appear
coincidental. The continued absence of conclusive WIMP signals further
motivates alternative frameworks.

Asymmetric dark matter (ADM) addresses this coincidence by relating the
visible and dark asymmetries, either through a common origin or through
the transfer of an asymmetry between the
sectors~\cite{Kaplan:2009ag}. If the DM relic abundance is dominated by
the asymmetry and the two sectors have comparable net number densities,
the observed density ratio points to a DM mass of a few GeV. 
A confining dark sector provides a natural
framework for ADM~\cite{Bai:2013xga,Schwaller:2015gea}.
The lightest dark baryons can be stabilized by a conserved dark baryon number, while efficient dark baryon--antibaryon annihilation into dark pions can deplete the symmetric component.
The dark confinement scale can be of the order of the QCD scale~\cite{Bai:2013xga,Renner:2018fhh}.
Coupling this sector to the SM through a heavy scalar mediator charged under both visible and dark QCD yields a $t$-channel portal.
This framework provides a stable DM candidate and a GeV-scale setting for ADM, while the mechanism that generates the asymmetries is assumed to operate at a higher scale, with baryon and dark baryon number conserved
separately by the portal~\cite{Renner:2018fhh}. Rather than addressing the details of the dark baryon spectrum and the relic abundance, we
focus on the collider and flavour phenomenology of this ADM-motivated portal.
Our dark pion benchmark masses are chosen with reference to existing emerging-jet
searches~\cite{CMS:2018bvr,CMS:2024gxp}, rather than being fixed by the ADM relic abundance requirement.

At the LHC, the mediator allows dark quarks to be produced in proton
collisions. The dark quarks shower and hadronize, and the resulting dark
pions, whose decay lengths can range from millimeters to hundreds of
meters, decay back to SM
particles~\cite{Schwaller:2015gea,Renner:2018fhh}. Depending on the
lifetime, the signal appears as prompt multijets~\cite{Park:2017rfb,Mies:2020mzw,Lu:2023gjk}, emerging jets (EJs)~\cite{Schwaller:2015gea,Renner:2018fhh,Linthorne:2021oiz,Chen:2025btv}, semivisible jets (SVJ)~\cite{Cohen:2015toa,Cohen:2017pzm,Bernreuther:2019pfb,Liu:2024rbe,Li:2026rfq,Kar:2026yzj,Batz:2026jka}, or even semivisible emerging jets (SVEJs)~\cite{Carmona:2024tkg,Carrasco:2025bct}, and combining existing searches covers the full range of lifetimes~\cite{Mies:2020mzw}. CMS has searched for EJs in
an unflavoured model~\cite{CMS:2018bvr} and, last, also in a
flavour-aligned model, excluding mediator masses up to
$1.95~\mathrm{TeV}$ in both~\cite{CMS:2024gxp}. More recently, ATLAS has also searched for EJs in both s-channel and t-channel portals~\cite{ATLAS:2025bsz, ATLAS:2025lfx}. 
The flavour structure of the portal is, however, a central feature rather than a detail. The coupling matrix breaks the dark flavour symmetry, so that differently
flavoured dark pions can have different lifetimes and decay into different
SM final states, and it connects the dark sector to meson mixing and
rare meson decays~\cite{Renner:2018fhh}. A search tuned to one lifetime
therefore does not capture the full signal, and collider and flavour
probes must be considered together.

Previous studies of flavoured confining dark sectors have concentrated
on down-type quark portals~\cite{Renner:2018fhh,Bensalem:2021qtj}, and
the flavour-aligned CMS benchmark couples to $d$, $s$ and $b$
quarks~\cite{CMS:2024gxp}. Up-type portals have been studied with a
flavour-universal coupling in a model where stable dark pions constitute
the DM~\cite{Carmona:2024tkg}, and in effective theories of
axion-like particles coupled to up-type
quarks~\cite{Carmona:2021seb,Carmona:2022jid}. To our knowledge, how
non-universal up-type flavour structures, with their dark pion lifetime
hierarchies, affect dark shower searches, and how that reach compares
with charm and $B$ physics, has not been studied systematically. The
up-type portal has features absent in the down-type case. The valence
$u$ and sea $c$ quarks have very different parton luminosities, which
changes the rates of the coupling-dependent production processes. Top
quarks enter through mediator decays, which define a separate signal
topology, through loop-induced dark pion decays, and through exotic top
decays. Charm couplings contribute to $D^0$--$\bar D^0$ mixing, and for
a $c$-quark portal the dark shower is accompanied by SM charm hadrons
whose displaced decays must be checked against the dark pion signal. In
addition, $B$-meson decays constrain up-type couplings much less than
down-type ones~\cite{Carmona:2024tkg}, so the flavour probes are
complementary rather than redundant. Finally, DM direct detection is
sensitive mainly to the first-generation coupling~\cite{Mies:2020mzw},
which makes portals dominated by $c$ or $t$ couplings
phenomenologically interesting. 

We focus on two classes of benchmarks in this work. In the unflavoured benchmarks
($N_d=3$, $N_f=7$, $m_{\pi_D}=5$~GeV), $u$- and $c$-quark portals are considered separately, 
%share a common dark pion proper decay length, 
and we study mediator pair production, direct dark-quark pair production, and
associated production. In the flavoured benchmarks ($N_d=3$, $N_f=3$,
$m_{\pi_D}=5$ and $10$~GeV), a $3\times3$ coupling matrix connects three
dark flavours to $u$, $c$ and $t$. 
% The Aligned, 12, 13 and 23 textures
% give a benchmark-dependent lifetime spectrum~{\color{red}\cite{?}}, and we present sensitivity contours for mediator pair production. 
The Aligned, 12, 13 and 23 textures, inspired by Ref.~\cite{Renner:2018fhh}, give rise to benchmark-dependent lifetime spectra, and we present sensitivity contours for mediator pair production. For these flavoured benchmarks, we use the shortest dark pion proper decay length $c\tau_{\min}$ as the reference lifetime parameter, rather than the longest proper decay length $c\tau_{\max}$ adopted in the CMS flavour-aligned analysis~\cite{CMS:2024gxp}.
At the energy frontier, we consider long-lived dark pions decaying in three regions: EJs and SVEJs in the inner tracker, displaced showers in the cathode strip chambers
(CSCs) of the CMS endcap muon system, and dedicated far
detectors~\cite{CMS:2024gxp,CMS:2021juv,CMS:2024bvl,Archer-Smith:2021ntx,Liu:2025bbc}.
We reinterpret $13~\mathrm{TeV}$ CMS searches, extend them with
luminosity-only projections, and develop dedicated $14~\mathrm{TeV}$
projections, including SVEJ selections that separate signals with and
without top quarks.

At the intensity frontier, we evaluate the portal contribution to
$D^0$--$\bar D^0$ mixing and compare the predicted branching fractions
of kinematically allowed $B\to P\pi_D$ decays ($P=K,\pi$) with
reference rates derived from measurements and SM
predictions~\cite{Carmona:2021seb}. As an additional collider probe, we
estimate the sensitivity to the exotic top quark decay, $t\to qQ_\alpha\bar Q_\beta$ with $q=u,c$, following the strategy
developed for long-lived particles (LLPs) from exotic top quark decays~\cite{Carmona:2022jid}. Placing the probes in common
mediator-mass and proper-decay-length planes shows how their reach
depends on the flavour benchmark. For example, in the displayed range, 
the projected far-detector sensitivity to exotic top quark decays
in benchmark 12 lies within the region excluded by charm mixing.

The remainder of this paper is organized as follows.
Section~\ref{sec:model} introduces the model and the flavour
benchmarks and describes the dark pion lifetime calculation.
Section~\ref{sec:simulation} describes the signal simulation,
and Sec.~\ref{sec:lhc} presents the search strategies.
Section~\ref{sec:results} presents the collider and far-detector
sensitivities together with the flavour and exotic top quark decay
results. We conclude in Sec.~\ref{sec:conclusion}. 
Appendix~\ref{app:implementation-v2} provides details of the
loop-induced dark pion decays, while
Appendix~\ref{appendix:prompt dark pion decays}
maps the dark pion decay lengths onto the theoretical
parameter space and identifies the regions satisfying
the prompt decay criterion.
Appendix~\ref{appendix:EJ_validation} describes the emerging-jet
selections and validation, including an alternative lifetime
parameterization.
Appendix~\ref{appendix:collider_supplementary_figures}
presents supplementary figures for the collider analysis.

% The paper is organised as follows. Section~\ref{sec:model} introduces
% the model, the flavour benchmarks and the dark-pion lifetimes.
% Section~\ref{sec:simulation} describes the signal generation and
% simulation. Section~\ref{sec:lhc} presents the search strategies at the
% LHC and in far detectors. Section~\ref{sec:results} presents the
% projected sensitivities for the unflavoured and flavoured benchmarks,
% followed by the flavour observables and the exotic top-decay
% sensitivity. We conclude in Sec.~\ref{sec:conclusion}.

\section{The up‑flavoured portal dark QCD}\label{sec:model}

% \begin{itemize} 
% \item Introduce the model including the relevant Lagrangian terms, symmetries, quantum numbers for particles. 
% \item Mention the coupling matrix $\kappa$ and its decomposition. 
% \item Mention that we will study two scenarios: unflavoured drk QCD (including up and charm quarks) and flavoured dark QCD (including aligned, 12, 13, 23 cases) as well as their dark meson spectroscopy. 
% \end{itemize}

We consider a composite dark sector in which the SM is extended by a non-Abelian gauge group $SU(N_d)$. The dark sector contains $N_f$ Dirac fermions $Q_\alpha$, referred to as dark quarks, which transform in the fundamental representation of $SU(N_d)$ and are singlets under the SM gauge group. Following Refs.~\cite{Renner:2018fhh,Carmona:2024tkg}, the dark-sector Lagrangian is
\begin{equation}\label{eq:dark-lagrangian}
\mathcal L_{\rm dark}=-\frac14G^a_{D\mu\nu}G_D^{a\mu\nu}
+\bar Q_\alpha i\slashed DQ_\alpha
-m_{Q,\alpha\beta}\bar Q_\alpha Q_\beta,
\end{equation}
where $G^a_{D\mu\nu}$ is the dark gluon field strength and $m_{Q,\alpha\beta}$ is the dark quark mass matrix. We assume degenerate dark quark masses, $m_{Q,\alpha\beta}=m_Q\delta_{\alpha\beta}$. In the light dark quark regime $m_Q\ll\Lambda_D$, where $\Lambda_D$ denotes the dark confinement scale, the theory has an approximate global $SU(N_f)_L\times SU(N_f)_R$ chiral symmetry. The dark quark condensate spontaneously breaks this symmetry to $SU(N_f)_V$, producing $N_f^2-1$ pseudo-Nambu--Goldstone bosons, the dark pions $\pi_D$. For the flavoured model with $N_f=3$, these form an octet.

The dark sector communicates with the SM through a heavy scalar mediator $X$. We choose a portal to right-handed SM up-type quarks,
\begin{equation}\label{eq:portal-lagrangian}
\mathcal L_{\rm portal}=-\kappa_{\alpha i}\bar u_{R,i}Q_{L,\alpha}X+\mathrm{h.c.},\qquad i=u,c,t.
\end{equation}
Here, $\kappa_{\alpha i}$ specifies the coupling between dark flavour $\alpha$ and SM flavour $i$. For the interaction written in Eq.~\eqref{eq:portal-lagrangian}, $X$ transforms as $(\mathbf3,\mathbf1,2/3;\overline{\mathbf N_d})$ under $SU(3)_c\times SU(2)_L\times U(1)_Y\times SU(N_d)$, using $Q_{\rm em}=T_L^3+Y$. Its mass is denoted by $m_X$. This interaction is the up-type version of the scalar flavour portal discussed in Refs.~\cite{Renner:2018fhh,Carmona:2024tkg}. 

We study an unflavoured benchmark with $N_d=3$ and $N_f=7$,
and a flavoured benchmark with $N_d=3$ and $N_f=3$ inspired from Refs.~\cite{CMS:2024gxp}.
In the unflavoured case, a common proper decay length
is assigned to the dark pions.
Following Ref.~\cite{CMS:2024gxp}, the reference proper decay
length is parameterized as
\begin{equation}\label{eq:uf-v2}
c\tau_{\pi_D}\simeq80\,\mathrm{mm}\,
\frac{1}{\kappa^4}
\left(\frac{2\,\mathrm{GeV}}{f_D}\right)^2
\left(\frac{100\,\mathrm{MeV}}{m_q}\right)^2
\left(\frac{2\,\mathrm{GeV}}{m_{\pi_D}}\right)
\left(\frac{m_X}{1\,\mathrm{TeV}}\right)^4,
\end{equation}
where $f_D$ is the dark pion decay constant, $m_{\pi_D}$
is the dark pion mass, and $m_q$ is the mass of the
final state SM quark.
%The original expression applies to a down-quark portal.
For an up-type single-channel benchmark, the corresponding
quark mass and coupling are used; if both up- and
charm-quark channels are included, their partial widths
are added.
This tree-level scaling neglects threshold corrections.
For the unflavoured analysis, we take
$f_D=m_{\pi_D}=5\,\mathrm{GeV}$ and use the
$\overline{\mathrm{MS}}$ quark masses
$m_u(2\,\mathrm{GeV})=2.16\,\mathrm{MeV}$ and
$m_c(m_c)=1.273\,\mathrm{GeV}$ from
Ref.~\cite{ParticleDataGroup:2026mpi}.

In the flavoured case, the three dark flavours couple to $u$, $c$ and $t$ through a $3\times3$ matrix. Following Ref.~\cite{Renner:2018fhh}, its singular value decomposition can be written as
\begin{equation}
\kappa=VDU,\qquad
D=\kappa_0\mathbf1+\operatorname{diag}(\kappa_1,\kappa_2,-\kappa_1-\kappa_2),
\end{equation}
where $V$ and $U$ are unitary matrices and the diagonal entries of $D$ are non-negative. The degeneracy of the dark quark masses allows $V$ to be absorbed into a rotation of the dark fields, leaving $\kappa=DU$. Thus, the portal couplings provide the source of dark-flavour breaking considered here. The three singular values satisfy
\begin{equation}
\kappa_0+\kappa_1\geq0,\qquad
\kappa_0+\kappa_2\geq0,\qquad
\kappa_0-\kappa_1-\kappa_2\geq0.
\end{equation}
The SM-side unitary matrix is written as $U=U_{23}U_{13}U_{12}$, with
\begin{align}
U_{12}&=\begin{pmatrix}
\cos\theta_{12}&\sin\theta_{12}e^{-i\delta_{12}}&0\\
-\sin\theta_{12}e^{i\delta_{12}}&\cos\theta_{12}&0\\
0&0&1
\end{pmatrix},\\
U_{13}&=\begin{pmatrix}
\cos\theta_{13}&0&\sin\theta_{13}e^{-i\delta_{13}}\\
0&1&0\\
-\sin\theta_{13}e^{i\delta_{13}}&0&\cos\theta_{13}
\end{pmatrix},\\
U_{23}&=\begin{pmatrix}
1&0&0\\
0&\cos\theta_{23}&\sin\theta_{23}e^{-i\delta_{23}}\\
0&-\sin\theta_{23}e^{i\delta_{23}}&\cos\theta_{23}
\end{pmatrix}.
\end{align}
Here $\theta_{ij}$ and $\delta_{ij}$ are the mixing angles and CP phases, respectively. We set $\delta_{12}=\delta_{13}=\delta_{23}=0$ in the numerical calculation for simplicity. We consider four benchmark choices, denoted Aligned, 12, 13 and 23. The Aligned case has $\kappa=\kappa_0\mathbf1$. In each of the other cases, only the indicated mixing angle is nonzero. The numerical choices are $\kappa_2=0$, with $(\kappa_1/\kappa_0,\sin\theta_{12})=(0.5,0.1)$ for 12, $(\kappa_1/\kappa_0,\sin\theta_{13})=(0.25,0.05)$ for 13, and $(\kappa_1/\kappa_0,\sin\theta_{23})=(0.5,0.3)$ for 23. These choices define the flavour benchmarks used in the dark pion lifetime calculation. 

The flavoured model contains eight non-singlet dark pions. Their flavour content can be represented by the matrix $\Pi_D=\sum_{a=1}^8\pi_D^aT^a$,
\begin{equation}
\Pi_D=\frac12\begin{pmatrix}
\pi_D^3+\pi_D^8/\sqrt3&\pi_D^1-i\pi_D^2&\pi_D^4-i\pi_D^5\\
\pi_D^1+i\pi_D^2&-\pi_D^3+\pi_D^8/\sqrt3&\pi_D^6-i\pi_D^7\\
\pi_D^4+i\pi_D^5&\pi_D^6+i\pi_D^7&-2\pi_D^8/\sqrt3
\end{pmatrix},\qquad T^a=\frac{\lambda^a}{2},
\end{equation}
where $\lambda^a$ are the Gell-Mann matrices. The combinations $(\pi_D^1\mp i\pi_D^2)/\sqrt2$, $(\pi_D^4\mp i\pi_D^5)/\sqrt2$ and $(\pi_D^6\mp i\pi_D^7)/\sqrt2$ form conjugate off-diagonal flavour pairs associated with $\bar Q_1Q_2$, $\bar Q_1Q_3$ and $\bar Q_2Q_3$, respectively, and their conjugates; the assignment of each sign to a conjugate is conventional. We denote a state of definite off-diagonal flavour by $\pi_D^{(\alpha,\beta)}$, with $\alpha\ne\beta$. The two diagonal flavour combinations are
\begin{equation}
\pi_D^3\sim\frac{\bar Q_1Q_1-\bar Q_2Q_2}{\sqrt2},\qquad
\pi_D^8\sim\frac{\bar Q_1Q_1+\bar Q_2Q_2-2\bar Q_3Q_3}{\sqrt6},
\end{equation}
where the bilinears specify flavour composition, with the pseudoscalar Dirac structure left implicit. These state labels are distinct from the 12, 13 and 23 portal-mixing benchmarks. The numerical labels $\pi_{1,2}$, $\pi_{4,5}$ and $\pi_{6,7}$ group the corresponding conjugate flavour sectors; individual real generator fields should not be identified with pure off-diagonal flavour states.

At energies well below $m_X$, integrating out $X$ generates
dimension-six operators coupling dark quark currents to
SM-quark currents. We adopt the normalization of the single-dark-pion
interaction obtained by expanding the chiral portal in Eq.~(3.5) of
Ref.~\cite{Renner:2018fhh}. We use the diagonal and off-diagonal
flavour-state projections and the full two-body kinematic factor
of Eqs.~(2.16)--(2.18) of Ref.~\cite{Carmona:2024tkg}.
For $q_i,q_j\in\{u,c,t\}$, the tree-level partial decay widths are
\begin{align}
\Gamma(\pi_D\to q_i\bar q_j)
={}&
\frac{N_cf_D^2m_{\pi_D}}{16\pi m_X^4}
\left[
m_{q_i}^2+m_{q_j}^2
-\frac{(m_{q_i}^2-m_{q_j}^2)^2}{m_{\pi_D}^2}
\right]
\nonumber\\
&\times
\sqrt{
\left[1-\frac{(m_{q_i}+m_{q_j})^2}{m_{\pi_D}^2}\right]
\left[1-\frac{(m_{q_i}-m_{q_j})^2}{m_{\pi_D}^2}\right]
}
\nonumber\\
&\times
\begin{cases}
\displaystyle
\frac12\left|\kappa_{\alpha i}\kappa_{\beta j}^*\right|^2,
& \pi_D=\pi_D^{(\alpha,\beta)},\ \alpha\ne\beta,
\\[6pt]
\displaystyle
\left|\sum_{\alpha=1}^{3}
\kappa_{\alpha i}\kappa_{\alpha j}^*
(T^b)_{\alpha\alpha}\right|^2,
& \pi_D=\pi_D^b,\ b=3,8.
\end{cases}
\label{eq:tree-combined}
\end{align}
% Here $N_c=3$ is the SM colour factor and the width is zero below $m_{\pi_D}=m_{q_i}+m_{q_j}$. The factor of one half in the off-diagonal branch reproduces its $32\pi$ denominator; the diagonal branch has the $16\pi$ denominator. Thus the two widths share the same mass and phase-space dependence, while the diagonal amplitude contains a coherent sum over dark flavours. The diagonal generators are
Here $N_c=3$ is the SM color factor, and the partial
width vanishes for $m_{\pi_D}<m_{q_i}+m_{q_j}$.
The relative factor of $1/2$ in the off-diagonal
contribution arises from the normalization of the
off-diagonal flavour states, whereas the diagonal
amplitude involves a coherent sum over dark flavours.
The relevant diagonal generators are
\begin{equation}
T^3=\frac12\operatorname{diag}(1,-1,0),\qquad
T^8=\frac1{2\sqrt3}\operatorname{diag}(1,1,-2),\qquad
\operatorname{Tr}(T^aT^b)=\frac12\delta^{ab}.
\end{equation}
% Equation~\eqref{eq:tree-combined} follows the flavour structure of Eqs.~(2.16) and~(2.17) of Ref.~\cite{Carmona:2024tkg}, adapted to the up-type portal with the normalization adopted in our calculation. It specifies the width of each flavour state through its indices or generator, without repeating the common kinematic factors. Observable widths are invariant under consistent changes of basis.

In the Aligned limit, $\kappa_{\alpha i}=\kappa_0\delta_{\alpha i}$, the amplitude factor for a fixed flavour-conserving final state is
\begin{equation}
\sum_{\alpha=1}^3\kappa_{\alpha i}\kappa_{\alpha i}^*(T^b)_{\alpha\alpha}
=\kappa_0^2(T^b)_{ii}.
\end{equation}
Consequently, diagonal dark pions can decay to $u\bar u$ and $c\bar c$ at tree level. Different final state flavours are summed as partial widths, so the tracelessness of $T^b$ does not cancel these decays. By contrast, the off-diagonal flavour sectors coupled to a top quark have no accessible tree-level final state in the Aligned limit at the masses considered here, and their retained decays proceed through loops. Top quark couplings are present already in the Aligned model and remain relevant in the mixed benchmarks. 

We consider $m_{\pi_D}=5$ and $10~\mathrm{GeV}$
in the flavoured analysis.
At these masses, the allowed tree-level final states
are $u\bar u$, $c\bar c$, $u\bar c$, and $c\bar u$,
depending on the portal couplings, while final states
containing an on-shell top quark are kinematically forbidden.
% Top-quark couplings contribute through loop-induced
% decays into photons, gluons, and down-type quarks.
The lifetime calculation also includes the loop-induced
diphoton, digluon and down-type quark channels.
We restrict the calculation to the two-body decay
channels specified in Appendix~\ref{app:implementation-v2}.
The proper decay length of each octet state is calculated
from the sum of the retained partial widths, combining
contributions to the same final state at the amplitude level.

\begin{figure}[tbp]
    \centering
    % \includegraphics[width=0.49\textwidth]
    %     {flavor-Aligned.pdf}
    % \hfill
    % \includegraphics[width=0.49\textwidth]
    %     {flavor-12.pdf}

    % \medskip

    % \includegraphics[width=0.49\textwidth]
    %     {flavor-13.pdf}
    % \hfill
    % \includegraphics[width=0.49\textwidth]
    %     {flavor-23.pdf}
    \includegraphics[width=\linewidth]{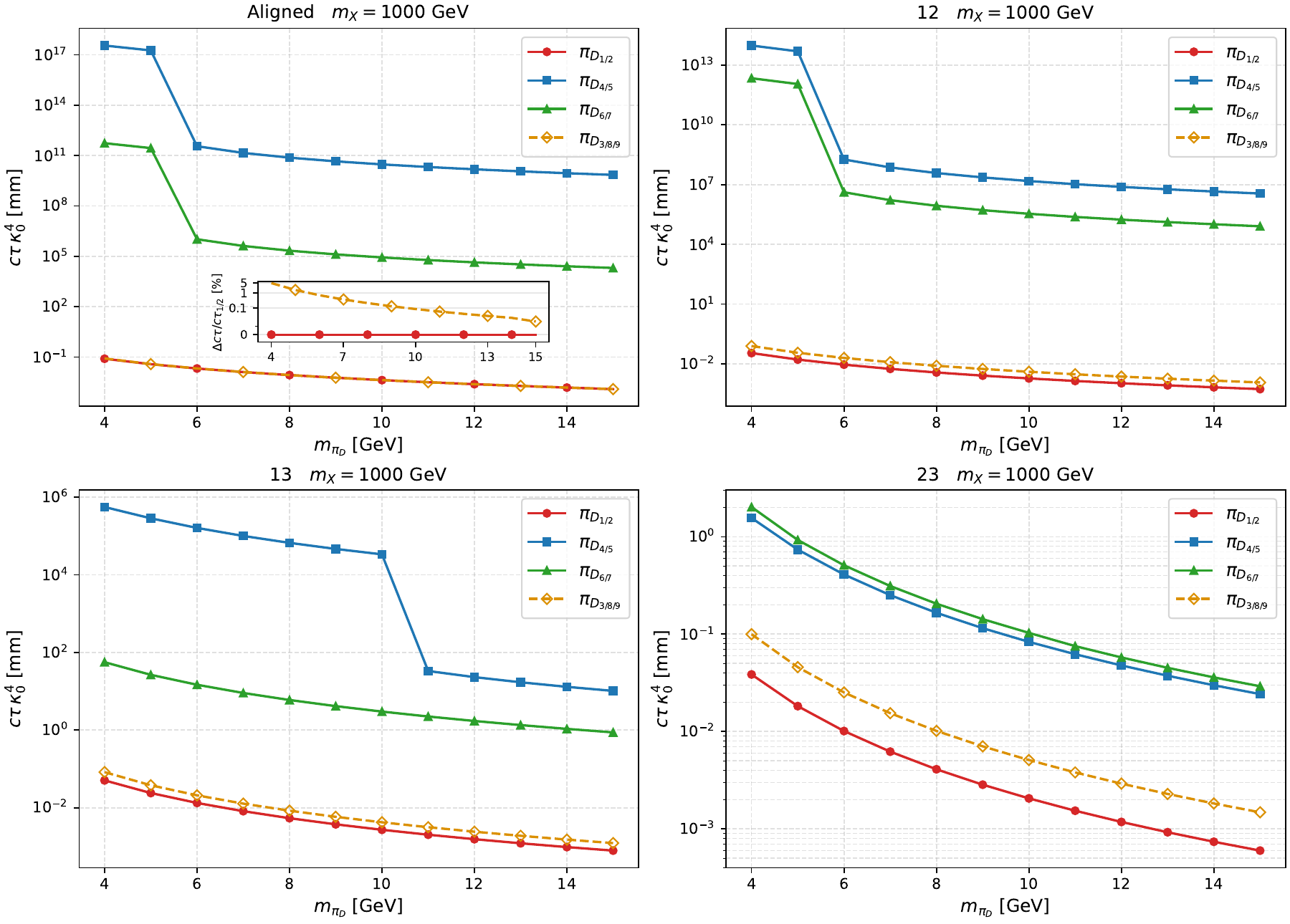}

    \caption{
    Dependence of $\kappa_0^4 c\tau_{\pi_D}$ on the dark pion mass for the four dark pion groups in the Aligned, 12, 13 and 23 scenarios, with $m_X=1000\,\mathrm{GeV}$, $f_D=m_{\pi_D}$ and $\kappa_0=1$. The flavour-diagonal group $\pi_{D_{3,8,9}}$ is assigned a common proper decay length given by $\min(c\tau_{\pi_D^3},c\tau_{\pi_D^8})$.
    The inset in the Aligned panel shows the percentage
    deviation of the $\pi_D^{3,8,9}$ proper decay length
    from that of $\pi_D^{1,2}$.
    }
    \label{fig:flavoured-lifetimes}
\end{figure}

Figure~\ref{fig:flavoured-lifetimes} shows the dependence of
$\kappa_0^4 c\tau_{\pi_D}$ on the dark pion mass for the four dark pion groups
$\pi_{D_{1,2}}$, $\pi_{D_{4,5}}$, $\pi_{D_{6,7}}$ and
$\pi_{D_{3,8,9}}$ in the Aligned, 12, 13 and 23 scenarios.
The results include the tree-level widths above and the
loop-induced contributions given in
Appendix~\ref{app:implementation-v2}, with
$m_X=1000\,\mathrm{GeV}$, $f_D=m_{\pi_D}$ and $\kappa_0=1$.
% \st{At fixed mass and flavour texture, the widths scale as
% $\kappa_0^4$, so the relative lifetimes are independent
% of $\kappa_0$.}
% The flavour-diagonal group $\pi_{D_{3,8,9}}$ is
% represented by the shortest of the three diagonal lifetimes,
% $\min(c\tau_{\pi_D^3}, c\tau_{\pi_D^8}, c\tau_{\pi_D^9})$.
For the simulation, the diagonal dark pions are assigned
a common proper decay length given by the shorter of the
two calculated diagonal octet lifetimes,
$\min(c\tau_{\pi_D^3},c\tau_{\pi_D^8})$.
The additional diagonal pseudoscalar state in
\textsc{Pythia}, representing the flavour singlet
$\eta'_D$ and denoted by $\pi_D^9$ in our simulation,
is assigned the same representative lifetime,
without an independent decay-width calculation.
The lifetime hierarchies reflect the interplay between
the flavour structure, Yukawa and CKM suppressions,
and the kinematic accessibility of the retained decay channels.
The resulting lifetime hierarchy varies across the flavour
benchmarks and motivates the use of complementary searches
at different decay distances in Sec.~\ref{sec:lhc}.

% For each scenario, the lifetime ratios are determined at
% $m_{\pi_D}=5$ and $10\,\mathrm{GeV}$, corresponding to the
% two flavoured benchmarks studied here. Taking the proper
% decay length of one dark-pion species as a reference, those
% of the remaining species are rescaled according to the
% calculated ratios, which are preserved as the reference
% lifetime is varied in the \textsc{Pythia} simulation.

For each scenario, the lifetime ratios are determined at
$m_{\pi_D}=5$ and $10\,\mathrm{GeV}$ for each mediator mass
$m_X$, accounting for the additional logarithmic dependence
of the electroweak loop-induced decay widths on $m_X$.
Taking the shortest dark-pion proper decay length
$c\tau_{\min}$ as a reference, those of the remaining species
are rescaled according to the calculated ratios, which are
preserved at fixed $m_X$ as the reference lifetime is varied
in the \textsc{Pythia} simulation.
% \st{At fixed masses and flavour benchmark,
% $c\tau_{\min}\propto\kappa_0^{-4}$.}
At fixed masses and flavour benchmark, all dark pion
decay widths scale as $\kappa_0^4$, implying
$c\tau_{\min}\propto\kappa_0^{-4}$ and leaving the
relative lifetimes independent of $\kappa_0$.
% The lifetime scan is performed without imposing an upper
% bound on $\kappa_0$ or restricting it to the range considered
% in Appendix~\ref{appendix:prompt dark pion decays},
% with points outside the perturbative coupling regime
% interpreted as phenomenological lifetime benchmarks.
The lifetime scan is performed without imposing an upper
bound on $\kappa_0$, with points outside the perturbative
coupling regime interpreted as phenomenological lifetime benchmarks.
The mapping between the dark pion lifetimes and the
underlying model parameters is presented in
Appendix~\ref{appendix:prompt dark pion decays}.

\section{Simulation Strategy and Parameter Settings}
\label{sec:simulation}

\begin{figure}[tbp]
  \centering
  \includegraphics[width=\linewidth]{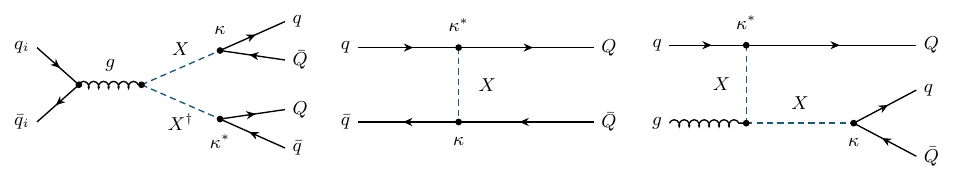}
  \caption{Representative tree-level Feynman diagrams for the three production
    channels. Left: mediator pair production [Channel~(1)], illustrated
    by $q_i\bar q_i$ annihilation, followed by the mediator decays.
    The simulated sample also includes gluon fusion.
    Middle: direct dark quark pair production [Channel~(2)] via
    $t$-channel mediator exchange.
    Right: associated production [Channel~(3)], followed by
    $X\to q\bar Q$. The charge-conjugate process is included in the
    simulation. The portal couplings follow the convention of
    Eq.~\eqref{eq:portal-lagrangian}, with flavour indices suppressed.}
  \label{fig:production_channels}
\end{figure}

% The portal interaction in Eq.~\eqref{eq:portal-lagrangian}
% gives rise to three production channels that we consider in the
% unflavoured analysis:
We consider three production channels in the unflavoured
analysis:
\begin{align}
  \text{Channel (1):}\quad&
  pp\to XX^\dagger\to q\bar q\,Q\bar Q,
  &&\text{mediator pair production},\\
  \text{Channel (2):}\quad&
  pp\to Q\bar Q,
  &&\text{direct dark quark pair production},\\
  \text{Channel (3):}\quad&
  pp\to XQ,\quad X\to q\bar Q,
  &&\text{associated production}.
\end{align}
Here, $q=u$ or $c$ denotes the SM quark coupled to the portal.
We generate the two portal benchmarks separately and include
the charge-conjugate process $pp\to X^\dagger\bar Q$ in
Channel~(3). Representative partonic Feynman diagrams are shown in
Fig.~\ref{fig:production_channels}. The flavoured analysis
is restricted to Channel~(1).

The hard process in Channel~(1) is generated directly with
\textsc{Pythia}~8.318~\cite{Bierlich:2022pfr} using the built-in \texttt{HiddenValley}
processes~\cite{Carloni:2010tw,Carloni:2011kk} for QCD mediator pair production via gluon fusion and
quark--antiquark annihilation. 
The corresponding leading-order production cross
sections are taken directly from \textsc{Pythia}
at each mediator mass and centre-of-mass energy.
For Channels~(2) and~(3), we generate
the tree-level hard process using \texttt{MadGraph5\_aMC@NLO}~\cite{Alwall:2014hca} with
the up-type portal UFO model from \texttt{FeynRules}~\cite{Alloul:2013bka}. For Channel~(3), the generated events
include the on-shell mediator decay.
The reference cross sections are calculated at
$\kappa=1$ for each mediator mass and subsequently
rescaled by $\kappa^4$ and $\kappa^2$ for
Channels~(2) and (3), respectively, using the
portal coupling inferred from the dark pion lifetime at each parameter point.
%The Les Houches event files for Channels~(2) and~(3) are passed to \textsc{Pythia}.
The \texttt{HiddenValley} module handles dark-sector showering
and hadronization in all three channels.
For Channels~(1) and~(3), which involve on-shell
mediator production, we use $\Gamma_X/m_X<0.1$
as a reference criterion for the narrow-width
approximation.
Results outside this regime should be interpreted
as phenomenological on-shell benchmarks.

% We take $N_d=3$ for both the unflavoured and flavoured scenarios,
% with $N_f=7$ and $N_f=3$, respectively. 
% The benchmark dark-sector
% mass spectrum is parameterized by the dark confinement scale
% $\Lambda_D$, with the ratios
% $\Lambda_D:m_{Q}:m_{\rho_D}:m_{\pi_D}=2:2:4:1$~ \cite{CMS:2018bvr,CMS:2024gxp}}.
%, where $m_{Q}$ is the dark-quark mass parameter used in the \texttt{HiddenValley} simulation. 
For both the unflavoured and flavoured scenarios, we adopt
the benchmark dark-sector mass ratios
$\Lambda_D:m_Q:m_{\rho_D}:m_{\pi_D}=2:2:4:1$
~\cite{CMS:2018bvr,CMS:2024gxp}.
%For the dark-sector shower and fragmentation, 
We set the infrared cutoff
\texttt{HiddenValley:pTminFSR} at $1.1\Lambda_D$ and the dark vector
meson production fraction \texttt{probVector} at $0.318$,
following the simulation benchmark of Ref.~\cite{Carrasco:2023loy}.
In the unflavoured scenario, we fix $m_{\pi_D}=5~\mathrm{GeV}$ and
scan the mediator mass $m_X$ and the common dark pion proper decay
length $c\tau_{\pi_D}$. In the flavoured scenario, we consider
$m_{\pi_D}=5$ and $10~\mathrm{GeV}$ and assign the dark pion
lifetimes according to the mediator-mass-dependent lifetime ratios described in Sec.~\ref{sec:model}. For the flavoured scenario, we simulate only mediator pair
production [Channel~(1)] and enable separate dark flavours in \textsc{Pythia}. 
In the flavoured simulation, we include nine dark
pseudoscalar mesons and nine dark vector mesons,
including the flavour singlets $\eta'_D$ and
$\omega_D$, respectively.
For simplicity, all dark pseudoscalar mesons have
the same mass $m_{\pi_D}$, and all dark vector mesons
have the same mass $m_{\rho_D}$~\cite{Albouy:2022cin}.
We set \texttt{HiddenValley:probKeepEta1 = 1.0}
in \textsc{Pythia} 8 to assign the same production
weight to $\eta'_D$ as to the other
flavour-diagonal dark pseudoscalar mesons.
The additional displacement arising from weak
charm-hadron decays in the $c$-quark portal is
examined in Appendix~\ref{appendix:collider_supplementary_figures}.

\section{Search strategies at the LHC and in far detectors}\label{sec:lhc} 

% We investigate complementary search strategies for the
% unflavoured and flavoured dark QCD scenarios, covering
% emerging jets in the inner tracker, displaced showers
% in the cathode strip chambers (CSCs) of the CMS endcap
% muon system, and dark pion decays in far detectors.
% These searches probe different decay distances and
% provide sensitivity to different dark pion lifetimes.

\begin{figure}[tbp]
  \centering
  \includegraphics[width=\linewidth]{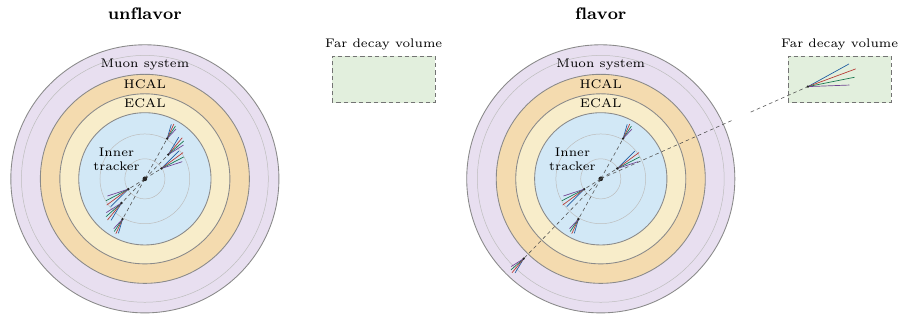}
 \caption{Illustrative dark showers in the unflavoured (left)
    and flavoured (right) scenarios.
    The left panel illustrates two EJs in a common-lifetime benchmark.
    The right panel illustrates how flavour-dependent
    dark pion lifetimes can give rise to SVEJs, with displaced visible
    decay products in the inner tracker and an invisible
    component from dark pions escaping the main detector.
    Dark pion decays in the CSC region of the CMS endcap
    muon system and in a representative far-detector
    decay volume are also illustrated.
    Dashed trajectories correspond to individual dark pions,
    and colored solid lines represent visible decay products.
    Detector geometries and distances are schematic.}
  \label{fig:dark_pion_detector_signatures}
\end{figure}

We consider complementary signatures of dark pion decays in three detector regions: EJs and SVEJs in the inner tracker, displaced showers in the CMS
endcap muon system, and DVs in far detectors.
The unflavoured benchmarks assign a common proper decay length
to all dark pions. In the flavoured benchmarks, the proper
decay lengths vary among species, as illustrated in
Figure~\ref{fig:flavoured-lifetimes}. The laboratory decay distance
also depends on the dark pion boost and fluctuates according to
the exponential decay law.
In the flavoured scenario, some dark pions may
decay within the inner tracker while others escape the main
detector, giving rise to SVEJs with both displaced visible
decay products and an invisible component~\cite{Carrasco:2025bct}.
This motivates the inclusion of missing transverse momentum
in addition to displacement-based jet tagging.
Figure~\ref{fig:dark_pion_detector_signatures}
shows an emerging-jet example for the unflavoured scenario
and illustrates how different species in the flavoured scenario
can contribute to signals in the three detector regions.

\subsection{The unflavoured dark QCD scenario}
\label{sec:unflavor-search}

Long-lived $\pi_D$ produced in a dark shower
can decay inside the inner tracker at resolvable distances
from the primary vertex.
Their charged decay products give rise to multiple displaced
tracks within a jet, providing the characteristic EJ signature~\cite{Schwaller:2015gea,CMS:2018bvr,CMS:2024gxp}.

We investigate the unflavoured $u$- and $c$-quark portals
using the CMS EJ searches at $\sqrt{s}=13~\mathrm{TeV}$.
The two searches correspond to integrated luminosities of
$16.1~\mathrm{fb}^{-1}$~\cite{CMS:2018bvr} and
$138~\mathrm{fb}^{-1}$~\cite{CMS:2024gxp}.
For each portal, we consider mediator pair production,
direct dark-quark pair production, and associated production
of a mediator and a dark quark, including the charge-conjugate
process.
We fix $m_{\pi_D}=5~\mathrm{GeV}$ in the sensitivity scan
and evaluate the signal acceptance separately for each
portal and production channel. 

To validate our implementation, we reproduce the CMS
unflavoured $d$-quark benchmarks using the generator version
and dark-sector parameters of Ref.~\cite{CMS:2024gxp}.
Appendix~\ref{appendix:EJ_selection_validation} shows that
the $R$ tracking prescription reproduces the overall shapes
of the CMS EJ tagging-variable distributions.
The cutflow comparison in Appendix~\ref{appendix:EJ_tracking}
also shows closer agreement with the final CMS selection
efficiencies for $R$ than for $\mathrm{It}_5$.
These results support the use of the
$R$ prescription~\cite{Carrasco:2023loy} throughout our
unflavoured EJ analysis.
With this reconstruction prescription, we apply the
published CMS tagging criteria and event selections to
our $u$- and $c$-quark portal samples.
Their acceptances are calculated independently from
the corresponding simulated samples.

For the $16.1~\mathrm{fb}^{-1}$ analysis, we implement
the cut-based selection of Ref.~\cite{CMS:2018bvr}
and follow the recasting procedure of
Ref.~\cite{Carrasco:2023loy}.
The expected signal yield in selection set $i$ is
$N_s^i=\mathcal{L}\,\sigma_{\mathrm{sig}}\,A_i$,
where $\sigma_{\mathrm{sig}}$ denotes the cross section
for the specified signal final state.
Here, $A_i$ is the fraction of generated events passing
the full selection, including the modeled reconstruction
efficiency.
Using the $S_{95,i}$ values tabulated in Appendix~A of
Ref.~\cite{Carrasco:2023loy}, we determine the recast
boundary from
\begin{equation}
  R_{\max}
  \equiv
  \max_{i=1,\ldots,7}
  \left(\frac{N_s^i}{S_{95,i}}\right)
  =1.
  \label{eq:ej_rmax}
\end{equation}

For the $138~\mathrm{fb}^{-1}$ analysis, we adopt the
model-agnostic EJ selection developed by CMS for
unflavoured dark sectors~\cite{CMS:2024gxp}.
The analysis comprises five signal regions, each defined
by a set of jet-kinematic requirements and its assigned
EJ tagging criteria.
At least two of the four leading analysis jets must
satisfy the assigned tagging criteria.
The object definitions, tagging observables, and numerical
selection requirements are given in
Appendix~\ref{appendix:EJ_selection_validation}. 

We use the central values of the data-driven background
estimates in Table~10 of Ref.~\cite{CMS:2024gxp}.
The expected background yields for \texttt{u-set 1}
through \texttt{u-set 5} are
$(56,\;20.0,\;22.9,\;7.9,\;11.3)$ events, respectively.
We also perform a luminosity-only projection to
$3000~\mathrm{fb}^{-1}$ at the same collision energy
of $\sqrt{s}=13~\mathrm{TeV}$.
The selections and signal acceptances are held fixed,
and the background yields are scaled as
$N_b^i(3000~\mathrm{fb}^{-1})
=(3000/138)\,N_b^i(138~\mathrm{fb}^{-1})$.

% \st{For both luminosities, we calculate the signal yield as
% $N_s^i=\mathcal{L}\,\sigma_{\mathrm{sig}}\,A_i$.
% We treat the background yields as known inputs and
% neglect their uncertainties.}
For both luminosities, we neglect uncertainties in
the expected background yields.
The sensitivity of each signal region is quantified
using the median Asimov discovery significance for a
counting experiment~\cite{Arhrib:2019ywg},
\begin{equation}
  Z_i=
  \sqrt{
    2\left[
      (N_s^i+N_b^i)
      \ln\!\left(1+\frac{N_s^i}{N_b^i}\right)
      -N_s^i
    \right]
  }.
  \label{eq:ej_significance}
\end{equation}
At each parameter point, we take
$Z_{\max}=\max_{i=1,\ldots,5}Z_i$ and report the
$Z_{\max}=1.96$ (95\% confidence level) sensitivity contours for both luminosities.
This procedure uses the most sensitive signal region
at each point without statistically combining the five
regions.
The resulting contours provide an approximate sensitivity
estimate under the stated assumptions.

%CSC-unflavor-13TeV

The EJ search described above targets dark pion decays
that produce displaced tracks in the inner tracker. Dark pions
that decay beyond the calorimeters can produce displaced showers
in the CSCs of the CMS endcap muon
system, extending the sensitivity to longer proper decay lengths.
We study this signature by reinterpreting the CMS endcap search at
$\sqrt{s}=13~\mathrm{TeV}$, based on an integrated luminosity of
$137~\mathrm{fb}^{-1}$~\cite{CMS:2021juv}. 

We simulate the detector response with
\textsc{Delphes}~\cite{deFavereau:2013fsa}, using the dedicated CSC
modules of Ref.~\cite{Mitridate:2023tbj} to model cluster
reconstruction and identification. For LLP 
decays within the CSC fiducial region, we apply parameterized
cluster reconstruction and identification efficiencies. The
response depends on the LLP decay position and on the
electromagnetic and hadronic energies of the decay products.
Following Ref.~\cite{Chen:2025btv}, we use an updated CMS detector
card informed by the pseudorapidity selection and cluster
reconstruction efficiency associated with the single-CSC category
of the subsequent CMS search~\cite{CMS:2024bvl}.

The event selection follows the offline selection of
Ref.~\cite{CMS:2021juv}. We require
$p_T^{\mathrm{miss}}\geq 200~\mathrm{GeV}$ and at least one
reconstructed jet with $p_T>50~\mathrm{GeV}$ and $|\eta|<2.4$.
We veto events containing an isolated electron with
$p_T>35~\mathrm{GeV}$ and $|\eta|<2.5$ or an isolated muon with
$p_T>25~\mathrm{GeV}$ and $|\eta|<2.4$.

We reject any CSC candidate within $\Delta R<0.4$ of a
reconstructed jet with $p_T>10~\mathrm{GeV}$ or a selected muon
with $p_T>20~\mathrm{GeV}$. The remaining candidates must satisfy
$|\eta_{\mathrm{CSC}}|\leq 2.0$ and
$|\Delta\phi(\vec{p}_T^{\,\mathrm{miss}},\mathrm{CSC})|<0.75$,
where $\Delta\phi$ is the azimuthal separation between the
missing transverse momentum and the cluster direction. We refer
to these requirements collectively as the CSC cluster selection.
An event passes if at least one cluster satisfies all of them. 

For each quark portal and production channel, the expected signal
yield is $N_s = \mathcal{L}\,\sigma_{\mathrm{sig}}\,A_{\mathrm{CSC}}$, 
%\begin{equation}
%  N_s = \mathcal{L}\,\sigma_{\mathrm{sig}}\,A_{\mathrm{CSC}},
%  \label{eq:csc_signal_yield}
%\end{equation}
where 
%$\sigma_{\mathrm{sig}}$ is the cross section for the simulated signal final state and 
$A_{\mathrm{CSC}}$ is the fraction
of generated signal events passing the full event and cluster
selections. Following the fixed signal-yield prescription of
Ref.~\cite{Chen:2025btv}, we draw the recast contour at $N_s=6$
for $137~\mathrm{fb}^{-1}$ and the projected contour at $N_s=13.6$
for $3000~\mathrm{fb}^{-1}$. The projection uses the same collision
energy, selection, and signal acceptance at each parameter point.

%fardetector

The EJ and CSC searches probe dark pion decays in the
inner tracker and the endcap muon system, respectively. Dark pions
that escape the main detector can also decay within a dedicated
LLP detector. We estimate the sensitivity
of this complementary search at $\sqrt{s}=14~\mathrm{TeV}$ for the
unflavoured $u$- and $c$-quark portals, using the benchmark mass
$m_{\pi_D}=5~\mathrm{GeV}$.

We consider eight far detector configurations based on
Ref.~\cite{Archer-Smith:2021ntx}.
The assumed integrated luminosities are
$3000~\mathrm{fb}^{-1}$ for ANUBIS, FASER, FORMOSA, and MATHUSLA,
$300~\mathrm{fb}^{-1}$ for CODEX-b and MilliQan, and
$30~\mathrm{fb}^{-1}$ for MAPP. These values follow Table~1 of
Ref.~\cite{Archer-Smith:2021ntx}. For AL3X, we adopt
$300~\mathrm{fb}^{-1}$ as a benchmark within the
$\mathcal{O}(100)~\mathrm{fb}^{-1}$ exposure assumed in that study.

The detector acceptance depends on the dark pion boost and flight
direction. For a dark pion $i$ whose trajectory crosses a detector,
the probability of decaying within its fiducial volume is
\begin{equation}
  P_i =
  \exp\!\left[-\frac{L_{{\rm in},i}}
                    {(\beta\gamma)_i c\tau_{\pi_D}}\right]
  -
  \exp\!\left[-\frac{L_{{\rm out},i}}
                    {(\beta\gamma)_i c\tau_{\pi_D}}\right],
  \label{eq:far_decay_probability}
\end{equation}
where $L_{{\rm in},i}$ and $L_{{\rm out},i}$ are the distances
along the trajectory from the production point to the detector
entry and exit points, respectively. A trajectory that does not
intersect the fiducial volume contributes zero probability. 
Here, $\beta_i=v_i/c$ is the dark pion speed, 
%relative to the speed of light
and $\gamma_i=(1-\beta_i^2)^{-1/2}$
is its Lorentz factor.

For each far detector, we evaluate the event acceptance
$A_{\geq n}$ for at least $n=1$ or $2$ dark pion decays
within its fiducial volume.
Assuming independent decays for a given event, the
corresponding event-level probabilities are
\begin{align}
P_{\geq 1}
&=1-\prod_i(1-P_i),\\
P_{\geq 2}
&=1-\prod_i(1-P_i)
-\sum_i P_i\prod_{j\neq i}(1-P_j),
\end{align}
where the sums and products run over all dark pions
in the event.
The acceptance $A_{\geq n}$ is obtained by averaging
$P_{\geq n}$ over all generated signal events. The corresponding expected signal yield is
$N_s^{(\geq n)}=\mathcal{L}\,\sigma_{\mathrm{sig}}A_{\geq n}$. 
%, where $\mathcal{L}$ is the integrated luminosity assumed for that detector and $\sigma_{\mathrm{sig}}$ is the cross section for the signal process under consideration. 
We assume unit reconstruction
efficiency for signal vertices within the fiducial volume and draw
the sensitivity contours at $N_s^{(\geq n)}=3$ under the idealized
background-free assumption.
These projections are based on geometric decay acceptance
and do not account for detector-specific reconstruction effects.
The projected reach for the individual production channels
is discussed in Sec.~\ref{sec:unflavoured_results}. 

% For each detector, we evaluate the event acceptance $A_{\geq n}$
% for at least $n=1$ or $2$ dark pion decays within its fiducial volume.
% The acceptance accounts for all dark pions in each simulated event.
% The corresponding expected signal yield is
% $N_s^{(\geq n)}=\mathcal{L}\,\sigma_{\mathrm{sig}}A_{\geq n}$,
% where $\mathcal{L}$ is the integrated luminosity assumed for that
% detector and $\sigma_{\mathrm{sig}}$ is the cross section for the
% signal process under consideration. We assume unit reconstruction
% efficiency for signal vertices within the fiducial volume and draw
% the sensitivity contours at $N_s^{(\geq n)}=3$ under the idealized
% background-free assumption. The projected reach for the individual
% production channels is discussed in Sec.~\ref{sec:unflavoured_results}.

\subsection{The flavoured dark QCD scenario}

%13TeV
% We extend the EJ analysis to the Aligned, ``12'', ``13'',
% and ``23'' scenarios with $m_{\pi_D}=5$ and
% $10~\mathrm{GeV}$.
% We consider mediator pair production,
% $pp\to X X^\dagger$, corresponding to Channel~(1).
% The signal simulation incorporates the mediator branching
% fractions and the species-dependent dark pion decays
% of each benchmark.

We extend the $13~\mathrm{TeV}$ EJ analysis to the flavoured 
Aligned, ``12'', ``13'', and ``23'' benchmarks at 
$m_{\pi_D}=5$ and $10~\mathrm{GeV}$. The signal simulation
incorporates the flavour-dependent mediator decay
branching fractions into up-type quarks ($u$, $c$, and $t$ when
kinematically accessible), as well as the species-dependent dark
pion decay lengths and final states characteristic of each benchmark.

% For the $13~\mathrm{TeV}$ analysis, we use the same
% reconstruction procedure and CMS unflavoured
% \texttt{u-tag}/\texttt{u-set} selections as in the
% preceding analysis.Signal events with and without top quarks are analysed
% inclusively using the same trigger and event selection.
% The acceptance is recalculated for each flavoured
% benchmark, accounting for its final-state flavour
% composition and dark pion lifetime spectrum.
% We parameterize the scan by $c\tau_{\min}$, the shortest
% proper decay length among the dark pion species.
% Once this value is specified, the remaining proper
% decay lengths are assigned according to the relative
% lifetimes predicted by the model.

% We parameterize the lifetime scan by $c\tau_{\min}$,
% the shortest proper decay length among the dark pion
% species. The remaining proper decay lengths are set
% by the lifetime ratios predicted for each benchmark.
% Appendix~\ref{appendix:flavoured_ej_lifetime} presents an
% alternative scan in $c\tau_{\max}$ for the Aligned
% benchmark with $m_{\pi_D}=5$ and $10$~GeV, using the
% CMS flavour-aligned EJ selection at $13~\mathrm{TeV}$~\cite{CMS:2024gxp}.

For comparison with the CMS flavour-aligned EJ
analysis~\cite{CMS:2024gxp},
Appendix~\ref{appendix:flavoured_ej_lifetime}
presents a scan in $c\tau_{\max}$ for the Aligned
benchmark with $m_{\pi_D}=5$ and $10~\mathrm{GeV}$.
The large lifetime hierarchies in the up-type portal
imply that the investigated $c\tau_{\max}$ range can
correspond to very short proper decay lengths
for the shortest-lived dark pion species.
To explore the regime in which these species can
also produce displaced decays, we parameterize the
lifetime scan by $c\tau_{\min}$ in the main text.

At $13~\mathrm{TeV}$, we retain the reconstruction
procedure and CMS \texttt{u-tag}/\texttt{u-set}
strategy used in the unflavoured analysis to probe
the displaced visible component of the flavoured dark showers.
The signal acceptance is recalculated for each
flavoured benchmark, accounting for its final-state
flavour composition and full dark pion lifetime spectrum.
Signal events with and without top quarks are analysed
inclusively using the same trigger and event selection.
Details of the recast validation are provided in
Appendix~\ref{appendix:EJ_tracking}.

We evaluate the sensitivity at $138~\mathrm{fb}^{-1}$
and perform a luminosity-only projection to
$3000~\mathrm{fb}^{-1}$ at the same collision energy.
The background estimates, luminosity scaling, and
statistical prescription follow the unflavoured analysis.
The signal yields are evaluated using the mediator-pair
production cross section and the corresponding
acceptances, with the mediator decay branching fractions
incorporated in the signal samples.
The acceptance $A_i$ includes the branching fractions
represented in the signal sample and the reconstruction
and selection efficiency.
We obtain the sensitivity contours from $Z_{\max}=1.96$. 
% An alternative calculation using $c\tau_{\max}$ and
% the CMS flavour-aligned selections is presented in
% Appendix~\ref{appendix:flavoured_ej_lifetime}.

%14TeV
% We develop a dedicated analysis at
% $\sqrt{s}=14~\mathrm{TeV}$ with an integrated luminosity
% of $3000~\mathrm{fb}^{-1}$.
% The signal scenarios and mass benchmarks are unchanged,
% and the lifetime scan is again parameterized by
% $c\tau_{\min}$.
% We retain the $R$ tracking prescription and design
% separate EJ tags, kinematic selection sets, and event
% cutflows at $14~\mathrm{TeV}$ using simulated signal
% and background samples.

% 14 TeV
Building on the conventional EJ selection,
we develop a dedicated SVEJ analysis at
$\sqrt{s}=14~\mathrm{TeV}$ with an integrated
luminosity of $3000~\mathrm{fb}^{-1}$.
The signal scenarios and mass benchmarks are unchanged,
and the lifetime scan is again parameterized by
$c\tau_{\min}$.
To exploit the semivisible component of the signal,
we supplement displacement-based jet tagging with
jet-shape and kinematic requirements, including
transverse-mass observables constructed from the
SVEJ candidates and the missing transverse momentum.
We design channel-specific tagging criteria, kinematic selection
sets, and event cutflows using simulated signal
and background samples.

For this analysis, we divide the signal into two categories
according to the mediator decays: Top events contain at least
one top quark or antiquark, whereas noTop events contain neither.
This classification is made using the generator-level event record.
The signal acceptances in both categories are normalized to
the total number of generated mediator-pair events.
The decay products of top quarks modify the jet and lepton
content and the missing transverse momentum, motivating
separate selections for the two channels.
We use top-quark production and QCD multijet samples to study
the backgrounds in the Top and noTop channels, respectively.
Each signal category and its corresponding background sample
are analyzed using a dedicated event selection.
Cross-category contributions are not included in the
present sensitivity estimates. 

Background samples are generated with
\texttt{PYTHIA~8.318} at $\sqrt{s}=14~\mathrm{TeV}$.
The noTop sample uses \texttt{HardQCD:all = on}
with a hard-process transverse-momentum threshold
of $\hat p_T>80~\mathrm{GeV}$.
The Top sample uses \texttt{Top:all = on}
with $\hat p_T>20~\mathrm{GeV}$, including the
top-pair and single-top processes enabled by this setting.
Each generation run is configured for $10^6$ events.
These generator-level thresholds are distinct from
the reconstructed-jet selection requirements. 
Final-state radiation, multiparton interactions,
and hadronization are enabled for both background samples.
The proper decay lengths of $B^0$, $B^+$, $B_s^0$,
and $B_c^+$ are set to $0.4557$, $0.4914$,
$0.4545$, and $0.1530~\mathrm{mm}$, respectively.
Heavy-flavour decays can produce displaced tracks
and contribute to the background passing the SVEJ selection.
Within each channel, signal and background events
are processed using the same reconstruction prescription.

%detector simulation
We use a parameterized reconstruction for both signal and
background events. The $R$ tracking prescription retained from
the 13~TeV analysis is used to model the reconstruction of
displaced tracks. Hadronic jets are clustered from the visible
final-state particles, and the missing transverse momentum
$\vec{p}_T^{\,\mathrm{miss}}$ is calculated using visible particles
within $|\eta|<4.9$. The reconstructed objects are then used in
the trigger and offline selections described below.

Following Ref.~\cite{Chen:2025btv}, we apply lepton
isolation to suppress contributions from non-prompt
leptons from heavy-flavour hadron decays.
% We apply lepton isolation to suppress contributions from
% heavy-flavour hadron decays. 
Electron and muon candidates must
satisfy $p_T>10~\mathrm{GeV}$ with $|\eta|<2.5$ and $|\eta|<2.4$,
respectively. For a lepton candidate $\ell$, we define the
relative isolation as
\begin{equation}
  I_{\mathrm{rel}}(\ell)=
  \frac{1}{p_{T,\ell}}
  \sum_{\substack{i\ne\ell\\ \Delta R(i,\ell)<0.5}} p_{T,i},
  \label{eq:flavoured_ej_lepton_isolation}
\end{equation}
where the sum runs over visible particles other than the
lepton candidate. Electrons and muons are classified as isolated
if $I_{\mathrm{rel}}<0.12$ and $I_{\mathrm{rel}}<0.25$, respectively. 

% Trigger
We model the trigger response using four kinematic branches.
The $H_T$ and missing-transverse-momentum branches are used in
both channels and require $H_T>900~\mathrm{GeV}$ and
$p_T^{\mathrm{miss}}>200~\mathrm{GeV}$, respectively.
The $H_T$ threshold is inspired by the CMS EJ
search~\cite{CMS:2018bvr}, while the $p_T^{\mathrm{miss}}$
threshold follows the offline selection of the displaced-shower
search~\cite{CMS:2021juv}.

The noTop channel also uses single-jet and dijet branches.
The single-jet branch requires at least one jet with
$p_T>520~\mathrm{GeV}$ and $|\eta|<2.4$.
The dijet branch requires two jets, each with
$p_T>128~\mathrm{GeV}$ and $|\eta|<2.4$, with
$|\eta_{j_1}-\eta_{j_2}|<1.6$.
These thresholds are guided by the CMS Phase-2 DAQ and HLT
report~\cite{Zabi:2020gjd,CMS:Phase2DAQHLT2021}.
For the dijet branch, we retain the reference kinematic
requirements but omit the online $b$-tagging requirement.
These branches define a simplified trigger model without
an explicit simulation of online reconstruction or trigger turn-on.
The reference study does not establish the bandwidth feasibility
of the dijet path with online $b$-tagging removed.

\begin{figure}[tbp]
  \centering
  \includegraphics[width=0.85\linewidth]{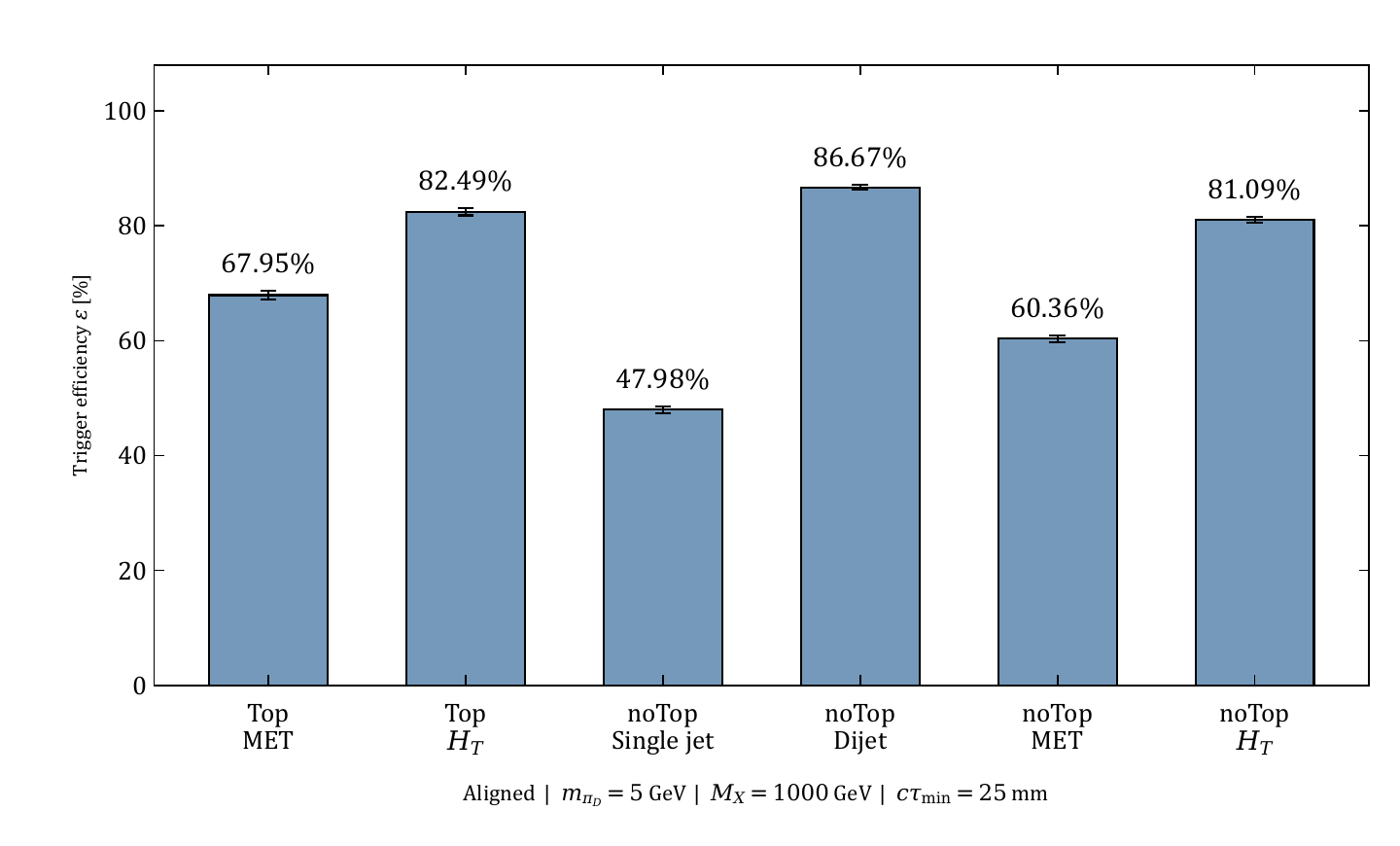}
  \caption{
    Efficiencies of the individual kinematic trigger requirements
    for the Top and noTop signal categories at
    $\sqrt{s}=14~\mathrm{TeV}$.
    Within each channel, events are accepted if they satisfy
    at least one of the applicable branches.
  }
  \label{fig:flavoured_trigger_efficiency_14tev}
\end{figure}

Top events are required to pass either the $H_T$ or
missing-transverse-momentum branch.
For noTop events, the single-jet and dijet branches
are included in the logical OR as additional alternatives.
Figure~\ref{fig:flavoured_trigger_efficiency_14tev}
shows the efficiencies of the individual requirements.
For the benchmark shown, the $H_T$ requirement
gives the highest individual trigger efficiency
in the Top channel, whereas the dijet requirement
is the most efficient in the noTop channel.
The missing-transverse-momentum requirement is more
efficient for Top than for noTop events, consistent
with the neutrino contribution from leptonic $W$ decays.
The combined efficiency is evaluated from the event-level
logical OR, rather than by adding the individual efficiencies. 

After the trigger selection, both channels require
at least one jet with $p_T>50~\mathrm{GeV}$ and $|\eta|<2.4$.
The Top selection targets leptonic top decays,
$t\to bW\to b\ell\nu$ with $\ell=e,\mu$,
including the charge-conjugate decays.
It requires at least one tagged $b$-jet with
$p_T>25~\mathrm{GeV}$ and $|\eta|<2.5$.
At least one selected electron with $p_T>25~\mathrm{GeV}$
and $|\eta|<2.5$, or muon with $p_T>25~\mathrm{GeV}$
and $|\eta|<2.4$, is also required.
The highest-$p_T$ selected $b$-jet and lepton must satisfy
$\Delta R(b,\ell)>0.4$ and $m_{b\ell}<200~\mathrm{GeV}$,
with these requirements adapted from
Ref.~\cite{Chang:2014rfa}.
The noTop selection instead vetoes isolated electrons and muons.
In the Top channel, a higher transverse-momentum
threshold of 100~GeV is applied to jets matched
to generator-level dark quarks within
$\Delta R<0.4$.
This truth-assisted prescription is adopted
for the phenomenological analysis.
% Complete the noTop lepton-veto definition with the implemented
% pT, eta, and isolation requirements before finalizing the manuscript.

%\paragraph{Displacement-based EJ tagging.}

\begin{figure}[tbp]
  \centering
  \includegraphics[width=0.48\linewidth]
    {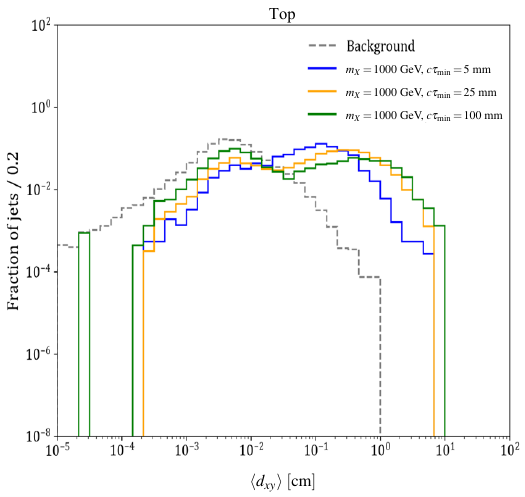}
  \hfill
  \includegraphics[width=0.48\linewidth]
    {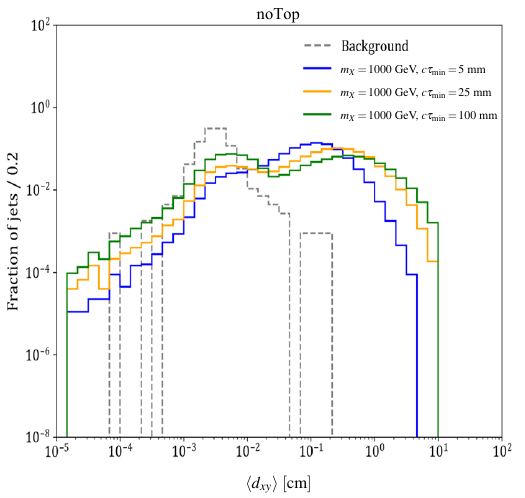}
  \caption{
    Signal and background distributions of
    $\langle d_{xy}\rangle$ in the Top (left)
    and noTop (right) channels at
    $\sqrt{s}=14~\mathrm{TeV}$.
    The signal benchmarks have
    $m_{\pi_D}=5~\mathrm{GeV}$,
    $m_{X}=1000~\mathrm{GeV}$, and
    $c\tau_{\min}=5$, $25$, and $100~\mathrm{mm}$.
  }
  \label{fig:flavoured_ej_dxy_14tev}
\end{figure}

\begin{figure}[tbp]
  \centering
  % \includegraphics[width=0.48\linewidth]{noTop-EJG-alpha3D-DN4-Mx1000.pdf}
  % \hfill
  % \includegraphics[width=0.48\linewidth]{noTop-EJG-alpha3D-DN12-Mx1000.pdf}
  % \par\medskip
  % \includegraphics[width=0.48\linewidth]{Top-EJG-alpha3D-DN4-Mx1000.pdf}
  % \hfill
  % \includegraphics[width=0.48\linewidth]{Top-EJG-alpha3D-DN12-Mx1000.pdf}
  \includegraphics[width=\linewidth]{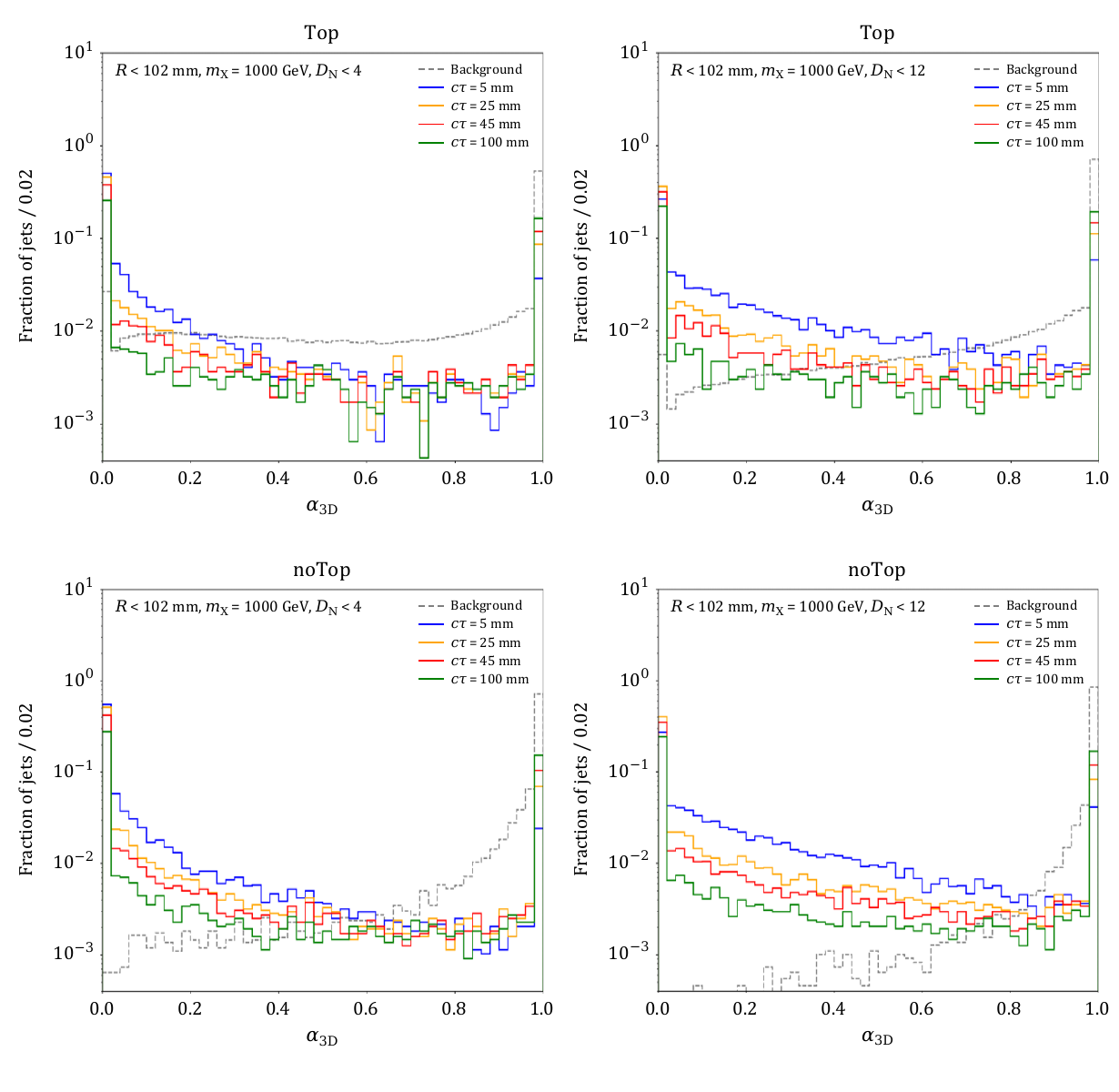}
  \caption{Signal and background $\alpha_{3D}$ distributions in the Top
  (upper row) and noTop (lower row) channels at $\sqrt{s}=14~\mathrm{TeV}$.
  The left and right columns use $D_N^{\max}=4$ and $12$, respectively.
  Signal benchmarks have $m_{\pi_D}=5~\mathrm{GeV}$,
  $m_{X}=1000~\mathrm{GeV}$, and
  $c\tau_{\min}=5$, $25$, and $100~\mathrm{mm}$.}
  \label{fig:flavoured_ej_alpha_14tev}
\end{figure}

After the trigger selection and channel-specific
preselection, we identify the emerging component
of the SVEJ signal using the median unsigned
transverse impact parameter $\langle d_{xy}\rangle$
and the prompt-track fraction $\alpha_{3D}$.
Jets satisfying the displacement-based tagging
requirements are referred to as SVEJ candidates in the following analysis.
Their definitions are given in Appendix~\ref{appendix:EJ_selection_validation},
where $\langle d_{xy}\rangle$ is denoted by $\langle IP_{2D}\rangle$.
We retain $d_z^{\max}=5.0~\mathrm{cm}$ and test
$D_N^{\max}=4$, $8$, $10$, and $12$,
extending the values $4$, $8$, and $12$ used in
the CMS unflavoured EJ tagging criteria~\cite{CMS:2024gxp}. 
Figure~\ref{fig:flavoured_ej_dxy_14tev} shows the
$\langle d_{xy}\rangle$ distributions in the noTop and Top channels.
Figure~\ref{fig:flavoured_ej_alpha_14tev}
compares the $\alpha_{3D}$ distributions for
$D_N^{\max}=4$ and $12$.
In the samples studied, increasing $D_N^{\max}$
over the tested values improves the separation
between signal and background.
We show representative distributions at
$m_{\pi_D}=5~\mathrm{GeV}$ and
$m_{X}=1000~\mathrm{GeV}$, with
$c\tau_{\min}=5$, $25$, and $100~\mathrm{mm}$.
The other mass points examined show similar
qualitative behaviour. We adopt $D_N^{\max}=12$ and define three sets
of displacement-based tagging criteria for each channel,
as summarized in Tables~\ref{tab:top-tags}.
% and~\ref{tab:noTop-tags}.
Each set imposes simultaneous requirements on
$\langle d_{xy}\rangle$ and $\alpha_{3D}$.

\begin{table}[tbp]
  \centering
  \caption{
    Displacement-based tagging criteria for the SVEJ analysis for the
    Top and noTop channels.
    The $|d_z|$ requirement defines the associated
    track collection, while the $D_N$ threshold
    defines the prompt-track contribution to
    $\alpha_{3D}$.
  }
  \label{tab:top-tags}
  \begin{tabular}{lcccc}
    \hline
    Tag name
    & $|d_z|$ [cm] $(<)$
    & $D_N$ $(<)$
    & $\langle d_{xy}\rangle$ [cm] $(>)$
    & $\alpha_{3D}$ $(<)$ \\
    \hline
    \texttt{Top-tag1} & 5.0 & 12 & $10^{-1.9}$ & 0.70 \\
    \texttt{Top-tag2} & 5.0 & 12 & $10^{-1.8}$ & 0.45 \\
    \texttt{Top-tag3} & 5.0 & 12 & $10^{-1.8}$ & 0.30 \\
    \hline
    \texttt{noTop-tag1} & 5.0 & 12 & $10^{-2.0}$ & 0.85 \\
    \texttt{noTop-tag2} & 5.0 & 12 & $10^{-2.3}$ & 0.80 \\
    \texttt{noTop-tag3} & 5.0 & 12 & $10^{-2.3}$ & 0.75 \\    
    \hline
  \end{tabular}
\end{table}

% \begin{table}[tbp]
%   \centering
%   \caption{
%     Displacement-based EJ tagging criteria for the
%     noTop channel.
%     The column definitions follow
%     Table~\ref{tab:top-tags}.
%   }
%   \label{tab:noTop-tags}
%   \begin{tabular}{lcccc}
%     \hline
%     Tag name
%     & $|d_z|$ [cm] $(<)$
%     & $D_N$ $(<)$
%     & $\langle d_{xy}\rangle$ [cm] $(>)$
%     & $\alpha_{3D}$ $(<)$ \\
%     \hline
%     \texttt{noTop-tag1} & 5.0 & 12 & $10^{-2.0}$ & 0.85 \\
%     \texttt{noTop-tag2} & 5.0 & 12 & $10^{-2.3}$ & 0.80 \\
%     \texttt{noTop-tag3} & 5.0 & 12 & $10^{-2.3}$ & 0.75 \\
%     \hline
%   \end{tabular}
% \end{table}

%\paragraph{Kinematic selection.}

We next optimize the event-level kinematic selection by examining $H_T$, $p_T^{\mathrm{miss}}$, and the transverse momenta of the four leading analysis jets. Here, $H_T$ is defined as the scalar $p_T$ sum of all reconstructed analysis jets in the event, rather than only the SVEJ candidates, with jets ordered by decreasing $p_T$. These kinematic distributions depend predominantly on the mediator mass $m_{X}$, while exhibiting milder sensitivity to $m_{\pi_D}$ or $c\tau_{\min}$. To streamline the main presentation, the corresponding distributions of $H_T$, $p_T^{\mathrm{miss}}$, and the individual jet $p_T$ spectra are compiled in Appendix~\ref{appendix:collider_supplementary_figures} for representative benchmarks ($m_{X}=1000, 1500, 2000, 2500~\mathrm{GeV}$ at $m_{\pi_D}=5~\mathrm{GeV}$ and $c\tau_{\min}=25~\mathrm{mm}$). 

The $m_{X}=1000$ and $1500~\mathrm{GeV}$ benchmarks guide the determination of two kinematic selection sets for each channel, while higher-mass points illustrate the evolution of the kinematic spectra. The chosen thresholds are summarized in Table~\ref{tab:selection-sets}. In addition to the jet $p_T$ and $H_T$ requirements, we introduce a selection on $p_T^{\mathrm{miss}}$ ($>120$ and $>140~\mathrm{GeV}$ in the Top channel, and $>40~\mathrm{GeV}$ in the noTop channel) to further suppress the multijet background while retaining high signal efficiency. Each set is evaluated in conjunction with the three channel-specific tags ($k=1,2,3$), requiring at least two of the four leading analysis jets to pass the assigned tag. This configuration yields six tag--selection combinations per channel.

\begin{table}[tbp]
  \centering
  \small
  \begingroup
  \setlength{\tabcolsep}{4pt}
  \caption{
  Kinematic selection sets for the Top and noTop
  channels of the $14~\mathrm{TeV}$ SVEJ analysis.
  All thresholds are in GeV, and jets are ordered
  by decreasing transverse momentum.
  Each selection set is evaluated with each of the
  three corresponding displacement-based jet tags
  ($k=1,2,3$).}
    At least two of the four leading analysis jets
    must pass the assigned tag.
  
  \label{tab:selection-sets}
  \begin{tabular}{lccccccc}
    \toprule
    Selection set
    & $H_T$ $(>)$
    & $p_T(j_1)$ $(>)$
    & $p_T(j_2)$ $(>)$
    & $p_T(j_3)$ $(>)$
    & $p_T(j_4)$ $(>)$
    & $p_T^{\mathrm{miss}}$ $(>)$
    & Jet tag \\
    \hline
    \texttt{Top-set1}
    & 650  & 220 & 140 & 100 & 70  & 120 & \texttt{Top-tag}$k$ \\
    \texttt{Top-set2}
    & 1000 & 270 & 170 & 110 & 80  & 140 & \texttt{Top-tag}$k$ \\
    \hline
    % \midrule
    \texttt{noTop-set1}
    & 1000 & 350 & 250 & 180 & 130 & 40  & \texttt{noTop-tag}$k$ \\
    \texttt{noTop-set2}
    & 1250 & 480 & 320 & 210 & 140 & 40  & \texttt{noTop-tag}$k$ \\
    \hline

    % \texttt{top-set1}
    % & 650 & 220 & 140 & 100 & 70 
    % & \texttt{top-tag}$k$ \\
    % \texttt{top-set2}
    % & 1000 & 270 & 170 & 110 & 80
    % & \texttt{top-tag}$k$ \\
    % \hline
    % \texttt{noTop-set1}
    % & 1000 & 350 & 250 & 180 & 130
    % & \texttt{noTop-tag}$k$ \\
    % \texttt{noTop-set2}
    % & 1250 & 480 & 320 & 210 & 140
    % & \texttt{noTop-tag}$k$ \\
    % \hline
  \end{tabular}    
  \endgroup
\end{table}

%\paragraph{Jet-girth requirement.}

After the kinematic selection and displacement-based
EJ tagging, we impose an additional requirement
on the angular spread of the associated tracks.
Following the definition used in the CMS
flavour-aligned analysis~\cite{CMS:2024gxp},
the track-based jet girth is
% \begin{equation}
%   \text{Jet girth} = \frac{\sum_i p_{\mathrm{T},i} \, \Delta R(i, \mathrm{jet})}{\sum_i p_{\mathrm{T},i}} \,,
%   \label{eq:flavoured_ej_girth}
% \end{equation}
% where $\mathcal{T}_j$ is the associated track collection
% and $\Delta R(k,j)$ is the angular distance between
% track $k$ and the jet axis.
% The sums include all associated tracks, rather than
% only those classified as displaced.
% The observable measures their
% transverse-momentum-weighted angular spread.

\begin{equation}
  g_j =
  \frac{\sum_{k\in\mathcal{T}_j}
  p_{\mathrm{T},k}\,\Delta R(k,j)}
  {\sum_{k\in\mathcal{T}_j}p_{\mathrm{T},k}}\,,
  \label{eq:flavoured_ej_girth}
\end{equation}
where $\mathcal{T}_j$ is the associated track collection
and $\Delta R(k,j)$ is the angular distance between
track $k$ and the jet axis.
The sums include all associated tracks, rather than
only those classified as displaced.
The observable measures their
transverse-momentum-weighted angular spread. 

\begin{figure}[tbp]
  \centering
  \begin{minipage}[t]{0.48\linewidth}
    \centering
    % Replace with the actual noTop girth figure filename.
    \includegraphics[width=\linewidth]
    {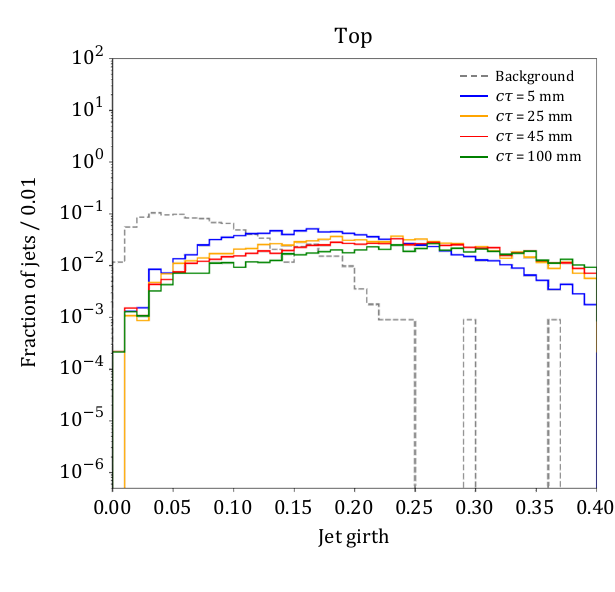}
  \end{minipage}
  \hfill
  \begin{minipage}[t]{0.48\linewidth}
    \centering
    % Replace with the actual Top girth figure filename.
    \includegraphics[width=\linewidth]
    {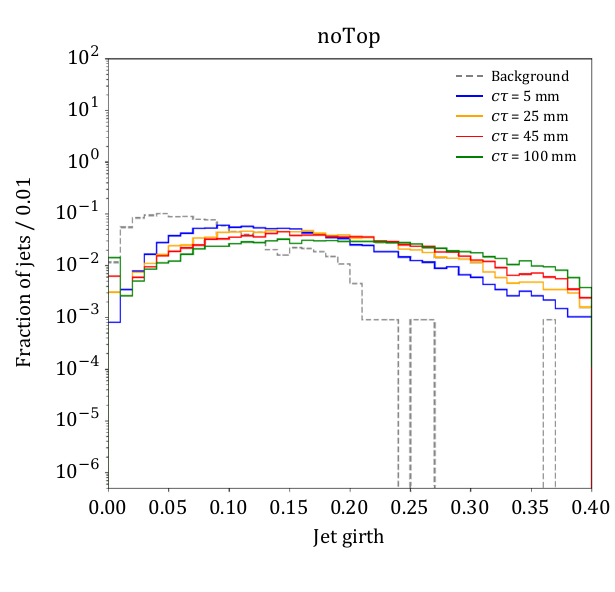}
  \end{minipage}
\caption{
  Signal and background jet-girth distributions
  in the Top (left) and noTop (right) channels
  at $\sqrt{s}=14~\mathrm{TeV}$.
  The signal benchmarks have
  $m_{X}=1000~\mathrm{GeV}$ and
  $c\tau_{\min}=5$, $25$, $45$, and
  $100~\mathrm{mm}$.
}
  \label{fig:flavoured_ej_girth_14tev}
\end{figure}

Figure~\ref{fig:flavoured_ej_girth_14tev} compares the
signal and background jet-girth distributions in the
noTop and Top channels.
As for the displacement-based tagging observables,
the signal distributions show only a mild dependence
on the mediator mass over the benchmarks examined.
We therefore fix $m_{X}=1000~\mathrm{GeV}$ and
show the distributions for
$c\tau_{\min}=5$, $25$, $45$, and $100~\mathrm{mm}$. 
The background is concentrated at smaller girth values,
whereas the signal distributions are broader and extend
to larger values.
Guided by this separation, we impose the relatively
loose requirement  $g_j>0.10$ on both selected SVEJ candidates.
This requirement suppresses the background at small
girth while retaining a substantial fraction of the
signal across the lifetime benchmarks considered.
It is applied after the kinematic selection as an
additional requirement on the displacement-tagged SVEJ candidates. 

%14TeV 

\begin{figure}[tbp]
  \centering
  \includegraphics[width=0.94\textwidth]{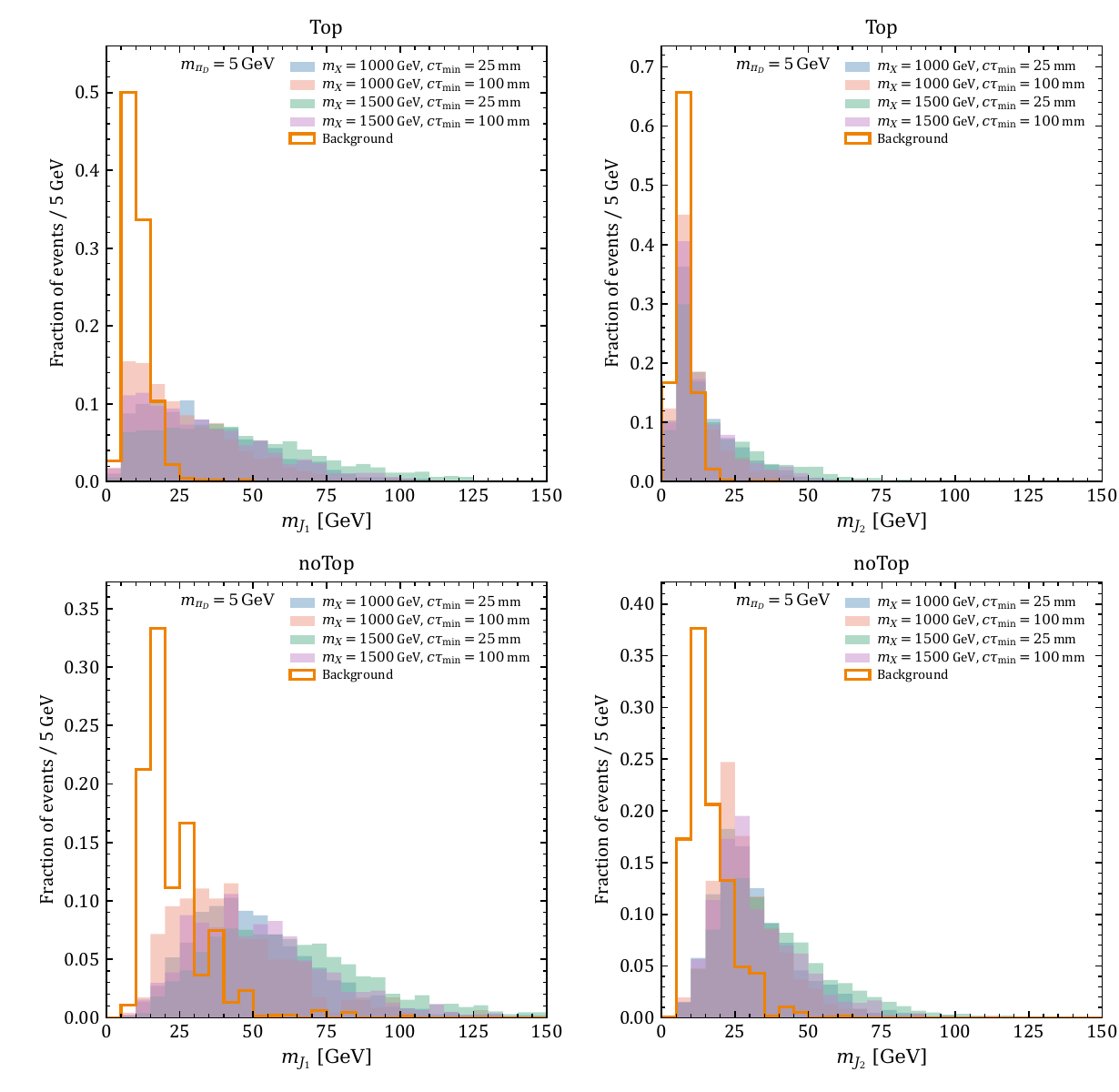}
  \caption{Jet mass distributions of the leading (left) and subleading (right) SVEJ candidates at $\sqrt{s}=14~\mathrm{TeV}$. The upper and lower panels compare signal and background in the Top and noTop channels, respectively.}
  \label{fig:ej_mass_top_noTop}
\end{figure}

Figure~\ref{fig:ej_mass_top_noTop} displays the jet mass ($m_J$) distributions of the leading ($J_1$) and subleading ($J_2$) SVEJ candidates in the Top and noTop channels. The $m_J$ reflects the scale of intra-jet radiation and the mass of the clustered constituents~\cite{Park:2017rfb}. In the noTop channel, the SM background consists primarily of light quarks and gluons, yielding narrow jets with masses concentrated near zero, whereas the higher dark confinement scale ($\Lambda_D=10~\mathrm{GeV}$), massive dark pions ($m_{\pi_D}=5~\mathrm{GeV}$), and wide-angle dark radiation push the signal SVEJ candidates to significantly larger masses. This pronounced separation motivates the lower bounds ($m_{J_1}>40~\mathrm{GeV}$ and $m_{J_2}>20~\mathrm{GeV}$) applied in the noTop selection of Cut~6. Conversely, in the Top channel, resolved jets from hadronic top decays ($t\to bW\to bq\bar q'$) populate the low-mass background region, which substantially overlaps with the broader mass spectrum of the Top signal, thereby limiting the discrimination power of the jet mass and leading us to omit explicit $m_J$ requirements in this channel.

\begin{figure}[tbp]
  \centering
  \includegraphics[width=0.94\textwidth]{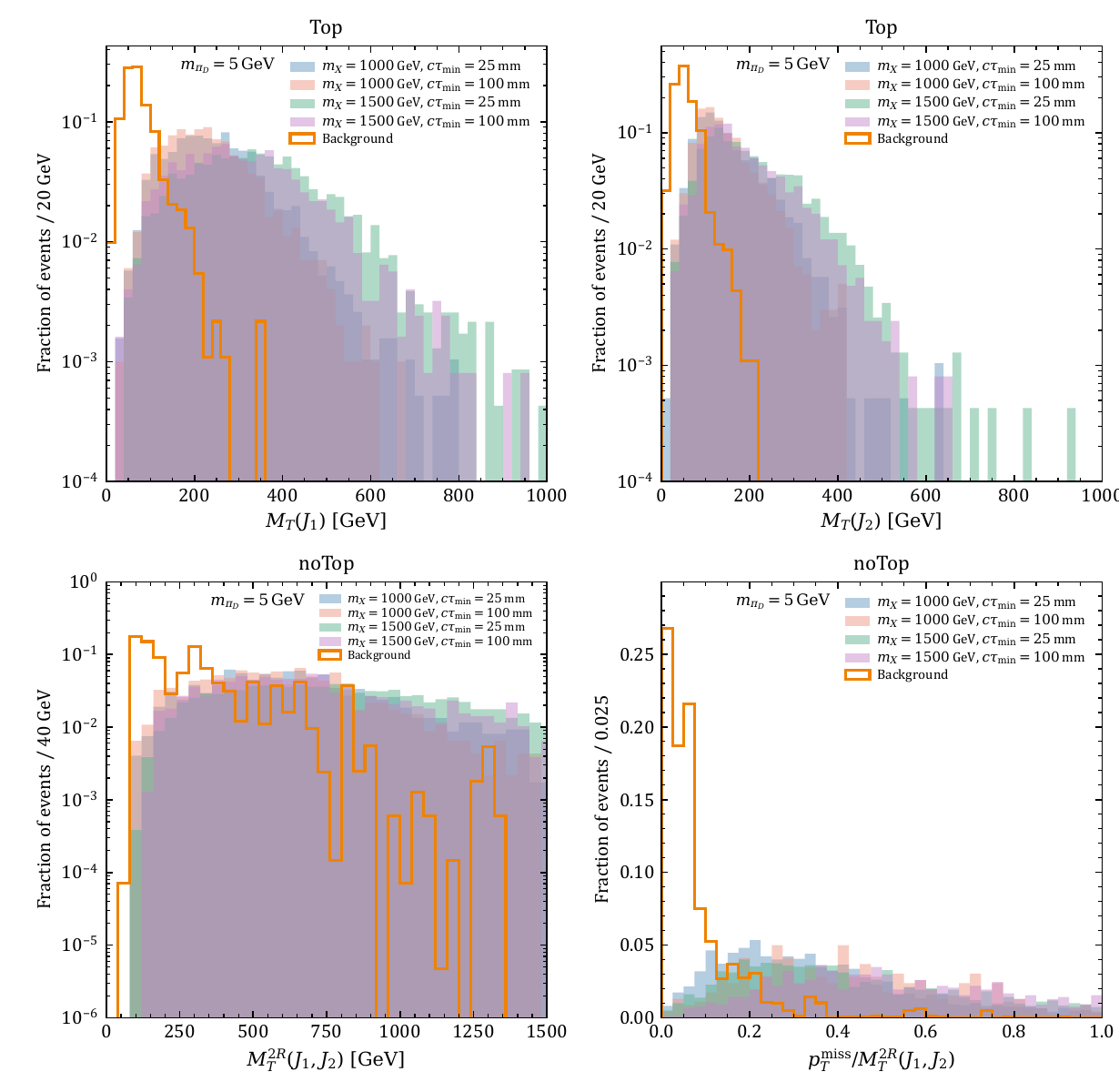}
  \caption{Signal and background distributions of transverse-mass observables at $\sqrt{s}=14~\mathrm{TeV}$. 
  The upper panels show the single-jet scalar transverse 
  masses $M_T(J_1)$ and $M_T(J_2)$ for the Top channel, while the lower panels
  show the dijet transverse mass $M_T(J_1,J_2)$ and the ratio $p_T^{\rm miss}/M_T(J_1,J_2)$ for the noTop channel.
  % The upper panels show the dijet transverse mass $M_T(J_1, J_2)$ (left) and the ratio $p_T^{\mathrm{miss}}/M_T(J_1, J_2)$ (right) in the noTop channel. The lower panels show the single-jet scalar transverse masses $M_T(J_1)$ (left) and $M_T(J_2)$ (right) in the Top channel.
  }
  \label{fig:single_ej_mt_top_noTop}
\end{figure}

Based on the SVEJ nature of our dark jets and motivated by the constructions in Refs.~\cite{Lu:2023gjk, Cohen:2015toa}, we combine the EJ kinematics with the missing transverse momentum magnitude, $p_T^{\mathrm{miss}}=|\vec p_T^{\,\mathrm{miss}}|$. For a single SVEJ candidate $J_i$ ($i=1,2$), we define the scalar transverse mass as
\begin{equation}
  M_T(J_i) = \sqrt{m_{J_i}^2 + 2p_T^{\mathrm{miss}}\left(\sqrt{m_{J_i}^2 + p_{T,J_i}^2} - p_{T,J_i}\right)} .
  \label{eq:single_ej_mt_14tev}
\end{equation}
For the system formed by the two leading SVEJ candidates $(J_1, J_2)$, with combined four-momentum $p_{J_1J_2}=p_{J_1}+p_{J_2}$, invariant mass $m_{J_1J_2}^2=p_{J_1J_2}^2$, and transverse momentum $\vec p_{T,J_1J_2}=\vec p_{T,J_1}+\vec p_{T,J_2}$, the dijet transverse mass follows Eq.~(4) of Ref.~\cite{Cohen:2015toa}:
\begin{equation}
  M_T^2(J_1, J_2) = m_{J_1J_2}^2 + 2\left[ \sqrt{m_{J_1J_2}^2+|\vec p_{T,J_1J_2}|^2}\,p_T^{\mathrm{miss}} - \vec p_{T,J_1J_2}\cdot\vec p_T^{\,\mathrm{miss}} \right].
  \label{eq:dijet_mt_14tev}
\end{equation}
We examine both the transverse masses and
the dimensionless ratios of $p_T^{\mathrm{miss}}$ to these masses. Figure~\ref{fig:single_ej_mt_top_noTop} displays the distributions corresponding to the observables utilized in Cut~6: the upper panels show the single-jet transverse masses $M_T(J_1)$ and $M_T(J_2)$ for the Top channel, while the lower panels show the dijet transverse mass $M_T(J_1, J_2)$ and the ratio $p_T^{\mathrm{miss}}/M_T(J_1, J_2)$ for the noTop channel.

We also investigated several alternative kinematic variables for the SVEJ signatures of our signals to explore further background rejection. First, we considered the stransverse mass $M_{T2}$~\cite{Franceschini:2022vck}, which partitions $\vec p_T^{\,\mathrm{miss}}$ between $J_1$ and $J_2$ under a massless test hypothesis ($\tilde m = 0~\mathrm{GeV}$), as well as the ratio $p_T^{\mathrm{miss}}/M_{T2}$. Second, we evaluated mixed dijet transverse masses $M_T(J_i, j_{\mathrm{SM},i})$ and ratios $p_T^{\mathrm{miss}}/M_T(J_i, j_{\mathrm{SM},i})$, pairing each SVEJ candidate with its closest non-tagged jet $j_{\mathrm{SM},i}$ in $\Delta R$. Finally, we tested the azimuthal separation $\Delta\phi(J_1,\vec p_T^{\,\mathrm{miss}})\in[0,\pi]$ and the razor variables $M_R(J_1, J_2)$ and $R^2(J_1, J_2)$ defined in Ref.~\cite{Cohen:2015toa}:
\begin{align}
  M_R(J_1, J_2) &= \sqrt{ \left(|\vec p_{J_1}|+|\vec p_{J_2}|\right)^2 - \left(p_{z,J_1}+p_{z,J_2}\right)^2 }, \label{eq:razor_mr_14tev}\\
  R^2(J_1, J_2) &= \frac{ p_T^{\mathrm{miss}}(p_{T,J_1}+p_{T,J_2}) - \vec p_T^{\,\mathrm{miss}}\cdot(\vec p_{T,J_1}+\vec p_{T,J_2}) }{2M_R^2(J_1, J_2)}. \label{eq:razor_r2_14tev}
\end{align}
In the samples studied, $M_{T2}$ and $\Delta\phi(J_1,\vec p_T^{\,\mathrm{miss}})$ suffer from severe signal--background overlap, while the razor variables and alternative dijet pairings offer negligible additional separation beyond the criteria selected in Cut~6. Consequently, their distributions are omitted and they are excluded from the final selection.

Cut~6 applies the channel-specific requirements jointly to each event after the displacement-based EJ selection and the jet-girth requirement. Applying the requirements event by event accounts for correlations among observables constructed from the same jets and missing transverse momentum. In noTop channel, it combines lower bounds on both SVEJ candidate masses ($m_{J_1}>40~\mathrm{GeV}$ and $m_{J_2}>20~\mathrm{GeV}$) with a requirement on the dijet transverse-mass ratio ($p_T^{\mathrm{miss}}/M_T(J_1, J_2)>0.1$). In Top, it requires minimum scalar transverse masses for both SVEJ candidates ($M_T(J_1)>120~\mathrm{GeV}$ and $M_T(J_2)>80~\mathrm{GeV}$). The complete sequential selection from Cut~1 to Cut~6 is summarized in Table~\ref{tab:selection_logic_top_noTop}.

% ---------------- Sequential event selection ----------------
\begin{table}[htbp]
\centering
\small
\begingroup
\renewcommand{\arraystretch}{1.4}
\setlength{\tabcolsep}{5pt}

\caption{
Sequential event selection cutflow for the Top and noTop
analysis channels at $\sqrt{s}=14~\mathrm{TeV}$.
The selection proceeds step-by-step from Cut 1 to Cut 6.
Details regarding jet-track association and individual
selection sets follow the text.
}
\label{tab:selection_logic_top_noTop}

\begin{tabular}{@{}
    p{0.6cm}
    p{\dimexpr(\linewidth-0.6cm-4\tabcolsep)/2\relax}
    p{\dimexpr(\linewidth-0.6cm-4\tabcolsep)/2\relax}
@{}}
\hline
\textbf{Cut}
& \textbf{Top channel}
& \textbf{noTop channel} \\
\hline

\textbf{1}
& $H_T>900~\mathrm{GeV}$ or
  $p_T^{\text{miss}}>200~\mathrm{GeV}$;\newline
  $\ge 1$ jet with $p_T>50~\mathrm{GeV}$,
  $|\eta|<2.4$;\newline
  $b$-tagging + lepton requirement
& Single/dijet, $H_T>900~\mathrm{GeV}$, or
  $p_T^{\text{miss}}>200~\mathrm{GeV}$;\newline
  $\ge 1$ jet with $p_T>50~\mathrm{GeV}$,
  $|\eta|<2.4$;\newline
  Isolated-lepton veto ($e,\mu$) \\
\hline

\textbf{2}
& $N_{\text{jets}}\ge 4$ with
  $p_T>20~\mathrm{GeV}$;\newline
  % $p_T(\text{dark jet})>100~\mathrm{GeV}$
  Remove dark-quark-matched jets with
  $p_T<100~\mathrm{GeV}$
& $N_{\text{jets}}\ge 4$ with
  $p_T>100~\mathrm{GeV}$ \\
\hline

\textbf{3}
& \multicolumn{2}{c}{
    \makecell[c]{
        4 leading jets passing jet-track association\\
        ($p_T^{\text{track}}>1~\mathrm{GeV}$,
        PV compatibility)
    }
} \\
\hline

\textbf{4}
& Pass \texttt{Top-set} requirements ($H_T$, $p_T^j$, $p_T^{\rm miss}$)
& Pass \texttt{noTop-set} requirements ($H_T$, $p_T^j$, $p_T^{\rm miss}$) \\
\hline

\textbf{5}
& \multicolumn{2}{c}{
    \makecell[c]{
        % $N_{\text{EJ}}\ge 2$ with jet girth $\ge 0.10$
        $N_{\text{tag}}\ge 2$ with jet girth $\ge 0.10$
for each tagged SVEJ candidate
    }
} \\
\hline

\textbf{6}
& $M_T(J_1)>120~\mathrm{GeV}$,\newline
  $M_T(J_2)>80~\mathrm{GeV}$
& $m_{J_1}>40~\mathrm{GeV}$, $m_{J_2}>20~\mathrm{GeV}$,\newline
  $p_T^{\mathrm{miss}}/M_T(J_1, J_2)>0.1$ \\
\hline
\end{tabular}

\endgroup
\end{table}

% CSC flavor-13TeV+14TeV

To complement the SVEJ search for the flavoured
benchmarks, we consider displaced showers from dark pion decays
in the CMS endcap muon system. As in the flavoured SVEJ analysis, we consider mediator pair production and parameterize
the lifetime scan by $c\tau_{\min}$. We set the proper decay
lengths of the individual dark pion species using the relative
lifetimes predicted for each benchmark. The CSC simulation includes 
all dark pion species considered in the flavoured analysis. 

At $\sqrt{s}=13~\mathrm{TeV}$, we apply the detector simulation
and the event and cluster selections described in
Sec.~\ref{sec:unflavor-search} to the inclusive flavoured signal
sample. We apply the isolated-lepton veto to all events, evaluate
the signal acceptance inclusively. 
%, and compute the expected yield using Eq.~\eqref{eq:csc_signal_yield}.
We use the same background-aware signal-yield thresholds
as in the unflavoured CSC analysis, $N_s=6$ for
$137~\mathrm{fb}^{-1}$ and $N_s=13.6$ for the
$3000~\mathrm{fb}^{-1}$ projection at the same energy.

For the $\sqrt{s}=14~\mathrm{TeV}$ projection, we retain the Top
and noTop signal categories introduced in the SVEJ analysis. 
We assign an event to the Top category if its generator
record contains a top quark or antiquark, and to the noTop
category otherwise. The CMS Phase-2 technical design report
describes the high-level trigger system~\cite{CMS:Phase2DAQHLT2021}.
We model the trigger selection using the kinematic requirements
described above for the SVEJ analysis. Here $H_T$ is the scalar
sum of the transverse momenta of all jets in the reconstructed
jet collection. For noTop events, we apply the single-jet
requirement to the first jet in that collection and the dijet
requirement to the first two jets. A noTop event passes the
trigger selection if it satisfies any of the single-jet, dijet,
$H_T$, or $p_T^{\mathrm{miss}}$ requirements.

For Top events, we introduce a $b\ell$ trigger branch. This branch
uses the first eligible tagged $b$-jet and the first eligible
isolated lepton, considering electron candidates before muon
candidates. At the analysis stage, both objects must satisfy
$p_T>25~\mathrm{GeV}$ and $|\eta|<2.5$. The selected pair must
satisfy $\Delta R(b,\ell)>0.4$ and $m_{b\ell}<200~\mathrm{GeV}$.
A Top event passes the trigger selection if it satisfies the
$b\ell$, $H_T$, or $p_T^{\mathrm{miss}}$ requirement.
The trigger selections are applied separately to the two
generator-level categories, without evaluating additional
acceptance from trigger branches exclusive to the other
category. 

After the trigger selection, we require at least one reconstructed
jet with $p_T>50~\mathrm{GeV}$ and $|\eta|<2.4$ in both categories.
We apply the isolated-lepton veto of
Sec.~\ref{sec:unflavor-search} to all events except those satisfying
the $b\ell$ branch. We then apply the same CSC cluster selection
as at $\sqrt{s}=13~\mathrm{TeV}$ and require at least one
surviving cluster.

We obtain the inclusive signal yield at $14~\mathrm{TeV}$ by
summing the yields in the two exclusive categories. At each
parameter point, we compute the inclusive acceptance by dividing
the total number of selected events across both categories by the
total number of generated signal events. For
$\mathcal{L}=3000~\mathrm{fb}^{-1}$, we draw the projected
sensitivity contour at $N_s=3$ under the idealized background-free
assumption~\cite{Chen:2025btv}. No dedicated background estimate is performed
for this modified selection at $14~\mathrm{TeV}$. 

% Far-flavor
To extend the sensitivity to longer dark pion lifetimes, we apply
the far-detector analysis of Sec.~\ref{sec:unflavor-search} to
mediator pair production in the flavoured benchmarks at
$\sqrt{s}=14~\mathrm{TeV}$. We use the same detector configurations,
integrated luminosities, and DV requirements.
In evaluating Eq.~\eqref{eq:far_decay_probability}, we assign each
dark pion its species-dependent proper decay length and include
the contributions of all species in the event acceptance.
We present the resulting sensitivity as a function of
$c\tau_{\min}$.

\section{Results}
\label{sec:results} 

% \subsection{Combined exclusion limits for the unflavoured scenario}
\subsection{Search sensitivities in the unflavoured scenario}
\label{sec:unflavoured_results} 

We present the results of the EJ, CSC cluster, and far-detector
searches for the unflavoured benchmarks with
$m_{\pi_D}=5~\mathrm{GeV}$. These searches probe dark pion decays
at different distances from the interaction point, from the inner
tracker to the CMS endcap muon system and the dedicated LLP detectors.

\begin{figure}[tbp]
  \centering
  % % 第一行：左右并排展示 Channel (1) 和 Channel (2)
  % \begin{subfigure}[b]{0.48\textwidth}
  %   \centering
  %   \includegraphics[width=\textwidth]{unflavor-EJ-1-u+c(R).pdf}
  % \end{subfigure}
  % \hfill
  % \begin{subfigure}[b]{0.48\textwidth}
  %   \centering
  %   \includegraphics[width=\textwidth]{unflavor-EJ-2-u(R).pdf}
  % \end{subfigure}
  
  % % 第二行：居中展示 Channel (3)
  % \begin{subfigure}[b]{0.48\textwidth}
  %   \centering
  %   \includegraphics[width=\textwidth]{unflavor-EJ-3-u(R).pdf}
  % \end{subfigure}

  \includegraphics[width=0.85\linewidth]{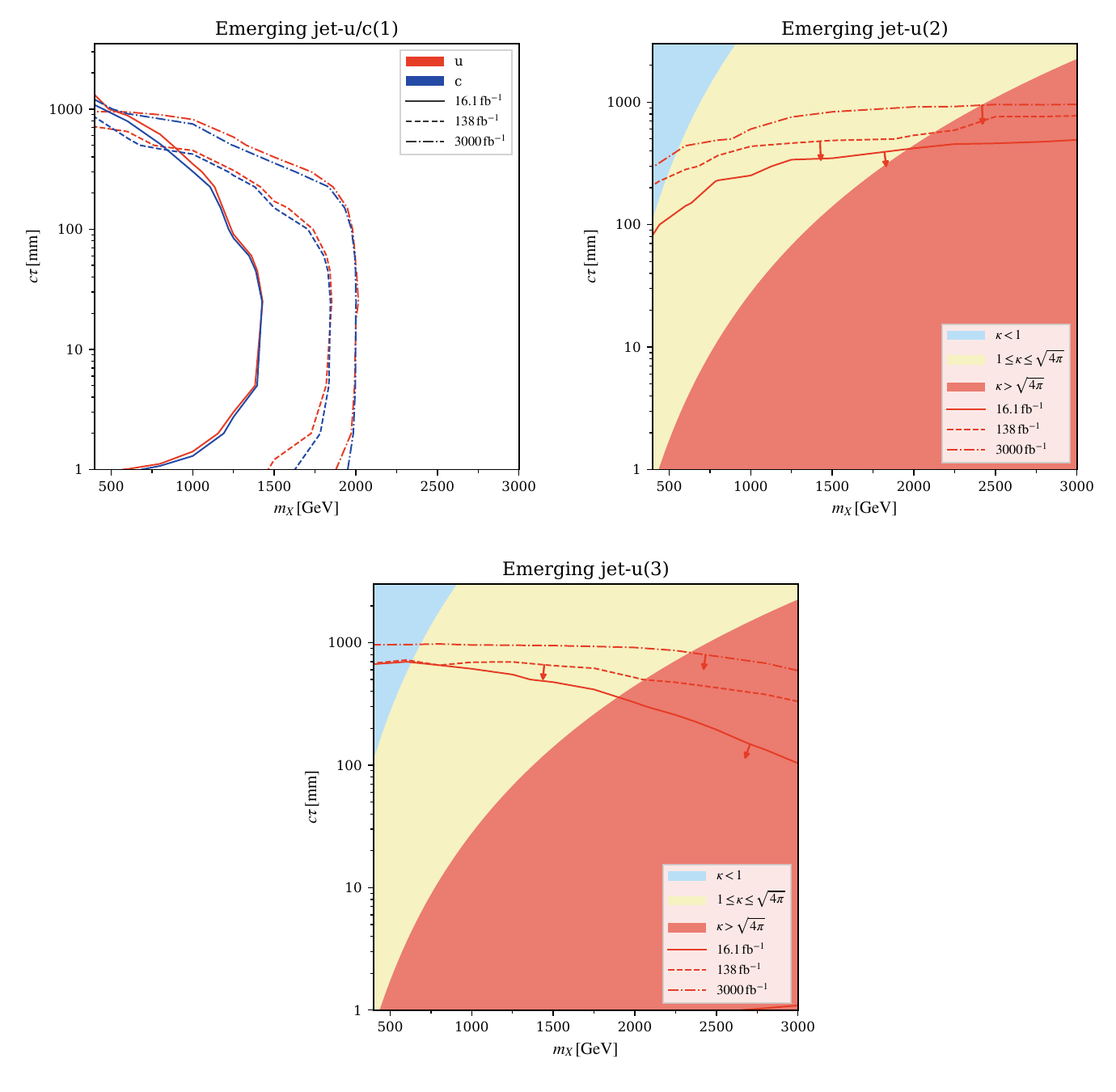}
  
\caption{
    Recast exclusion limits and sensitivity contours from the central 
    EJ search at $\sqrt{s}=13$~TeV across three 
    production channels, assuming $m_{\pi_D}=5$~GeV.
    Top-left: Mediator pair production [Channel (1)] for both 
    $u$-quark (red) and $c$-quark (blue) portals, where line styles 
    indicate integrated luminosities of $16.1$~fb$^{-1}$ (solid), 
    $138$~fb$^{-1}$ (dashed), and $3000$~fb$^{-1}$ 
    (dot-dashed, projected).
    The contours correspond to $R_{\max}=1$ for $16.1$~fb$^{-1}$ 
    and $Z_{\max}=1.96$ for $138$ and $3000$~fb$^{-1}$.
    Top-right: Direct production [Channel (2)] for the $u$-portal.
    Bottom: Associated production [Channel (3)] for the $u$-portal 
    (other portals are omitted as discussed in the text).
    For the coupling-dependent Channels (2) and (3), the underlying 
    color shading indicates the required coupling strength: 
    light blue ($\kappa \in [0,1]$), 
    light yellow ($\kappa \in (1,\sqrt{4\pi}]$), 
    and red ($\kappa > \sqrt{4\pi}$).
    The arrows indicate the regions satisfying the corresponding 
    exclusion or sensitivity criteria.
  }
  \label{fig:ej_unflavor}
\end{figure}

The projected sensitivity of the EJ search
is summarized in Figure~\ref{fig:ej_unflavor}.
For the QCD-driven mediator pair production[Channel~(1), top-left panel], 
both $u$- and $c$-quark portals exhibit strong and nearly identical projected sensitivity, reaching mediator masses of approximately $2.0~\mathrm{TeV}$ at HL-LHC luminosities ($3000$~fb$^{-1}$). 
In contrast, the non-resonant direct production
[Channel~(2)] and associated production [Channel~(3)]
presented in Figure~\ref{fig:ej_unflavor} depend explicitly
on the dark Yukawa coupling $\kappa$.
Within the QCD pair-production approximation adopted
for Channel~(1), the production cross section is
independent of $\kappa$.
At leading order, the direct and associated production
cross sections scale as $\sigma\propto\kappa^4$ and
$\sigma\propto\alpha_s\kappa^2$, respectively.
By mapping the dark pion lifetime $c\tau_{\pi_D}$
back to the coupling strength via Eq.~\eqref{eq:uf-v2},
we observe a striking flavour separation arising from
both the different initial-state parton luminosities
and the quark-mass dependence of the lifetime--coupling relation.
For direct production [Channel~(2)], shown in the
top-right panel of Fig.~\ref{fig:ej_unflavor},
the sensitivity is dominated by the $u$-quark portal,
which benefits from the larger initial-state parton
luminosity.
For associated production [Channel~(3)], shown in the
bottom panel of Fig.~\ref{fig:ej_unflavor}, we also
present the results for the $u$-quark portal.
The $c$-quark portal results are omitted for both
channels, as they do not reach the adopted sensitivity
criteria anywhere within the scanned parameter range.
Across both panels, the color shading indicates the
underlying coupling strength: $\kappa\leq1$ (light blue),
$1<\kappa\leq\sqrt{4\pi}$ (light yellow), and
$\kappa>\sqrt{4\pi}$ (red), with the last region lying
outside the adopted perturbative coupling range. 
% In Channel (2) [Figure~\ref{fig:ej_unflavor}(a)], the sensitivity is entirely dominated by the $u$-quark portal due to the valence-quark enhancement in the proton, whereas the sea-quark suppressed $c$-portal yields no observable reach. 
% Conversely, in Channel (3) [Figure~\ref{fig:ej_unflavor}(b)], the $u$-portal cross-section is so large that the entire scanned parameter space is already excluded by existing prompt and displaced constraints; thus, we selectively display the $c$-quark portal, demonstrating that HL-LHC runs can uniquely probe sea-quark initiated associated production. Across both panels, the color shading maps the underlying coupling regimes: weak coupling ($\kappa \le 1$, light blue), moderate non-perturbative coupling ($1 < \kappa \le \sqrt{4\pi}$, light yellow), and the unphysical region violating perturbative unitarity ($\kappa > \sqrt{4\pi}$, red).

%CSC

\begin{figure}[tbp]
  \centering
  % \begin{subfigure}[b]{0.48\textwidth}
  %   \centering
    \includegraphics[width=\textwidth]{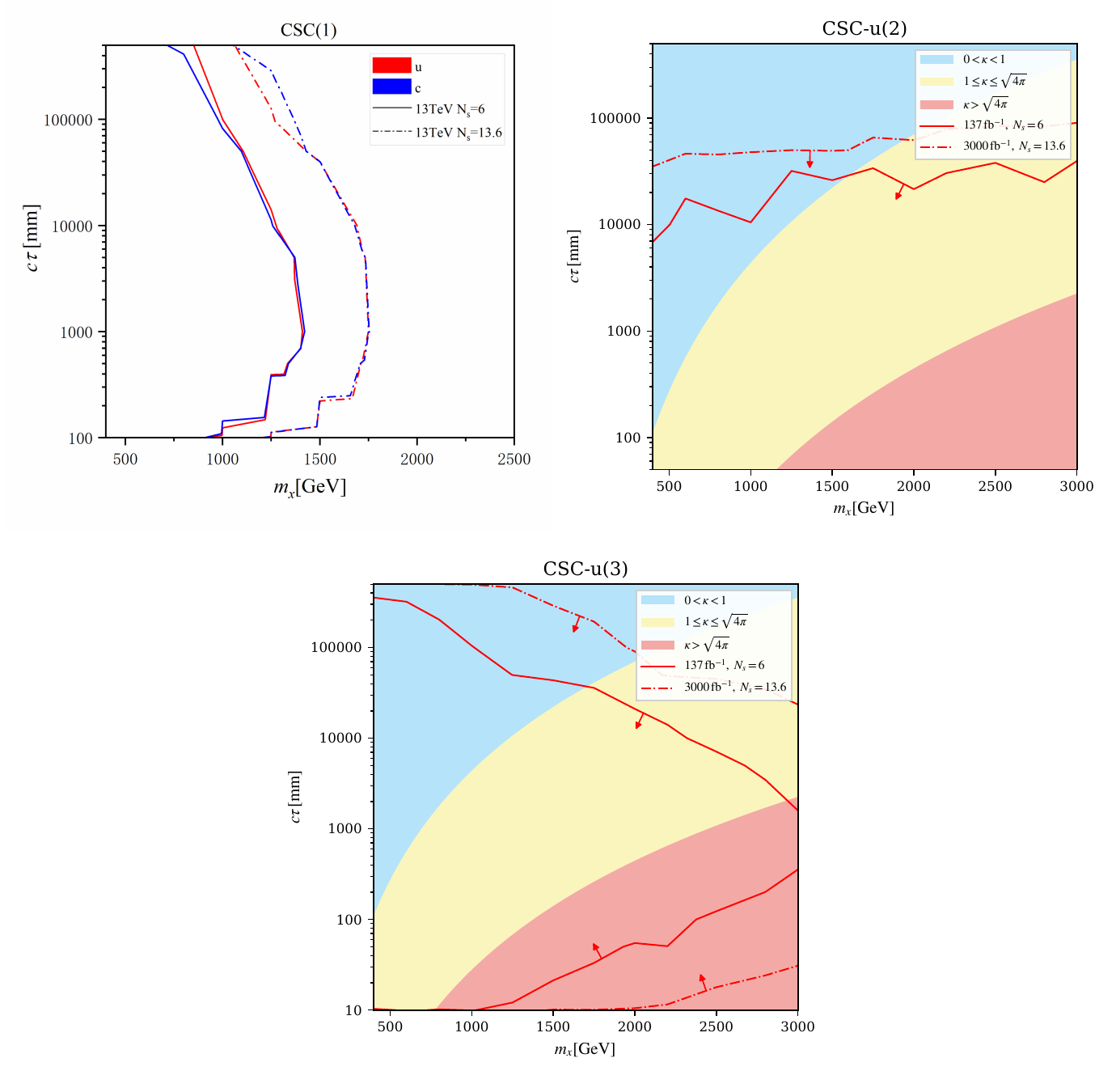}

  \caption{
    % Projected 95\% CL exclusion limits in the CMS muon system (CSC) across three production channels at $\sqrt{s}=13$~TeV, assuming $m_{\pi_D}=5$~GeV under a background-free hypothesis. 
    CSC sensitivity contours across three production channels at $\sqrt{s}=13$ TeV, assuming $m_{\pi_D}=5$ GeV and adopting the fixed signal-yield criteria described in the text.
    Top-left: Mediator pair production [Channel (1)] for both $u$-quark (red) and $c$-quark (blue) portals, where solid lines represent 137~fb$^{-1}$ ($N_s=6$) and dot-dashed lines indicate the projected sensitivity at 3000~fb$^{-1}$ ($N_s=13.6$). 
    Top-right: Direct production [Channel (2)] for the $u$-portal. 
    Bottom: Associated production [Channel (3)] for the $u$-portal ($c$-portal results are omitted due to lack of sensitivity). 
    For the coupling-dependent Channels (2) and (3), the regions indicated by arrows denote the estimated exclusion regions for 137~fb$^{-1}$ (solid) and 3000~fb$^{-1}$ (dot-dashed), and the underlying color shading indicating the required coupling strength $\kappa$ follows the convention defined in Fig~\ref{fig:ej_unflavor}.
  }
  \label{fig:csc_unflavor}
\end{figure}

Figure~\ref{fig:csc_unflavor} shows the CSC sensitivity at
$\sqrt{s}=13~\mathrm{TeV}$. The contours correspond to the fixed
signal yields $N_s=6$ at $137~\mathrm{fb}^{-1}$ and $N_s=13.6$
at $3000~\mathrm{fb}^{-1}$, as described in
Sec.~\ref{sec:lhc} . We show both quark portals for
mediator pair production and the $u$-quark portal for direct and
associated production. The CSC search probes decays beyond the
calorimeters and therefore complements the EJ selection in the inner tracker.

\begin{figure}[p]
  \centering
  \includegraphics[width=\linewidth,height=0.8\textheight,keepaspectratio]%
    {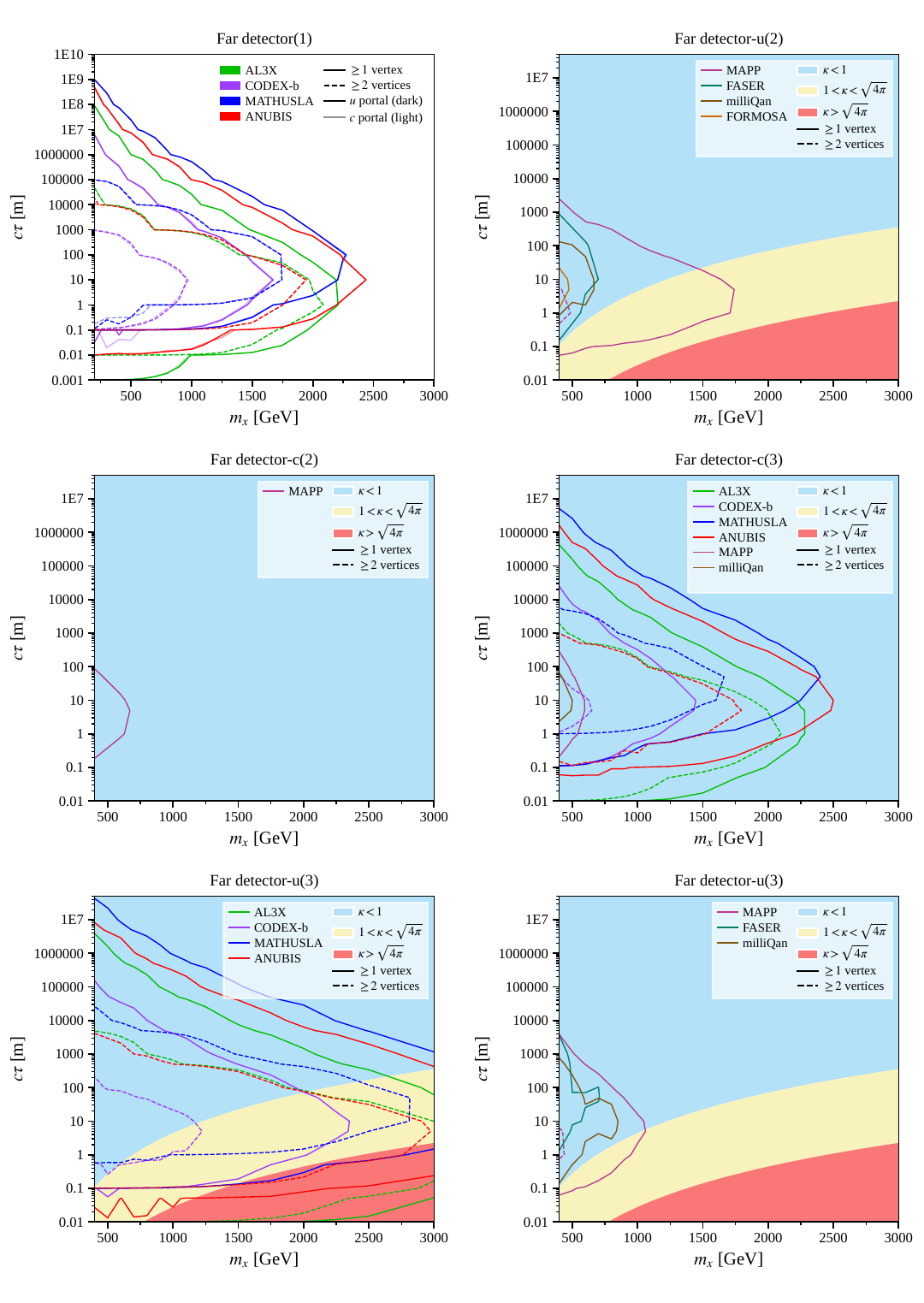}
  \caption{
  Projected far-detector sensitivity at $\sqrt{s}=14~\mathrm{TeV}$
  for $m_{\pi_D}=5~\mathrm{GeV}$.
  The contours correspond to $N_s=3$ expected signal events
  under the background-free assumption.
  Colours identify the detectors. Solid and dashed curves require
  at least one and at least two DVs per event
  within the corresponding detector's fiducial volume, respectively.
  The upper panels show Channel~(1) for both portals (left) and
  Channel~(2) for the $u$-quark portal (right).
  The middle panels show Channels~(2) and~(3) for the $c$-quark
  portal, from left to right. Both lower panels show Channel~(3)
  for the $u$-quark portal.
  The coupling shading follows Fig.~\ref{fig:ej_unflavor}.
  }
  \label{fig:far_unflavor}
\end{figure}

Figure~\ref{fig:far_unflavor} shows the projected sensitivity
of the far detectors at $\sqrt{s}=14~\mathrm{TeV}$.
The contours correspond to $N_s=3$ expected signal events
with at least one or at least two DVs
per event, under the assumptions described in
Sec.~\ref{sec:unflavor-search}.
% For each detector, we consider events with at least one or
% at least two dark pions decaying within its fiducial volume.
% We assume unit reconstruction efficiency for these decays
% and show contours at $N_s=3$ expected signal events after
% the corresponding selection.

For mediator pair production [Channel~(1)], the $u$- and
$c$-quark portal contours nearly overlap for AL3X, ANUBIS,
CODEX-b, and MATHUSLA, the four detector configurations
emphasized in Ref.~\cite{Archer-Smith:2021ntx}.
Among the configurations shown, ANUBIS gives the largest
mediator mass reach, approximately $2.4~\mathrm{TeV}$
for events with at least one DV.

For direct dark quark pair production [Channel~(2)],
FASER, FORMOSA, MAPP, and milliQan reach the $N_s=3$ 
threshold for the $u$-quark portal with the requirement of
at least one DV. MAPP extends the
projected mass reach to approximately $1.7$--$1.8~\mathrm{TeV}$.
For the $c$-quark portal, the threshold is reached only
by MAPP, over a smaller region at low mediator masses.
FASER, FORMOSA, and MAPP were previously considered for
$t$-channel production in Appendix~A of
Ref.~\cite{Archer-Smith:2021ntx}.
For the configurations shown, Channel~(2) covers a narrower
range of dark pion proper decay lengths than Channel~(1).

For associated production [Channel~(3)], AL3X, ANUBIS,
CODEX-b, and MATHUSLA have sensitivity contours for both
vertex multiplicity requirements in both portal benchmarks.
Several $u$-quark portal contours extend to the upper edge
of the mass scan at $3~\mathrm{TeV}$.
MAPP and milliQan also reach the threshold for both portals
with the requirement of at least one DV,
as does FASER for the $u$-quark portal. 

The proper decay length at which a detector is most
sensitive depends on the location and angular coverage of
its fiducial volume and on the dark pion boost distribution.
At short proper decay lengths, dark pions often decay before
reaching the detector. At long proper decay lengths, the
probability of decaying within the fiducial volume decreases.
Requiring at least two DVs in the same
event reduces the signal acceptance and generally narrows
the projected coverage. 

% \subsection{Combined exclusion limits for the flavoured scenario}
\subsection{Search sensitivities in the flavoured scenario}

For the flavoured benchmarks, we focus on mediator
pair production [Channel~(1)] and present the
sensitivity contours for the Aligned, 12, 13 and 23
scenarios. 
% \st{In these figures, the vertical axis
% labelled $c\tau$ denotes $c\tau_{\min}$.}
The remaining dark pion proper decay lengths are
assigned using the model-predicted lifetime ratios
at each mediator mass.

% We therefore present the flavoured sensitivity contours for
% mediator pair production [Channel~(1)] in the Aligned, ``12'',
% ``13'', and ``23'' benchmarks. In these figures, the vertical
% axis labelled $c\tau$ denotes $c\tau_{\min}$. The remaining
% dark pion proper decay lengths are assigned using the
% model-predicted lifetime ratios for each benchmark.

%EJ

% For the $14~\mathrm{TeV}$ EJ projection, no simulated SM background events survived the full selection in either channel out of $5\times 10^8$ generated background events. To estimate the projected sensitivity, we
% consider two benchmark residual background efficiencies, $\epsilon_b = 10^{-8}$ and $10^{-9}$. For each channel, these assumptions are converted into expected background yields via $N_b = \mathcal{L}\,\sigma_b\,\epsilon_b$, where $\sigma_b$ is the cross section of the generated background sample including its generator-level phase-space cuts. At $\mathcal{L}=3000~\mathrm{fb}^{-1}$, these two efficiency assumptions yield approximately $N_b = 30$ and $3$ in the Top channel, and $N_b = 6000$ and $600$ in the noTop channel, respectively. For each channel and background assumption, we evaluate Eq.~\eqref{eq:ej_significance} across the six tag--selection combinations usinga common background yield and the corresponding expected signal yields and take the maximum significance $Z_{\max}$ at each parameter point. The resulting $Z_{\max}=1.96$ contours are shown separately for Top and noTop, with the shaded bands spanning the reach between the two background assumptions.

For the $14~\mathrm{TeV}$ SVEJ projection, we generated 
$5\times10^8$ background events for each channel, with no events 
surviving any of the six tag--selection combinations after the 
full event selection. This corresponds to a one-sided 95\% CL 
statistical upper limit of approximately $6\times10^{-9}$ on 
the residual background efficiency for each combination. 
To estimate the projected sensitivity, we consider two
benchmark residual background efficiencies,
$\epsilon_b=10^{-8}$ and $10^{-9}$. 
%, corresponding to one expected surviving event per $10^8$ and $10^9$ generated events, respectively.
These values bracket the single-event efficiency of
the simulated samples and are used as illustrative background benchmarks.
For each channel, these assumptions are converted into expected background yields via 
$N_b=\mathcal{L}\,\sigma_b\,\epsilon_b$, where $\sigma_b$ is 
the cross section of the generated background sample 
including its generator-level phase-space cuts.
The generated background cross sections are
approximately $2.0\times10^8~\mathrm{fb}$ for noTop channel 
and $7.6\times10^5~\mathrm{fb}$ for Top channel.
For $\epsilon_b=10^{-9}$ and $10^{-8}$,
we adopt $N_b=600$ and $6000$ for noTop,
and conservatively round the corresponding Top channel 
background yields upward to $N_b=3$ and $30$, respectively.
For each channel and each background benchmark,
the same background yield is assumed for all six
tag--selection combinations, and the maximum
significance is retained at each signal parameter point.
The projected sensitivities neglect systematic uncertainties in the background normalization and therefore represent idealized statistical benchmarks.

\begin{figure}[tbp]
   \centering
  % 第一行：Aligned+12
  % \begin{subfigure}[b]{0.485\textwidth}
  %   \centering
  %   \includegraphics[width=\textwidth]{EJ-Aligned-mpi5.pdf}
  % \end{subfigure}
  % \hfill
  % \begin{subfigure}[b]{0.485\textwidth}
  %   \centering
  %   \includegraphics[width=\textwidth]{EJ-12-mpi5.pdf}
  % \end{subfigure}
  % \\[1em]
  % % \vspace{-15pt} % 缩短行间距
  % % 第二行：13+23
  % \begin{subfigure}[b]{0.485\textwidth}
  %   \centering
  %   \includegraphics[width=\textwidth]{EJ-13-mpi5.pdf}
  % \end{subfigure}
  % \hfill
  % \begin{subfigure}[b]{0.485\textwidth}
  %   \centering
  %   \includegraphics[width=\textwidth]{EJ-23-mpi5.pdf}
  %   
  % \end{subfigure}
 \includegraphics[width=\linewidth,height=0.8\textheight,keepaspectratio]%
    {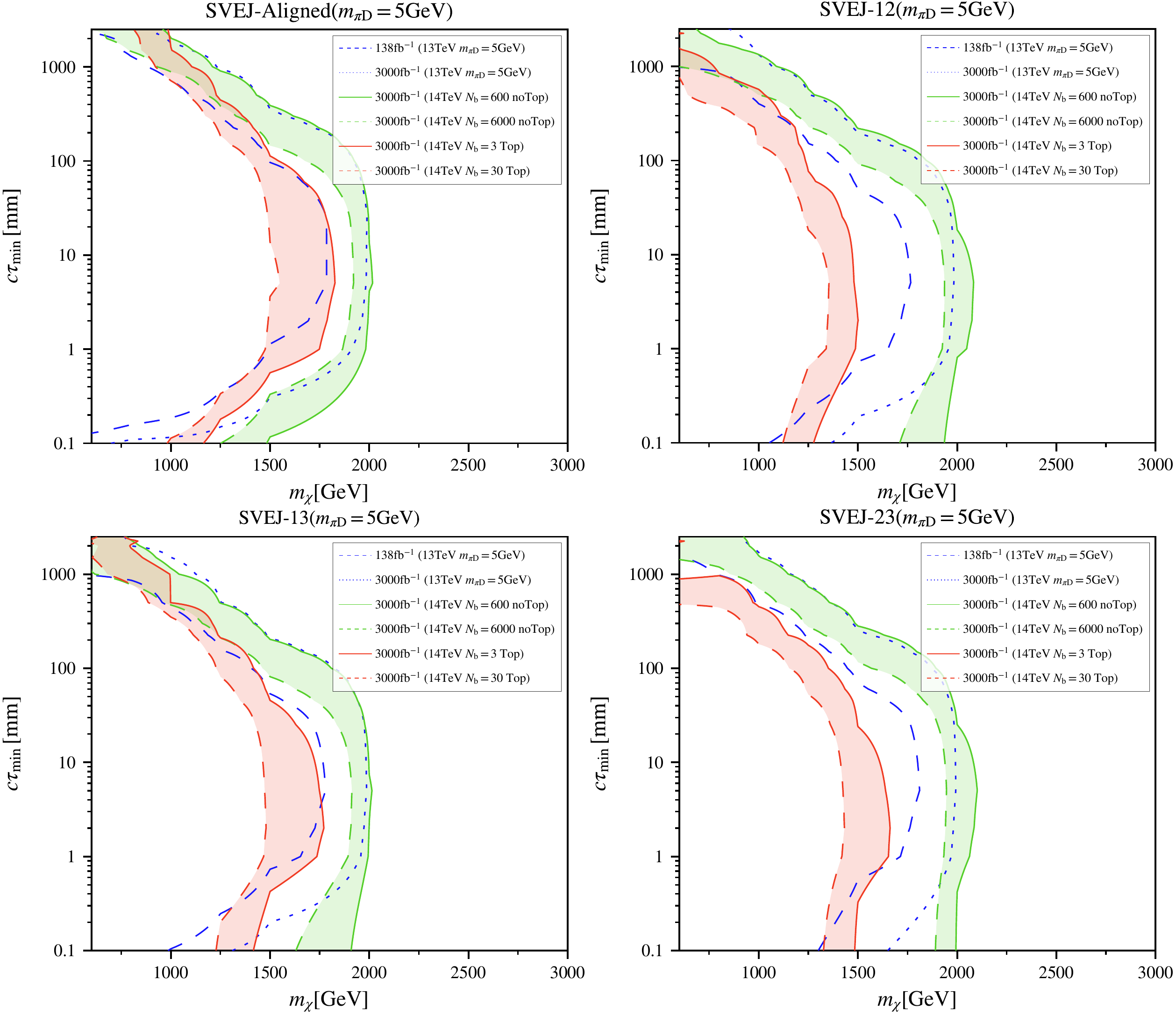}

  \caption{SVEJ sensitivity to mediator pair production at
    $Z_{\max}=1.96$ for $m_{\pi_D}=5~\mathrm{GeV}$. The panels
    show the Aligned, 12, 13, and 23 benchmarks from top left
    to bottom right. Blue curves show the $13~\mathrm{TeV}$ results
    at $138$ and $3000~\mathrm{fb}^{-1}$. Green and red bands
    show the $14~\mathrm{TeV}$ projections at $3000~\mathrm{fb}^{-1}$
    for noTop ($N_b=600$--$6000$) and Top ($N_b=3$--$30$),
    respectively.}
 \label{fig:ej_flavoured_mpi5}
 \end{figure}

% Figures~\ref{fig:ej_flavoured_aligned12} and~\ref{fig:ej_flavoured_1323} compare the EJ sensitivity at $13~\mathrm{TeV}$ with the Top and noTop projections at $14~\mathrm{TeV}$. 
Figure~\ref{fig:ej_flavoured_mpi5} compares the $13~\mathrm{TeV}$
results with the dedicated $14~\mathrm{TeV}$ projections for
$m_{\pi_D}=5~\mathrm{GeV}$. At $13~\mathrm{TeV}$, the
$138~\mathrm{fb}^{-1}$ recast is sensitive to mediator masses up to
$m_X \approx 1.7$--$1.8~\mathrm{TeV}$ near
$c\tau_{\min} \sim 5$--$10~\mathrm{mm}$, while the
$3000~\mathrm{fb}^{-1}$ extrapolation extends the reach to roughly
$1.95$--$2.0~\mathrm{TeV}$. At $14~\mathrm{TeV}$ and
$3000~\mathrm{fb}^{-1}$, the noTop selection with $N_b=600$ ($6000$)
reaches mediator masses of about $2.0$--$2.1~\mathrm{TeV}$
($1.9$--$2.0~\mathrm{TeV}$) around the most sensitive dark pion lifetimes,
and notably improves the coverage at short decay lengths
($c\tau_{\min} \sim 0.1$--$1~\mathrm{mm}$) compared to the
$13~\mathrm{TeV}$ selections. Under the background assumptions
shown, the Top category provides a weaker mediator mass reach
than the noTop category, reaching approximately
$1.5$--$1.8~\mathrm{TeV}$ for $N_b=3$ and
$1.4$--$1.55~\mathrm{TeV}$ for $N_b=30$ across the four benchmarks. 

The $m_{\pi_D}=10~\mathrm{GeV}$ results in
Appendix~\ref{appendix:collider_supplementary_figures} show a similar
overall SVEJ mass reach. The SVEJ tag is sensitive to displaced tracks
from decays within the tracker. The differences between the two
masses are more pronounced in the short-$c\tau_{\min}$ structure
of some of the CSC contours discussed below.

\begin{figure}[tbp]
  \centering
  \includegraphics[width=0.96\linewidth,height=0.75\textheight,keepaspectratio]
    {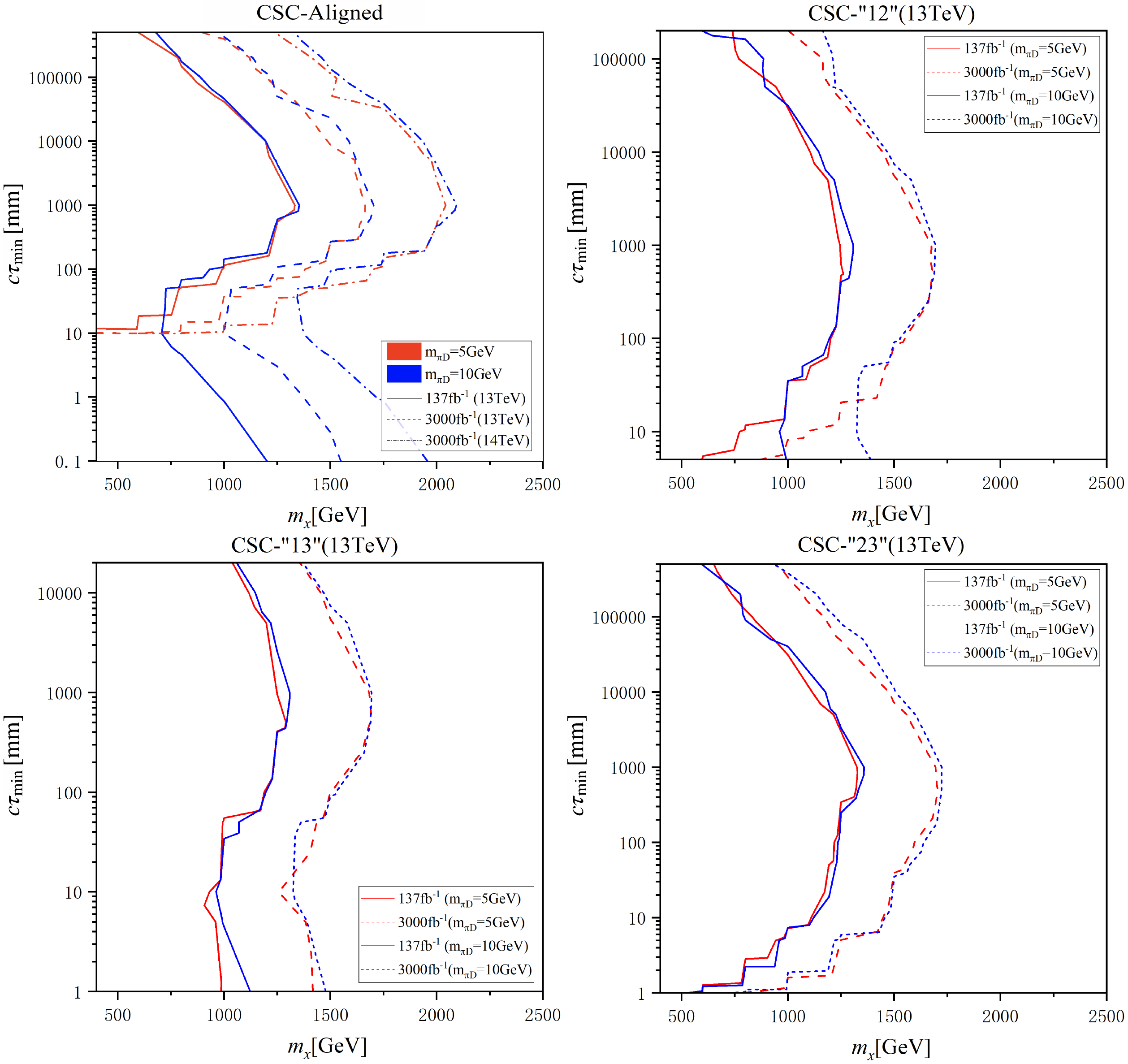}
  \caption{CSC sensitivity to mediator pair production in the
    Aligned, 12, 13, and 23 benchmarks, from top left to bottom right.
    Red and blue lines denote $m_{\pi_D}=5$ and $10~\mathrm{GeV}$.
    At $13~\mathrm{TeV}$, solid curves show the
    $137~\mathrm{fb}^{-1}$ recast ($N_s=6$), and the corresponding
    dashed or dotted curves show the $3000~\mathrm{fb}^{-1}$
    projection ($N_s=13.6$), as indicated in the panels.
    The dash-dotted curves in the Aligned panel show the
    $14~\mathrm{TeV}$ projection at $3000~\mathrm{fb}^{-1}$ using
    the sum of the Top and noTop yields and $N_s=3$.}
  \label{fig:csc_flavoured_1314tev}
\end{figure}

Figure~\ref{fig:csc_flavoured_1314tev} shows the sensitivity from
the CMS endcap muon system. For the four benchmarks at
$\sqrt{s}=13~\mathrm{TeV}$, the $137~\mathrm{fb}^{-1}$ recast
reaches $m_X\simeq 1.25$--$1.3~\mathrm{TeV}$ around
$c\tau_{\min}\sim10^3~\mathrm{mm}$, while the
$3000~\mathrm{fb}^{-1}$ projection reaches approximately
$1.7~\mathrm{TeV}$. The two dark pion masses give comparable
mass reach near this principal maximum.

The lifetime spectra in Fig.~\ref{fig:flavoured-lifetimes} help
interpret the contours at shorter $c\tau_{\min}$. For comparable
boost distributions, a larger ratio
$c\tau_{\pi_{D,a}}/c\tau_{\min}$ shifts the range of
$c\tau_{\min}$ over which species $a$ can decay within the endcap
fiducial volume towards smaller values. The visibility of this
contribution also depends on the species abundance and the CSC
response. In the Aligned and 12 benchmarks,
the lifetime ratios span a wider range at $m_{\pi_D}=5~\mathrm{GeV}$
than at $10~\mathrm{GeV}$. The $m_{\pi_D}=5~\mathrm{GeV}$ contours in these
benchmarks show a single dominant region of reach. 
At $m_{\pi_D}=10~\mathrm{GeV}$, the Aligned contours exhibit
a pronounced recovery of sensitivity towards shorter
$c\tau_{\min}$, extending to the lower scan boundary
at $c\tau_{\min}=0.1~\mathrm{mm}$.
The 12 benchmark also shows a recovery of sensitivity near
the lower end of its plotted lifetime range at this mass.
These features are consistent with an increased contribution
from longer-lived species at smaller $c\tau_{\min}$. For the 13
benchmark, the short-lifetime structure is weaker and appears
as a shoulder or a shallow recovery in reach. For the 23 benchmark,
the lifetime ratios are smaller and the contours exhibit a single
broad maximum at both dark pion masses. 

The upper-left panel of Fig.~\ref{fig:csc_flavoured_1314tev}
also shows the $14~\mathrm{TeV}$ projection for the Aligned
benchmark. At $3000~\mathrm{fb}^{-1}$, the sum of the Top and noTop
yields reaches the $N_s=3$ criterion up to about
$m_X=2.05$--$2.1~\mathrm{TeV}$ near
$c\tau_{\min}\sim10^3~\mathrm{mm}$, at longer lifetimes than
those giving the maximum SVEJ reach. The comparison between the
$13$ and $14~\mathrm{TeV}$ CSC contours reflects differences
in the selection and signal-yield criterion as well as in
collision energy.

\begin{figure}[tbp]
  \centering

  % % 第一行：Aligned (5 GeV vs 10 GeV)
  % \begin{subfigure}[b]{0.485\textwidth}
  %   \centering
  %   \includegraphics[width=\textwidth]{flavor-far-Alignedmpi5-finalright.png}
  % \end{subfigure}
  % \hfill
  % \begin{subfigure}[b]{0.485\textwidth}
  %   \centering
  %   \includegraphics[width=\textwidth]{flavor-far-Alignedmpi10-finalright.png}
  % \end{subfigure}
  % \\[1em]
  % \vspace{-15pt} % 缩短行间距
  % % 第二行："12" (5 GeV vs 10 GeV)
  % \begin{subfigure}[b]{0.485\textwidth}
  %   \centering
  %   \includegraphics[width=\textwidth]{flavor-far-12-mpi5.pdf}
  % \end{subfigure}
  % \hfill
  % \begin{subfigure}[b]{0.485\textwidth}
  %   \centering
  %   \includegraphics[width=\textwidth]{flavor-far-12-mpi10.pdf}
  % \end{subfigure}
  
  \includegraphics[width=0.96\linewidth,height=0.75\textheight,keepaspectratio]
    {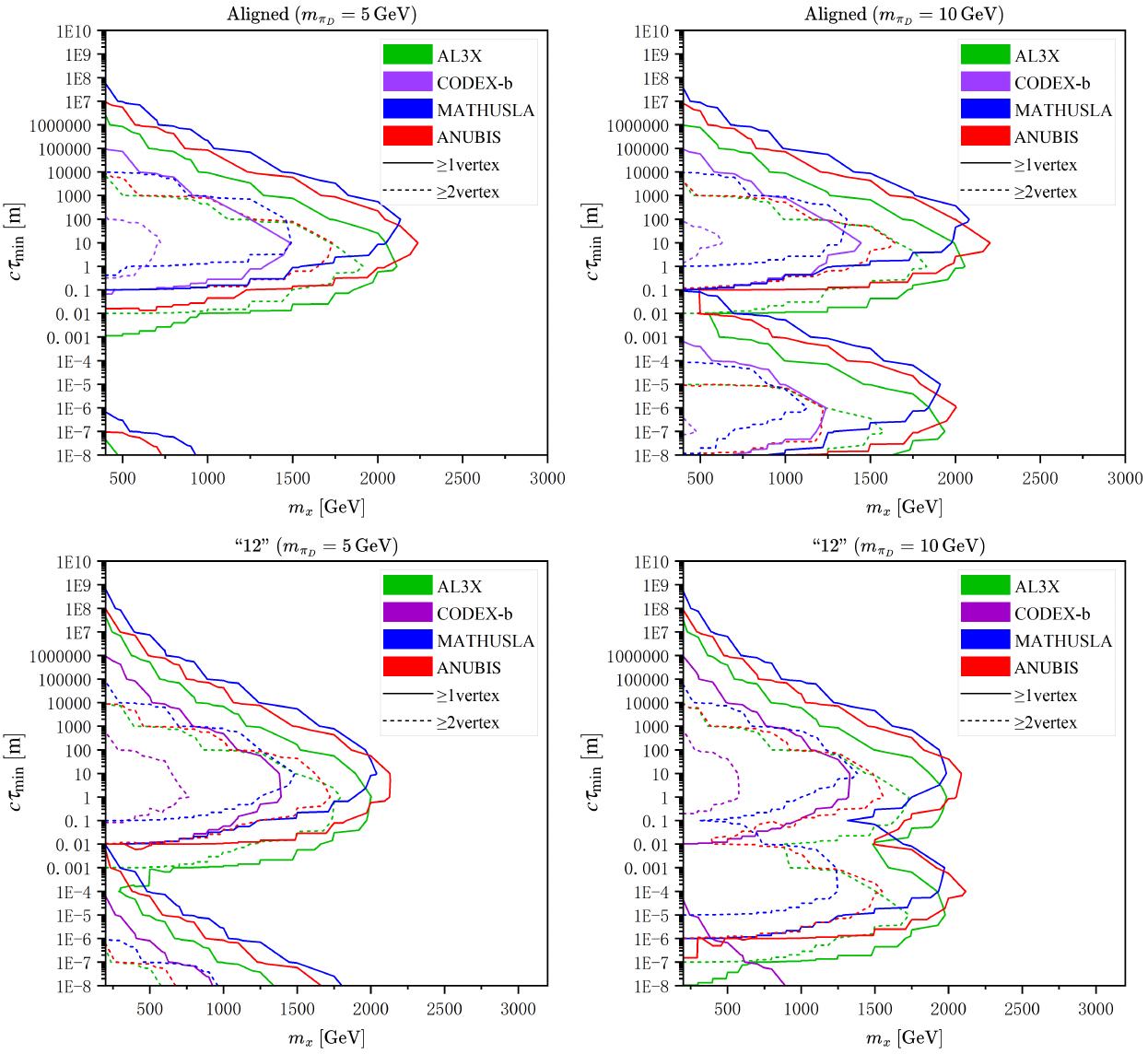}

  \caption{Projected far-detector sensitivity at
    $\sqrt{s}=14~\mathrm{TeV}$ for mediator pair production
    in the Aligned (top) and 12 (bottom) benchmarks. The left
    and right columns show $m_{\pi_D}=5$ and $10~\mathrm{GeV}$.
    The contours correspond to $N_s=3$ under the idealized
    background-free assumption. The colors distinguish the
    detector configurations, and solid and dashed curves
    require at least one and at least two DVs
    per event, respectively.}
  \label{fig:far_flavor_Aligned12}
\end{figure}

\begin{figure}[tbp]
  \centering
 %  % 第一行："13" (5 GeV vs 10 GeV)
 %  \begin{subfigure}[b]{0.45\textwidth}
 %    \centering
 %    \includegraphics[width=\textwidth]{flavor-far-13mpi5-finalright.png}
 %  \end{subfigure}
 %  \hfill
 %  \begin{subfigure}[b]{0.45\textwidth}
 %    \centering
 %    \includegraphics[width=\textwidth]{flavor-far-13mpi10-finalright.png}
 %  \end{subfigure}
 %  \\[1em]
 % \vspace{-15pt} % 缩短行间距
 %  % 第二行："23" (5 GeV vs 10 GeV)
 %  \begin{subfigure}[b]{0.45\textwidth}
 %    \centering
 %    \includegraphics[width=\textwidth]{flavor-far-23-mpi5.pdf}
 %  \end{subfigure}
 %  \hfill
 %  \begin{subfigure}[b]{0.45\textwidth}
 %    \centering
 %    \includegraphics[width=\textwidth]{flavor-far-23-mpi10.pdf}
 %  \end{subfigure}
   \includegraphics[width=0.96\linewidth,height=0.75\textheight,keepaspectratio]
    {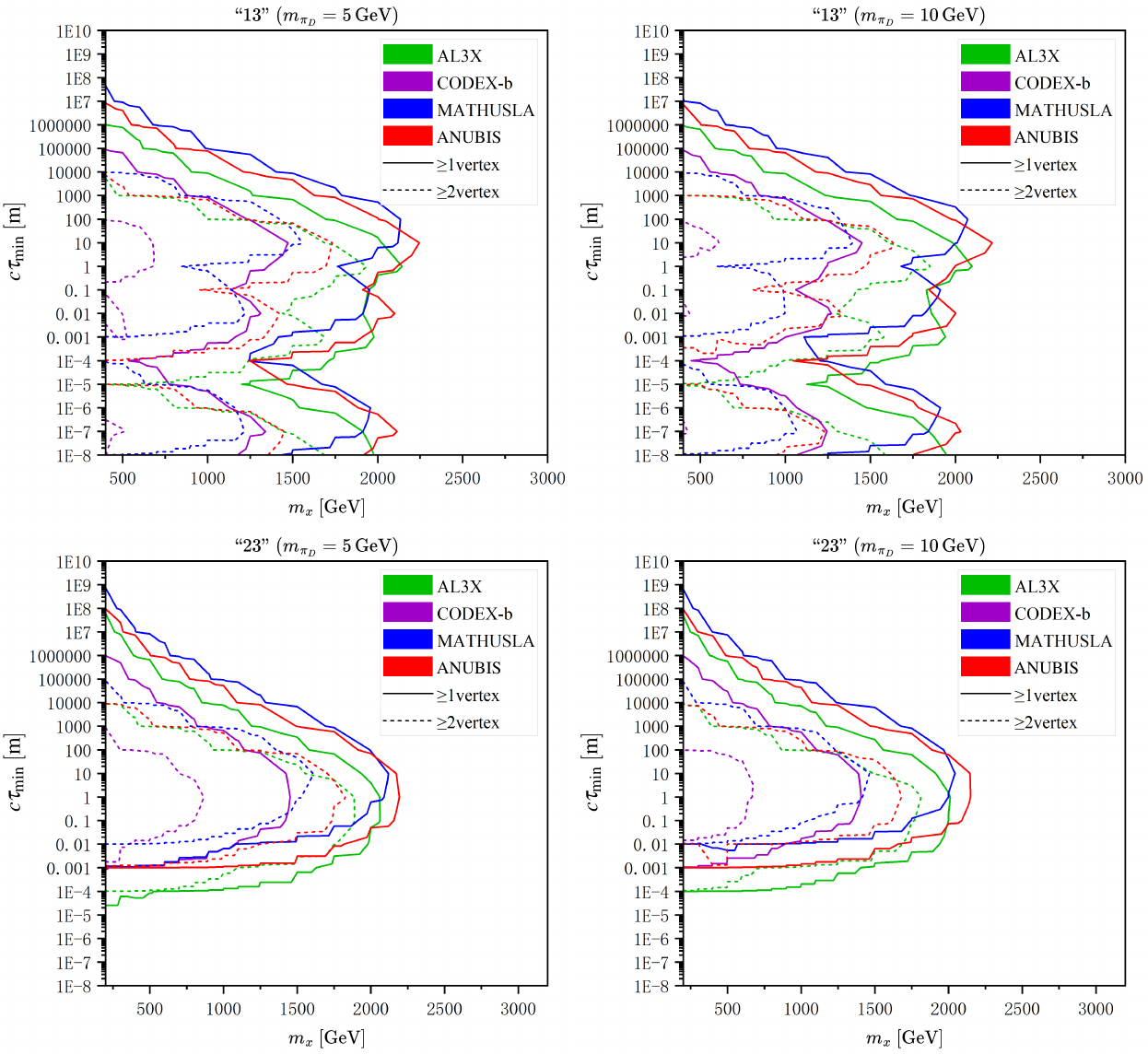}

  \caption{Projected far-detector sensitivity for the 13 (top)
    and 23 (bottom) benchmarks. Masses, colours, and line styles
    follow Fig.~\ref{fig:far_flavor_Aligned12}.}
  \label{fig:far_flavor_1323}
\end{figure}

Figures~\ref{fig:far_flavor_Aligned12} and~\ref{fig:far_flavor_1323}
show the projected far-detector sensitivity to mediator pair
production [Channel~(1)] at $\sqrt{s}=14~\mathrm{TeV}$ for
$m_{\pi_D}=5$ and $10~\mathrm{GeV}$. We use the luminosity
specified for each detector and the threshold of $N_s=3$ under an idealized background-free
assumption. For the selection requiring at least one DV, 
ANUBIS, MATHUSLA, and AL3X reach mediator masses of order
$2~\mathrm{TeV}$, with the best contours extending to
approximately $2.2~\mathrm{TeV}$. The corresponding
maximum reach of CODEX-b is about $1.3$--$1.5~\mathrm{TeV}$.
At lower mediator masses, the most sensitive configurations
retain coverage up to $c\tau_{\min}\sim10^8$--$10^9~\mathrm{m}$.
Requiring at least two DVs in the same event
reduces the acceptance and generally narrows the mass and
lifetime coverage under the same signal-yield criterion. 

The Aligned, 12, and 13 benchmarks exhibit enhanced reach in
separate parts of the lifetime scan. The lifetime spectra in
Fig.~\ref{fig:flavoured-lifetimes} provide a possible explanation:
when $c\tau_{\min}$ is small, species with large lifetime ratios
$c\tau_{\pi_{D,a}}/c\tau_{\min}$ can still travel far enough to
decay within a distant detector. Species with shorter relative
lifetimes can contribute at larger $c\tau_{\min}$. The extent
of each contribution also depends on the species abundance,
the boost distribution, and the detector's fiducial volume.

For the Aligned benchmark at $m_{\pi_D}=5~\mathrm{GeV}$,
the low-$c\tau_{\min}$ branch reaches the lower edge of the
plot, leaving its maximum mediator mass reach unresolved.
At $m_{\pi_D}=10~\mathrm{GeV}$, this branch is clearly visible
within the plotted range and extends to mediator masses of
about $2~\mathrm{TeV}$ in the most sensitive configurations.
The separation between the low-$c\tau_{\min}$ branch and the
main region is consistent with the large lifetime hierarchy
in Fig.~\ref{fig:flavoured-lifetimes}.

For the 12 benchmark, the two regions of enhanced reach are more widely
separated at $m_{\pi_D}=5~\mathrm{GeV}$ than at
$10~\mathrm{GeV}$, consistent with the larger lifetime
hierarchy at the lower dark pion mass. At $5~\mathrm{GeV}$,
the low-$c\tau_{\min}$ branch reaches the lower edge of the
plot. For the 13 benchmark, several of the contours requiring at least one
DV show local enhancements in mediator mass
reach at low, intermediate, and high $c\tau_{\min}$ for both
dark pion masses. This pattern is consistent with the
distinct lifetime scales in Fig.~\ref{fig:flavoured-lifetimes}.
For the 23 scenario, the contours exhibit one broad region of enhanced
reach at both masses, consistent with greater overlap
between the lifetime ranges contributing to the acceptance. 

\subsection{Flavour physics observations and their constraints}

\begin{figure}[tbp]
 \centering
 \includegraphics[width=.50\linewidth]{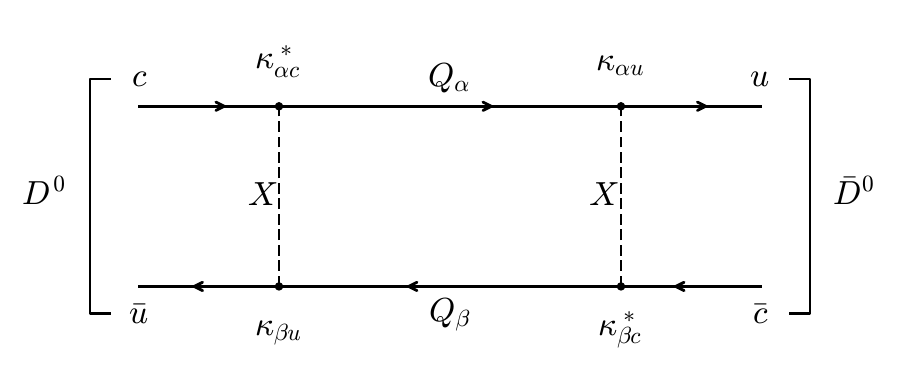}
 \caption{Representative box diagram for $D^0$--$\bar D^0$
 mixing at the quark level, $c\bar u\to u\bar c$.
 The internal lines are dark quarks $Q_\alpha$, $Q_\beta$
 and scalar mediator $X$.}
 \label{fig:dmix-box}
\end{figure}

The up-type portal in Eq.~\eqref{eq:portal-lagrangian} contributes
to $D^0$--$\bar D^0$ mixing through the exchange of the scalar
mediator $X$ and dark quarks $Q_\alpha$ at one loop. A representative
box diagram for this process is shown in Fig.~\ref{fig:dmix-box}.
For approximately degenerate dark quarks with $m_{Q_\alpha}\ll m_X$,
we apply Eqs.~(4.1) and (4.2) of Ref.~\cite{Bensalem:2021qtj}
to the external flavours $q=u$ and $q'=c$. The resulting
$\Delta F=2$ Hamiltonian for the charm system is
\begin{align}
 {\cal H}_{\rm eff}^{\rm NP}(\Delta C=2)
 &=\frac{N_d\,\xi_D^2}{128\pi^2m_X^2}O_1^{RR}+\mathrm{h.c.},\\
 O_1^{RR}&=(\bar u_a\gamma_\mu P_R c_a)
           (\bar u_b\gamma^\mu P_R c_b),\\
 \xi_D&=\sum_\alpha \kappa_{\alpha u}\kappa_{\alpha c}^{*}.
\end{align}
Here $N_d=3$ counts dark colors, $a,b$ are SM color indices,
and $P_R=(1+\gamma_5)/2$ projects onto right-handed quark fields.

% \begin{figure}[tbp]
%  \centering
%  \includegraphics[width=.50\linewidth]{exoticFeynman-DDbarmixing_box.pdf}
%  \caption{Representative box contribution to $c\bar u\to u\bar c$.
%  Solid arrows indicate fermion-number flow and dashed lines
%  denote the scalar propagators.}
%  \label{fig:dmix-box}
% \end{figure}

With the meson-state normalization of Eq.~(C.1) of
Ref.~\cite{Bensalem:2021qtj}, the dispersive amplitude is
\begin{align}
 M_{12}^{\rm NP}
 &=\frac{\langle\bar D^0|{\cal H}_{\rm eff}^{\rm NP}|D^0\rangle^*}{2m_D}
 \nonumber\\
 &=\frac{N_d(\xi_D^*)^2}{384\pi^2m_X^2}
    m_D F_D^2 B_D(\mu)\eta_D .
 \label{eq:dmix-amplitude}
\end{align}
We take $m_D=1.865\,\mathrm{GeV}$ and
$\Gamma_D=1.60497\times10^{-12}\,\mathrm{GeV}$ from
Ref.~\cite{Carmona:2021seb}. In the numerical evaluation of Eq.~\eqref{eq:dmix-amplitude}, we use the lattice QCD matrix element
$\langle\bar D^0|O_1^{RR}(\mu)|D^0\rangle=0.0805\,\mathrm{GeV}^4$
at $\mu=3\,\mathrm{GeV}$ in the $\overline{\mathrm{MS}}$--NDR
scheme~\cite{Bazavov:2017weg}. QCD parity relates it to the
matrix element of the left-handed operator.
For comparison, $F_D=212.15\,\mathrm{MeV}$ and
$B_D(3\,\mathrm{GeV})=0.757$~\cite{Aoki:2016frl,Fajfer:2021woc}
give $(2/3)m_D^2F_D^2B_D(3\,\mathrm{GeV})
\simeq0.0790\,\mathrm{GeV}^4$, close to the direct lattice value.
We use the direct matrix element in the scan and set
$\eta_D=1$ as a benchmark, motivated by the phenomenological
prescription $\eta_M=1\pm0.5$ of
Ref.~\cite{Bensalem:2021qtj}.
The QCD evolution between $m_X$ and $\mu=3\,\mathrm{GeV}$
is not explicitly included in this approximation.
% We use the direct matrix element in the scan and set $\eta_D=1$,
% the central value of the $\eta_M=1\pm5.5$ prescription of
% Ref.~\cite{Bensalem:2021qtj}.

We consider the Aligned, 12, 13 and 23 flavour benchmarks of
Sec.~\ref{sec:model}. For each texture, writing $\kappa=\kappa_0K$
gives $\xi_D=\kappa_0^2(K^\dagger K)_{cu}$. The mixing amplitude
contains the square of the coherent sum over internal dark
flavours. The partial width in Eq.~\eqref{eq:tree-combined}
contains the separate factor $|\kappa_{\alpha i}\kappa_{\beta j}^*|^2$
for a specified off-diagonal dark pion and quark final state.
At fixed masses and flavour texture, both the magnitude of the
mixing amplitude and the partial width scale as $\kappa_0^4$. 

For each point in the $(m_X,c\tau_{\min})$ plane, we infer
$\kappa_0$ from the total width of the shortest-lived dark pion
in that benchmark, using the lifetimes in Sec.~\ref{sec:model}.
For Scenario~12, the $\pi_{D_{1,2}}$ sector has the shortest
proper decay length at both $m_{\pi_D}=5$ and $10\,\mathrm{GeV}$
in our lifetime calculation. 
% Its total width is obtained by summing the open quark channels of one definite off-diagonal state in Eq.~\eqref{eq:tree-combined}.
We use the total width of one definite off-diagonal state in
this sector, including all decay channels retained in the
lifetime calculation in Sec.~\ref{sec:model} and Appendix~\ref{app:implementation-v2}.
We insert this value of $\kappa_0$ into the mixing amplitude,
so the bound depends on the scan coordinates without an
independent coupling parameter. Using the definition in
Eq.~(3.12) of Ref.~\cite{Carmona:2021seb}, we evaluate
\begin{equation}
 x_{12}^{\rm NP}=\frac{2|M_{12}^{\rm NP}|}{\Gamma_D}.
\end{equation}
%x12 update
% We adopt $x_{12}^{\rm lim}=0.494\times10^{-2}$, the upper edge
% of the HFLAV 95\% interval for the total $x_{12}$ reported in
% Ref.~\cite{HFLAV:2019otj}, as a bound on the new contribution
% in the absence of cancellations with the SM amplitude.
We adopt $x_{12}^{\rm lim}=0.490\times10^{-2}$, the upper edge
of the HFLAV 95\% confidence interval for the total $x_{12}$
from the fit allowing for CP violation, as reported in
Table~70.7 of Ref.~\cite{ParticleDataGroup:2026mpi}.
We use this value as a bound on the new contribution in the
absence of cancellations with the SM amplitude.
The exclusion boundary is defined by $x_{12}^{\rm NP}=x_{12}^{\rm lim}$.
At fixed $m_X$, points on the shorter-lifetime side satisfy
$x_{12}^{\rm NP}>x_{12}^{\rm lim}$ and are excluded by this criterion.
At fixed masses and flavour texture, varying $\eta_D$
between $0.5$ and $1.5$ rescales the exclusion boundary
in $c\tau_{\min}$ by the same factor.
In the box approximation used here, $(K^\dagger K)_{cu}$ vanishes
for Aligned, 13 and 23 benchmarks. Only Scenario~12 gives a mixing
exclusion curve, shown for $m_{\pi_D}=5$ and $10\,\mathrm{GeV}$
in the combined comparison.
%alongside the rare-decay reference-rate comparison

%B to KX/piX

\begin{figure}[tbp]
 \centering
 \includegraphics[width=.65\linewidth]{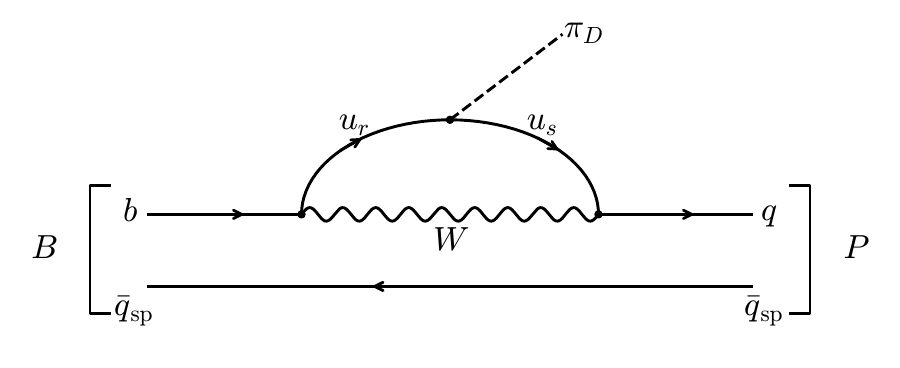}
 \caption{Representative quark-level diagram for $B\to P\pi_D$.
 The electroweak loop induces $b\to q\pi_D$, with $q=s$ for
 $P=K$ and $q=d$ for $P=\pi$. The lower line represents the
 spectator antiquark $\bar q_{\mathrm{sp}}$, and the brackets
 group the valence constituents of the external mesons.
 Charge-conjugate modes are implied. 
 %Adapted from the right panel of Fig.~2 of Ref.~\cite{Carmona:2021seb}.
 }
 \label{fig:rare-b-loop}
\end{figure}

The right-handed up-quark portal induces the flavour-changing
transitions $b\to q\pi_D$ ($q=s,d$) in one-loop. At the hadron
level, these transitions give $B\to K\pi_D$ and
$B\to\pi\pi_D$, respectively, as illustrated in
Fig.~\ref{fig:rare-b-loop}. Following Ref.~\cite{Carmona:2021seb}, we define
the effective suppression scale as $f_a=m_X^2/f_D$
and denote by $(c_{uR})_{ij}$ the coefficient of
$(\partial_\mu\pi_D/f_a)\bar u_{Ri}\gamma^\mu u_{Rj}$
for the chosen dark pion state.
For the off-diagonal state
$\pi_D^{(\alpha,\beta)}$ with fixed $\alpha\ne\beta$,
\begin{equation}
 (c_{uR})_{ij}
 =-\frac{\kappa_{\alpha i}\kappa_{\beta j}^{*}}{\sqrt{2}},
 \qquad i,j=u,c,t .
 \label{eq:rare-b-up-coeff}
\end{equation}
% The conjugate state is described by the Hermitian-conjugate
% coefficient matrix.
The factor $1/\sqrt{2}$ follows from the canonical normalization
of the complex dark pion field, as in Eq.~\eqref{eq:tree-combined}.
The conjugate state is described by the Hermitian-conjugate
coefficient matrix. For a diagonal pion $\pi_D^b$ ($b=3,8$),
the same expansion gives
\[
 (c_{uR})_{ij}
 =-\sum_\alpha \kappa_{\alpha i}\kappa_{\alpha j}^{*}
 (T^b)_{\alpha\alpha}.
\] 

% We define $f_a=m_X^2/f_D$ and denote the coefficient of
% $(\partial_\mu A/f_a)\bar u_{Ri}\gamma^\mu u_{Rj}$
% by $(c_{uR}^{A})_{ij}$. The explicit matching in Appendix~A
% of Ref.~\cite{Carmona:2021seb} is given for the diagonal dark
% pions. For the off-diagonal state $A=\pi_D^{(\alpha,\beta)}$,
% expanding the same chiral portal interaction, Eq.~(A.18) of
% that reference, gives
% \begin{equation}
%  (c_{uR}^{A})_{ij}
%  =-\frac{\kappa_{\alpha i}\kappa_{\beta j}^{*}}{\sqrt{2}},
%  \qquad \alpha\ne\beta,\qquad i,j=u,c,t .
%  \label{eq:rare-b-up-coeff}
% % \end{equation}

% We define $f_a=m_X^2/f_D$ and denote by $(c_{uR})_{ij}$
% the coefficient of
% $(\partial_\mu\pi_D/f_a)\bar u_{Ri}\gamma^\mu u_{Rj}$
% for the chosen dark-pion state. 

We use the leading-logarithmic flavour structure of
Ref.~\cite{Carmona:2021seb} and adopt the same matching
prescription as in Appendix~\ref{app:implementation-v2}. Matching at the scalar
mediator mass $m_X$ and evolving to $\mu=m_t$, we obtain
\begin{equation}
 (c_{dL})_{ij}
 = \frac{\ln(m_X^2/m_t^2)}{16\pi^2v^2}
   \sum_{r,s=u,c,t}
   V_{ri}^{*}(M_u)_{rr}(c_{uR})_{rs}(M_u)_{ss}V_{sj},
 \qquad M_u=\operatorname{diag}(m_u,m_c,m_t).
 \label{eq:rare-b-coeff}
\end{equation}
Here $V$ is the CKM matrix and $v$ is the electroweak vacuum
expectation value. The relevant coefficients for the
$b\to q\pi_D$ transitions are $(c_{dL})_{qb}$, with $q=s,d$,
together with the corresponding charge-conjugate terms.
Finite electroweak matching terms are neglected. 

% Following Eq.~(3.21) of Ref.~\cite{Carmona:2021seb}, we use
% the leading-logarithmic coefficient
% \begin{equation}
%  (c_{dL})_{ij}
%  = \frac{\ln(f_a^2/\mu^2)}{16\pi^2v^2}
%    \sum_{r,s=u,c,t}
%    V_{ri}^{*}(M_u)_{rr}(c_{uR})_{rs}(M_u)_{ss}V_{sj},
%  \qquad M_u=\operatorname{diag}(m_u,m_c,m_t),
%  \label{eq:rare-b-coeff}
% \end{equation}
% where $V$ is the CKM matrix and $v$ is the electroweak
% vacuum expectation value. For the rare-decay calculation,
% we follow the ALP effective-theory prescription of
% Ref.~\cite{Carmona:2021seb} and take $\mu=m_t$.
% The relevant flavour transitions are described by the
% coefficients with $i=b$ and $j=s,d$, including the
% charge-conjugate terms where appropriate.
% In contrast, the loop-induced dark-pion decay widths
% in Appendix~A are evaluated using the mediator-scale
% matching prescription.

The partial width follows from Eqs.~(3.15) and (3.16) of
Ref.~\cite{Carmona:2021seb}. Setting $M=B$ and $N=P$, we have
\begin{align}
 \Gamma(B\to P\pi_D)
 &=\frac{m_B^3|\kappa_{BP}|^2}{64\pi f_a^2}
   \left(1-\frac{m_P^2}{m_B^2}\right)^2
   \bigl|f_0^{BP}(m_{\pi_D}^2)\bigr|^2
   \nonumber\\
 &\quad\times
 \sqrt{\left(1-\frac{(m_P+m_{\pi_D})^2}{m_B^2}\right)
       \left(1-\frac{(m_P-m_{\pi_D})^2}{m_B^2}\right)} ,
 \label{eq:rare-b-width}
\end{align}
where $\kappa_{BP}=(c_{dL})_{qb}$ for the chosen
dark pion state in the $b\to q$ transition,
with the corresponding coefficient for the
charge-conjugate decay. We use the lattice form factors of
Refs.~\cite{Bailey:2015dka,FermilabLattice:2015mwy} for $B\to K$ and
$B\to\pi$, respectively. Here $f_0^{BP}$ denotes the form
factor for the specified physical channel. When a lattice input
is given for a reference charge channel, we convert the matrix
element to the desired final state before evaluating the width.
%1/2
For the neutral-kaon channel, we include the
$1/\sqrt{2}$ projection from $K^0$ to $K_S$,
neglecting CP violation in neutral-kaon mixing
and wrong-strangeness amplitudes~\cite{Bensalem:2021qtj}.
For the $B^0\to\pi^0$ channel, the isospin factor
$1/\sqrt{2}$ is included when using the charged-pion form factor as input.
The branching fraction is obtained by dividing the partial
width by the total width of the parent $B$ meson~\cite{PDG2025B}.
Both kaon and pion channels are open at $m_{\pi_D}=4\,\mathrm{GeV}$,
only the pion channels are open at $m_{\pi_D}=5\,\mathrm{GeV}$.

As in the $D^0$--$\bar D^0$ mixing analysis, we infer $\kappa_0$ at each point
from the shortest dark pion proper decay length
$c\tau_{\min}$. At fixed masses and flavour texture,
both the $B$ partial decay width and the dark pion total width
scale as $\kappa_0^4$. The resulting production branching
fraction therefore scales as $1/c\tau_{\min}$ at fixed
$m_X$. For the numerical rate comparison, we use
$(\alpha,\beta)=(1,2)$ in Eq.~\eqref{eq:rare-b-up-coeff} for the $b\to q$
transition, with the corresponding charge-conjugate
amplitude for the conjugate decay.

Interpreting the production rate requires an experimental
selection matched to the signal. The missing-energy limits in
Table~2 of Ref.~\cite{Bensalem:2021qtj} are quoted for the
specified physical final states. Applying them to $B\to P{\pi_D}$
requires the acceptance at the dark pion mass and the probability
that the dark pion escapes the detector~\cite{Renner:2018fhh}.
A visible search instead requires the branching fraction into
the reconstructed hadronic system and the efficiency at the
dark pion mass and lifetime.

Table~\ref{tab:rare-b-visible-inputs} lists the experimental
branching fractions and the corresponding SM predictions for
the selected primary two-body charm modes. Each primary mode
is counted once. 
We denote the central values of the experimental
branching fraction and its SM prediction for the
$i$th mode by $E_i$ and $T_i$, respectively.
For each group with a given parent $B$ and accompanying
meson $P$, we define the summed branching fractions
as $E=\sum_i E_i$ and $T=\sum_i T_i$.
% For a group with a given parent $B$ and
% accompanying meson $P$, we set $E=\sum_i E_i$ and $T=\sum_i T_i$. {\color{red}(What are $E$ and $T$ here?)}
We combine the upper experimental errors and the lower theory
errors separately in quadrature, treating the inputs as
uncorrelated. This gives one reference rate per group,
\begin{equation}
 U_{2\sigma}=E+2\sigma_{E,+}-\max(0,T-2\sigma_{T,-}),
 \qquad
 \sigma_{E,+}^2=\sum_i\sigma_{E_i,+}^2,\quad
 \sigma_{T,-}^2=\sum_i\sigma_{T_i,-}^2 .
 \label{eq:rare-b-diagnostic}
\end{equation}
This endpoint difference is a rate diagnostic with no assigned
confidence level. A constraint on a visible dark pion requires
a search in the relevant reconstructed mass window and an
efficiency appropriate to its decay length. 

\begin{table}[tbp]
 \centering
 \small
\caption{Experimental and SM branching fractions for the
selected primary two-body charm modes, in units of $10^{-4}$.
Experimental inputs are taken from Ref.~\cite{PDG2025B}.
The $K_S$ entries are obtained by multiplying the corresponding
$K^0$ branching fractions and their uncertainties by $1/2$.
Where the theory references quote several uncertainty
components, the upper and lower components are combined
separately in quadrature.}
 \label{tab:rare-b-visible-inputs}
 \begin{tabular}{llccl}
 \hline
 $B\to P$ group & Charm state & $\mathcal B_{\rm exp}$
  & $\mathcal B_{\rm SM}$ & SM source \\
 \hline
 $B^+\to K^+$ & $\bar D^0$
  & $3.64\pm0.15$ & $4.00^{+2.44}_{-1.89}$
  & \cite{Li:2008ts}, III \\
 & $\bar D^{*0}$
  & $4.19^{+0.31}_{-0.28}$ & $3.98^{+2.41}_{-1.87}$
  & \cite{Li:2008ts}, V \\
 & $D^0$
  & $0.0360\pm0.0024$ & $0.0289^{+0.0198}_{-0.0128}$
  & \cite{Zou:2009zza}, I \\
 & $D^{*0}$
  & $0.045\pm0.012$ & $0.0071^{+0.0077}_{-0.0054}$
  & \cite{Zou:2009zza}, III \\
 \hline
$B^0\to K_S$ & $\bar D^0$
 & $0.275\pm0.020$ & $0.110^{+0.050}_{-0.0465}$
 & \cite{Li:2008ts}, III \\
& $\bar D^{*0}$
 & $0.180\pm0.060$ & $0.120^{+0.055}_{-0.0465}$
 & \cite{Li:2008ts}, V \\
 \hline
 $B^+\to\pi^+$ & $\bar D^0$
  & $46.1\pm1.0$ & $51.1^{+29.85}_{-22.07}$
  & \cite{Li:2008ts}, III \\
 & $\bar D^{*0}$
  & $51.7\pm1.5$ & $50.4^{+29.76}_{-21.72}$
  & \cite{Li:2008ts}, V \\
 & $\bar D_1^0(2420)$
  & $15\pm6$ & $20\pm4$ & \cite{SharmaDhir2019} \\
 \hline
 $B^0\to\pi^0$ & $\bar D^0$
  & $2.67\pm0.09$ & $1.98^{+0.84}_{-0.91}$
  & \cite{Li:2008ts}, III \\
 & $\bar D^{*0}$
  & $2.20\pm0.60$ & $2.11^{+0.92}_{-0.93}$
  & \cite{Li:2008ts}, V \\
 \hline
 \end{tabular}
\end{table}

% top extoic decay

\begin{figure}[tbp]
 \centering
 \includegraphics[width=.44\linewidth]{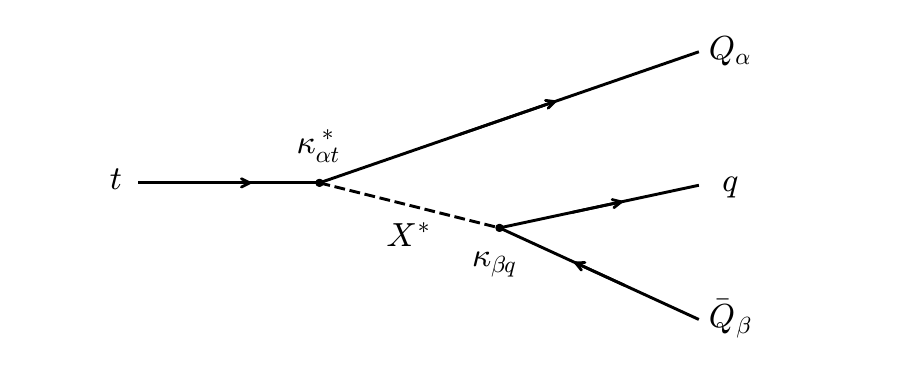}
 \caption{Tree-level Feynman diagram for the exotic decay
 $t\to qQ_\alpha\bar Q_\beta$, with $q=u,c$.
 The virtual scalar mediator, labelled $X^{*}$, connects
 the $t$--$Q_\alpha$ vertex to the $q\bar Q_\beta$ vertex.}
 \label{fig:exotic-top-tree}
\end{figure}

Exotic top-quark decays provide a complementary collider probe
of the up-type portal. We consider $pp\to t\bar t$ at
$\sqrt{s}=14\,\mathrm{TeV}$ with one exotic decay and one
SM decay to $bW$, following the topology used for the ALP search
in Ref.~\cite{Carmona:2022jid}. In our model, the exotic decay
is the three-body process $t\to qQ_\alpha\bar Q_\beta$ with
$q=u,c$, mediated by an off-shell scalar $X$
(Fig.~\ref{fig:exotic-top-tree}). The dark quark pair initiates
a dark shower that hadronizes into dark hadrons, including
dark pions with benchmark masses of $5$ and $10\,\mathrm{GeV}$.

For each flavour benchmark and dark pion mass, we generate
the reference sample with \textsc{MadGraph5\_aMC@NLO} at $m_X^{\rm ref}=1\,\mathrm{TeV}$ and $\kappa_0=1$. The ratio of the summed exotic signal cross
section to the inclusive $t\bar t$ cross section, evaluated
with the same production settings, gives the reference exotic
branching fraction for a fixed assignment of the exotic branch
when the partner branching fraction is taken as unity.
We invert the branching fraction relation below to obtain the
total reference exotic top quark decay width $\Gamma_{\rm BSM}^{\rm ref}$.

At each scan point $(m_X,c\tau_{\min})$, we infer $\kappa_0$
from the total width of the reference $\pi_{D_{1,2}}$ state
using the lifetime calculation of Sec.~\ref{sec:model}.
For $\kappa_0\leq1$, we rescale the reference width in the
heavy-mediator approximation,
\begin{equation}
 \Gamma_{\rm BSM}(m_X,\kappa_0)\simeq
 \Gamma_{\rm BSM}^{\rm ref}\,\kappa_0^4
 \left(\frac{m_X^{\rm ref}}{m_X}\right)^4,\qquad
 \mathcal B_{\rm BSM}=
 \frac{\Gamma_{\rm BSM}}{\Gamma(t\to bW)+\Gamma_{\rm BSM}} .
 \label{eq:exotic-top-rescale}
\end{equation}
We approximate the SM top quark width by $\Gamma(t\to bW)$.
% In this scan, points with $\kappa_0>1$ require a separate
% matrix-element calculation of the signal cross section.
For scan points with $\kappa_0>1$, we calculate $\mathcal B_{\rm BSM}$ directly with
\textsc{MadGraph5\_aMC@NLO} using the corresponding values of $m_X$ and $\kappa_0$.
Results for $\kappa_0>\sqrt{4\pi}$ are shown for illustration only. 

For a fixed charge assignment, the narrow-width approximation
gives $\sigma_{\rm sig}=\sigma_{t\bar t}\,\mathcal B_{\rm BSM}
\,\mathcal B(t\to bW)$, as in Eq.~(4.1) of
Ref.~\cite{Carmona:2022jid}. 
% The charge-conjugate assignment is not included
% in the projected signal yields.
The SM decay $t\to bW$ dominates the total top-quark
width, with a small contribution from exotic decays.
We use the inclusive $t\bar t$ cross section of
$985.7\,\mathrm{pb}$ at $\sqrt{s}=14\,\mathrm{TeV}$,
evaluated at NNLO+NNLL~\cite{LHCTopWG:ttbar}.
We estimate the selected yield as
$N_s^{(i)}=\mathcal L\,\sigma_{\rm sig}\,\epsilon_i$, where
$\epsilon_i$ is the simulated acceptance times selection efficiency for the
SVEJ, CSC or far-detector search.
For the acceptance calculation, the hard-process events
are generated for each mediator mass and flavour benchmark
and passed to \textsc{Pythia} for shower and hadronization,
with the corresponding dark pion lifetimes.
The resulting projected sensitivity is presented together with
the charm-mixing results.

%results
\begin{figure}[p]
 \centering
 \includegraphics[width=\linewidth,height=.79\textheight,keepaspectratio]{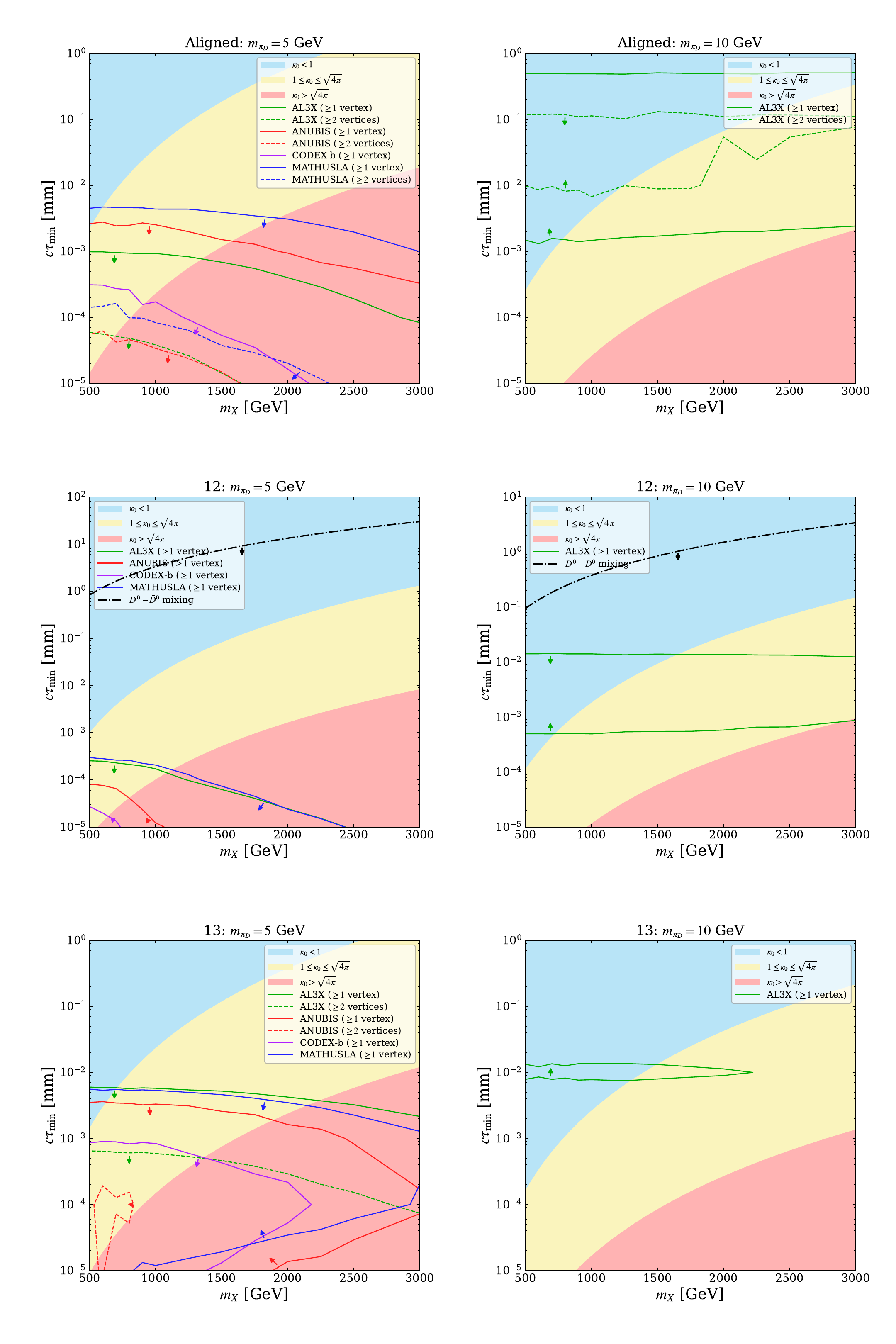}
\caption{Flavour constraints and projected far-detector
 sensitivity to exotic top-quark decays in $t\bar t$ events
 in the $(m_X,c\tau_{\min})$ plane.
 The left and right columns show $m_{\pi_D}=5$ and
 $10\,\mathrm{GeV}$, respectively. Solid and dashed detector
 curves mark $N_s=3$ for selections with at least one and at
 least two DVs, respectively. 
 The dash-dotted curves mark the charm-mixing bound. 
 Arrows point towards the regions that exceed the corresponding criteria. 
 The background colors indicate the ranges of $\kappa_0$.}
 \label{fig:exotic-flavour-comparison}
\end{figure}

Figure~\ref{fig:exotic-flavour-comparison} compares the flavour
constraints and projected far-detector sensitivity to exotic
top-quark decays for the Aligned, 12 and 13 benchmarks at
$m_{\pi_D}=5$ and $10\,\mathrm{GeV}$.
The $D^0$--$\bar D^0$ mixing bound applies only to Scenario~12,
and the projected far-detector reach for this benchmark lies
within the region excluded by $D^0$--$\bar D^0$ mixing.

For each $B$-decay channel, the reference contour is defined by
$\mathcal B(B\to P\pi_D)=U_{2\sigma}$, where $U_{2\sigma}$ is
given in Eq.~\eqref{eq:rare-b-diagnostic}.
At fixed $m_X$, the predicted rate exceeds this value at
lifetimes below the contour. 
For the selected off-diagonal dark pion state, none of the
kinematically open channels at $m_{\pi_D}=4$ and
$5\,\mathrm{GeV}$ reaches its corresponding reference rate
within the adopted coupling range $\kappa_0\leq\sqrt{4\pi}$
over the scanned mediator mass range
$0.5\,\mathrm{TeV}\leq m_X\leq10\,\mathrm{TeV}$
in any of the four benchmarks.
The corresponding reference contours for
$m_{\pi_D}=5\,\mathrm{GeV}$ lie below the lifetime range
displayed in Fig.~\ref{fig:exotic-flavour-comparison}.
At $m_{\pi_D}=10\,\mathrm{GeV}$, both kaon and pion channels
are kinematically closed. 

For exotic top quark decays, only the far-detector selections reach
$N_s=3$ over the sampled parameter points. The SVEJ 
and CSC selections remain below this threshold. In Scenario~23,
which is omitted from the combined figure, the far-detector
selections also remain below threshold at both simulated
dark pion masses.

\section{Conclusions}\label{sec:conclusion}

In this work, we have investigated the phenomenology of a
QCD-like dark sector motivated by asymmetric dark matter, in
which a heavy scalar mediator connects dark quarks to
right-handed up-type quarks. Unlike simplified scenarios
characterized by a common dark pion lifetime, a non-trivial
portal flavour structure gives rise to distinct decay modes
and lifetime hierarchies among the dark pions. These features,
together with the flavour dependence of the production
processes, motivate a systematic exploration of dark showers
at both the energy and intensity frontiers.

For the unflavoured scenarios, we find that QCD-driven mediator
pair production provides comparable sensitivity for the up-
and charm-quark portals. In contrast, direct dark-quark pair
production and associated production exhibit a pronounced
flavour dependence due to their dependence on the portal
couplings and the different parton luminosities of valence
and sea quarks. The EJ, displaced-shower and
far-detector searches probe complementary regions of the
dark pion lifetime parameter space, illustrating the importance
of exploiting signatures at different decay distances.

For the flavoured scenarios, the coexistence of dark pions
with different lifetimes substantially enriches the collider
phenomenology and can give rise to SVEJ signatures.
We develop dedicated SVEJ selections at
$\sqrt{s}=14~\mathrm{TeV}$, combining displacement-based
jet tagging with kinematic requirements involving the
missing transverse momentum, for signal samples classified
according to the presence or absence of top quarks at the
generator level, accounting for their distinct kinematic
properties and considering representative SM backgrounds. 
With an integrated luminosity of
$3000~\mathrm{fb}^{-1}$, the noTop selection can probe mediator
masses up to approximately $2.1~\mathrm{TeV}$ under the adopted
background assumptions and neglecting background normalization
uncertainties, while the Top selection provides an additional
probe of signals involving top quarks.
Displaced showers in the CMS endcap muon system extend the
sensitivity towards longer lifetimes, reaching mediator masses
of approximately $2.1~\mathrm{TeV}$ in the Aligned benchmark 
under the idealized background-free assumption.
Dedicated far detectors further extend the lifetime coverage,
with projected mediator mass reaches of up to approximately
$2.2~\mathrm{TeV}$ under idealized background-free conditions
and assuming unit vertex reconstruction efficiency.
In particular, the presence of several dark pion lifetimes
allows spatially separated detector systems to remain sensitive
to the same underlying portal parameters. 

The flavour observables provide complementary information on
the portal coupling structure. Among the benchmarks considered,
$D^0$--$\bar{D}^0$ mixing imposes stringent constraints on
Scenario~12, covering the projected far-detector sensitivity
to exotic top quark decays shown for this scenario. In contrast,
the leading contribution to charm mixing vanishes for the
Aligned, 13 and 23 benchmarks in the approximation adopted here. 
% Rare $B$-meson decays offer additional probes of the
% portal, particularly in the short-lifetime and large-coupling
% regions, although their sensitivity is restricted by
% kinematic thresholds and requires dedicated experimental
% studies for a quantitative interpretation. 
For the selected off-diagonal dark pion state, the predicted
rare $B$-meson decay rates remain below the adopted reference
rates within the scanned mass and coupling ranges.
Dedicated experimental studies are required to assess
the sensitivity to these decays.
Exotic top-quark decays provide another production mechanism for dark showers,
for which far detectors exhibit potential sensitivity in
selected flavour benchmarks.

Overall, our results demonstrate that the flavour structure
of a confining dark sector is essential for determining both
its collider signatures and its low-energy phenomenology.
Searches based on a single characteristic lifetime or a
single experimental signature may therefore overlook relevant
regions of the parameter space. The complementarity between
displaced signatures at colliders, dedicated far detectors
and precision flavour measurements provides a promising
strategy for exploring up-flavoured portal dark QCD.
The quantitative reach of these searches depends on the
modelling of dark hadronisation, dark pion decays,
detector response and the adopted background assumptions.
Future dedicated searches incorporating flavour-dependent
lifetime spectra and top-quark-associated event topologies
could further improve the sensitivity to this class of
strongly interacting dark sectors.

%%%%%%%%%%%%%%%%%%%%%%%%%%%%%%%%%%%%%%%%%%%%%
\section*{Acknowledgments}
%%%%%%%%%%%%%%%%%%%%%%%%%%%%%%%%%%%%%%%%%%%%%
We thank Sophie Renner, Pedro Schwaller, and Jackson Carl Burzynski for helpful discussions. C.T.L. and H.X.S. are supported by the National Natural Science Foundation of China (NNSFC) under grants No.~12335005, No.~12575118, and the Special funds for postdoctoral overseas recruitment, Ministry of Education of China.

\appendix

% Use \appendix only once in the manuscript.
\appendix

\section{Loop-induced dark pion decays}
\label{app:implementation-v2}
For a fixed dark pion $\pi_D$, the up-type current is indexed by
$i,j=1,2,3$, corresponding to $u,c,t$. We use the following
coefficients for both the tree-level and loop-induced widths:
\begin{equation}
\begin{aligned}
C_{ij}(\pi_D)&=
\begin{cases}
\kappa_{\alpha i}\kappa_{\beta j}^{*},
& \pi_D=\pi_D^{(\alpha,\beta)},\quad \alpha\ne\beta,\\
\displaystyle\sum_{\alpha=1}^{3}
\kappa_{\alpha i}\kappa_{\alpha j}^{*}(T^a)_{\alpha\alpha},
& \pi_D=\pi_D^a,\quad a=3,8,
\end{cases}\\
w_{ij}(\pi_D)&=
\begin{cases}
\tfrac12|C_{ij}(\pi_D)|^2,&\text{off-diagonal},\\
|C_{ij}(\pi_D)|^2,&\text{diagonal}.
\end{cases}
\end{aligned}
\end{equation} 
These coefficients are related to the right-handed
up-type current introduced in the rare $B$-meson decay
analysis by
\begin{equation}
(c_{uR})_{ij}=
\begin{cases}
-C_{ij}(\pi_D)/\sqrt{2},&\text{off-diagonal},\\
-C_{ij}(\pi_D),&\text{diagonal},
\end{cases}
\end{equation}
so that $w_{ij}(\pi_D)=|(c_{uR})_{ij}|^2$. 
We use the portal normalization of
Eq.~\eqref{eq:tree-combined}, where the width for a fixed
off-diagonal tree-level channel has a prefactor
proportional to $1/(32\pi)$.
At the masses considered, all two-body final states
containing an on-shell top quark are kinematically closed.

% The tree-level widths for $i,j\in\{1,2\}$ are given in
% Eq.~\eqref{eq:tree-combined}. At the masses considered, currents
% containing a top quark contribute through virtual top-quark
% channels. For the $t\bar t$ current, the retained gauge-boson
% widths are

% Diphoton and digluon channels

% For the diphoton and digluon channels, we retain only
% the direct top-quark triangle contribution
% \cite{Bauer:2020jbp}.
For the diphoton and digluon channels, we include
the direct triangle loop contributions from all three
up-type quarks~\cite{Bauer:2020jbp}.
% The corresponding partial widths are
% \begin{align}
% \Gamma(\pi_D\to\gamma\gamma)
% &=
% \frac{\alpha_{\rm em}^2 f_D^2m_{\pi_D}^3}
% {(4\pi)^3m_X^4}
% \frac{16}{9}\,
% w_{33}(\pi_D)|B_1(\tau_3)|^2,
% \label{eq:loop-gamma-gamma}\\
% \Gamma(\pi_D\to gg)
% &=
% \frac{2\alpha_s^2 f_D^2m_{\pi_D}^3}
% {(4\pi)^3m_X^4}
% w_{33}(\pi_D)|B_1(\tau_3)|^2.
% \label{eq:loop-gg}
% \end{align}
\begin{align}
\Gamma(\pi_D\to\gamma\gamma)
&=
\frac{\alpha_{\rm em}^2 f_D^2m_{\pi_D}^3}
{(4\pi)^3m_X^4}
\frac{16}{9}
\left|
\sum_{i=1}^{3}(c_{uR})_{ii}B_1(\tau_i)
\right|^2,
\label{eq:loop-gamma-gamma}\\
\Gamma(\pi_D\to gg)
&=
\frac{2\alpha_s^2 f_D^2m_{\pi_D}^3}
{(4\pi)^3m_X^4}
\left|
\sum_{i=1}^{3}(c_{uR})_{ii}B_1(\tau_i)
\right|^2.
\label{eq:loop-gg}
\end{align} 
Here $\alpha_{\rm em}$ and $\alpha_s$ are the
electromagnetic and strong couplings, respectively.
The loop function is defined for an internal quark
of mass $m_{q_i}$ by
\begin{equation}
B_1(\tau_i)=1-\tau_i[f(\tau_i)]^2,\qquad
\tau_i=\frac{4m_{q_i}^2}{m_{\pi_D}^2},
\end{equation}
with the analytic continuation
\begin{equation}
f(\tau_i)=
\begin{cases}
\displaystyle
\arcsin\!\left(\frac{1}{\sqrt{\tau_i}}\right),
&\tau_i\geq1,\\[6pt]
\displaystyle
\frac{\pi}{2}
+\frac{i}{2}
\ln\!\left(
\frac{1+\sqrt{1-\tau_i}}
{1-\sqrt{1-\tau_i}}
\right),
&0<\tau_i<1.
\end{cases}
\end{equation}
% In the numerical calculation, we neglect the up-
% and charm-quark masses in the loop functions,
% taking $B_1(\tau_1)=B_1(\tau_2)\simeq1$, while
% retaining the full top-quark mass dependence.
% At the benchmark masses,
% $\tau_3=4m_t^2/m_{\pi_D}^2>1$.

% Only the top term is retained in the displayed widths, with $\tau_3=4m_t^2/m_{\pi_D}^2>1$ in the mass range considered. The second branch is given for completeness and does not imply that light-quark loops have been included in the numerical calculation.
% The retained top-mediated bottom-quark width is written with
% $|C_{33}|^2$ in both branches, as the numerical implementation
% uses the same prefactor for diagonal and off-diagonal states:
% \begin{align}
% \Gamma(\pi_D\to b\bar b)={}&\frac{N_cf_D^2m_{\pi_D}m_b^2}{8\pi m_X^4}
% |w_{33}(\pi_D)|^2
% \sqrt{1-\frac{4m_b^2}{m_{\pi_D}^2}}\nonumber\\
% &\times\left(\frac{\alpha_{\rm em}}{2\pi}\right)^2
% \left[
% \frac{3m_t^2}{4\sin^2\theta_W m_W^2}
% \ln\!\left(\frac{\Lambda^2}{m_t^2}\right)
% \right]^2.
% \end{align}

% Electroweak-induced down-type quark channels
The electroweak operator mixing responsible for the rare
$B$-meson decays discussed in the main text also induces
dark pion decays into down-type quarks.
% At leading-logarithmic order, we adopt the same
% operator-mixing structure as in Eq.~\eqref{eq:rare-b-coeff}, but use
% the mediator-scale matching prescription:
At leading-logarithmic order, we use the same operator
mixing and mediator-scale matching as in
Eq.~\eqref{eq:rare-b-coeff}.
\begin{equation}
(c_{dL})_{kl}
=
L_X\sum_{r,s=1}^{3}
V_{rk}^{*}m_{u_r}(c_{uR})_{rs}
m_{u_s}V_{sl},
\label{eq:loop-down-coeff}
\end{equation}
where
\begin{equation}
L_X=
\frac{1}{16\pi^2v^2}
\ln\!\left(\frac{\Lambda^2}{m_t^2}\right),
\qquad \Lambda=m_X.
\end{equation}
Here $V$ is the CKM matrix, $v$ is the electroweak
vacuum expectation value, $r,s$ label the internal
up-type quarks $u,c,t$, and $k,l$ label the external
down-type quarks $d,s,b$. 

Integrating out the scalar mediator at $\mu=m_X$ generates
an operator coupling the dark quark current to the
right-handed up-type quark current, as in Appendix~A of
Ref.~\cite{Carmona:2021seb}.
In the electroweak running, we retain the leading-logarithmic
contribution to the left-handed down-type quark current
given in Eq.~\eqref{eq:loop-down-coeff}.
For simplicity, we neglect the induced Higgs-current
contribution~\cite{Bauer:2020jbp}, corresponding to
setting $c_H=0$ in the decay-width calculation.
The associated contributions to flavour-diagonal
fermion couplings, including charged-lepton couplings,
are therefore not included.
This truncation may affect the lifetimes of dark pions
with strongly suppressed decay widths.
% SM Yukawa interactions mix this operator into the product
% of the dark-quark and Higgs currents.
% After projecting the dark-quark current onto a single dark
% pion, the leading-logarithmic evolution from $m_X$ to $m_t$
% gives the coefficient $c_H$ below.
% \begin{equation}
% c_H=
% 6L_X\sum_{r=1}^{3}
% m_{u_r}^{2}(c_{uR})_{rr}.
% \label{eq:loop-higgs-coeff}
% \end{equation}
% This contribution enters flavour-diagonal
% down-type quark final states.
% The effective coefficient relevant for the decay
% $\pi_D\to d_k\bar d_l$ is therefore
% \begin{equation}
% \mathcal C^d_{kl}
% =(c_{dL})_{kl}-\delta_{kl}c_H.
% \label{eq:loop-effective-down-coeff}
% \end{equation}

Using the same normalization and kinematic factors
as in Eq.~\eqref{eq:tree-combined}, the corresponding
two-body partial decay width is
\begin{align}
\Gamma(\pi_D\to d_k\bar d_l)
={}&
\frac{N_cf_D^2m_{\pi_D}}{16\pi m_X^4}
|(c_{dL})_{kl}|^2
\nonumber\\
&\times
\left[
m_{d_k}^2+m_{d_l}^2
-\frac{(m_{d_k}^2-m_{d_l}^2)^2}{m_{\pi_D}^2}
\right]
\nonumber\\
&\times
\sqrt{
\left[1-\frac{(m_{d_k}+m_{d_l})^2}{m_{\pi_D}^2}\right]
\left[1-\frac{(m_{d_k}-m_{d_l})^2}{m_{\pi_D}^2}\right]
}.
\label{eq:loop-down-width}
\end{align}
Finite electroweak matching terms are neglected
in this leading-logarithmic approximation.

% Top-mediated bottom-quark channel

For the isolated $t\bar t$ contribution to $b\bar b$,
Eq.~\eqref{eq:loop-down-width} reduces to
\begin{align}
\left.\Gamma(\pi_D\to b\bar b)\right|_{t\bar t}
={}&
\frac{N_cf_D^2m_{\pi_D}m_b^2}{8\pi m_X^4}
w_{33}(\pi_D)
\sqrt{1-\frac{4m_b^2}{m_{\pi_D}^2}}
\nonumber\\
&\times
\left[
% \left(
% \frac{3m_t^2}{8\pi^2v^2}
% -\frac{|V_{tb}|^2m_t^2}{16\pi^2v^2}
% \right)
\frac{|V_{tb}|^2m_t^2}{16\pi^2v^2}
\ln\!\left(\frac{\Lambda^2}{m_t^2}\right)
\right]^2.
\label{eq:loop-bb-width}
\end{align}
In the $c_H=0$ approximation, the direct $t\bar t$ contributions
to $d\bar d$ and $s\bar s$ are CKM- and light-quark-mass suppressed
and have a negligible effect on the lifetimes at the two benchmark
masses.

Electroweak running generates a left-handed
down-type current from a right-handed
$t\bar u_j$ current, with $u_j=u,c$.
The two Yukawa insertions supply a factor
$m_tm_{u_j}$ at amplitude level
\cite{Carmona:2021seb}.
For a single current orientation, the
leading-logarithmic contribution to the width is
\begin{align}
\left.
\Gamma(\pi_D\to d_k\bar d_l)
\right|_{t\bar u_j}
={}&
\frac{N_cf_D^2m_{\pi_D}}{16\pi m_X^4}
w_{3j}(\pi_D)(m_{d_k}^2+m_{d_l}^2)
\nonumber\\
&\times
\left|
\frac{m_tm_{u_j}}{16\pi^2v^2}
V_{tk}^{*}V_{jl}
\ln\!\left(\frac{\Lambda^2}{m_t^2}\right)
\right|^2
\nonumber\\
&\times
\left[
1-
\frac{(m_{d_k}^2-m_{d_l}^2)^2}
{(m_{d_k}^2+m_{d_l}^2)m_{\pi_D}^2}
\right]
\nonumber\\
&\times
\sqrt{
\left[1-\frac{(m_{d_k}+m_{d_l})^2}{m_{\pi_D}^2}\right]
\left[1-\frac{(m_{d_k}-m_{d_l})^2}{m_{\pi_D}^2}\right]
}.
\label{eq:loop-top-light-width}
\end{align} 
The reverse orientations $u_j\bar t$ involve
$w_{j3}(\pi_D)$ and the CKM combination
$V_{jk}^{*}V_{tl}$ for the ordered final state
$d_k\bar d_l$.
For a fixed initial dark pion, the combined
contribution from the top-light currents to
the induced coefficient is
\begin{equation}
(c_{dL}^{tq})_{kl}
=
L_X m_t \sum_{j=1}^{2} m_{u_j}
\big[
(c_{uR})_{3j} V_{tk}^{*} V_{jl}
+(c_{uR})_{j3} V_{jk}^{*} V_{tl}
\big].
\label{eq:loop-top-light-coeff}
\end{equation}
All current contributions to the same ordered
final state are added coherently before squaring
the amplitude.
In particular, both $t\bar c$ and $c\bar t$
can contribute to $s\bar s$ when the corresponding
coefficients are nonzero for the same initial dark pion.
The numerical calculation uses the general
expression in Eq.~\eqref{eq:loop-down-width},
which incorporates the interference between
the retained current contributions.

% Threshold prescription and total width

In the numerical calculation, we include all ordered
down-type quark pairs satisfying the kinematic
threshold conditions.
To approximate open-bottom hadron production,
we require $m_{\pi_D}>m_B$ for final states
containing a single bottom quark or antiquark
and $m_{\pi_D}>2m_B$ for the $b\bar b$ final state.
We use $m_B=5.279\,\mathrm{GeV}$ for this
threshold prescription and $m_b=4.2\,\mathrm{GeV}$
in the quark-level phase space.
Under this prescription, single-bottom channels
are included at $m_{\pi_D}=10\,\mathrm{GeV}$,
while the $b\bar b$ channel is excluded at both
$m_{\pi_D}=5$ and $10\,\mathrm{GeV}$.

The lifetime calculation is restricted to the specified
two-body decay channels.
Four-body decays mediated by an off-shell top quark
and an off-shell $W$ boson are omitted, given their
restricted phase space and virtual-propagator suppression.
This approximation is subject to additional uncertainties
for dark pions whose two-body decay widths are strongly
flavour suppressed. 

For each dark pion, the total width within the adopted
approximation is obtained by summing over the retained
two-body final states,
\begin{align}
\Gamma_{\rm tot}(\pi_D)
={}&
\sum_{i,j=1}^{2}
\Gamma_{\rm tree}(\pi_D\to u_i\bar u_j)
\nonumber\\
&+
\sum_{k,l=1}^{3}
\Gamma(\pi_D\to d_k\bar d_l)
\nonumber\\
&+
\Gamma(\pi_D\to\gamma\gamma)
+\Gamma(\pi_D\to gg).
\label{eq:total-dark-pion-width}
\end{align}
The tree-level decay widths are given in
Eq.~\eqref{eq:tree-combined}, and each partial
decay width is included only when the corresponding
threshold conditions are satisfied.
%The proper decay length is then obtained from $c\tau_{\pi_D}=\hbar c/\Gamma_{\rm tot}(\pi_D)$.

% \section{Parameter space mapping and validity of the narrow width approximation}
\section{Parameter space mapping and prompt dark pion decays}
\label{appendix:prompt dark pion decays} 

\begin{figure}[tbp]
  \centering
  \includegraphics[width=0.96\textwidth]{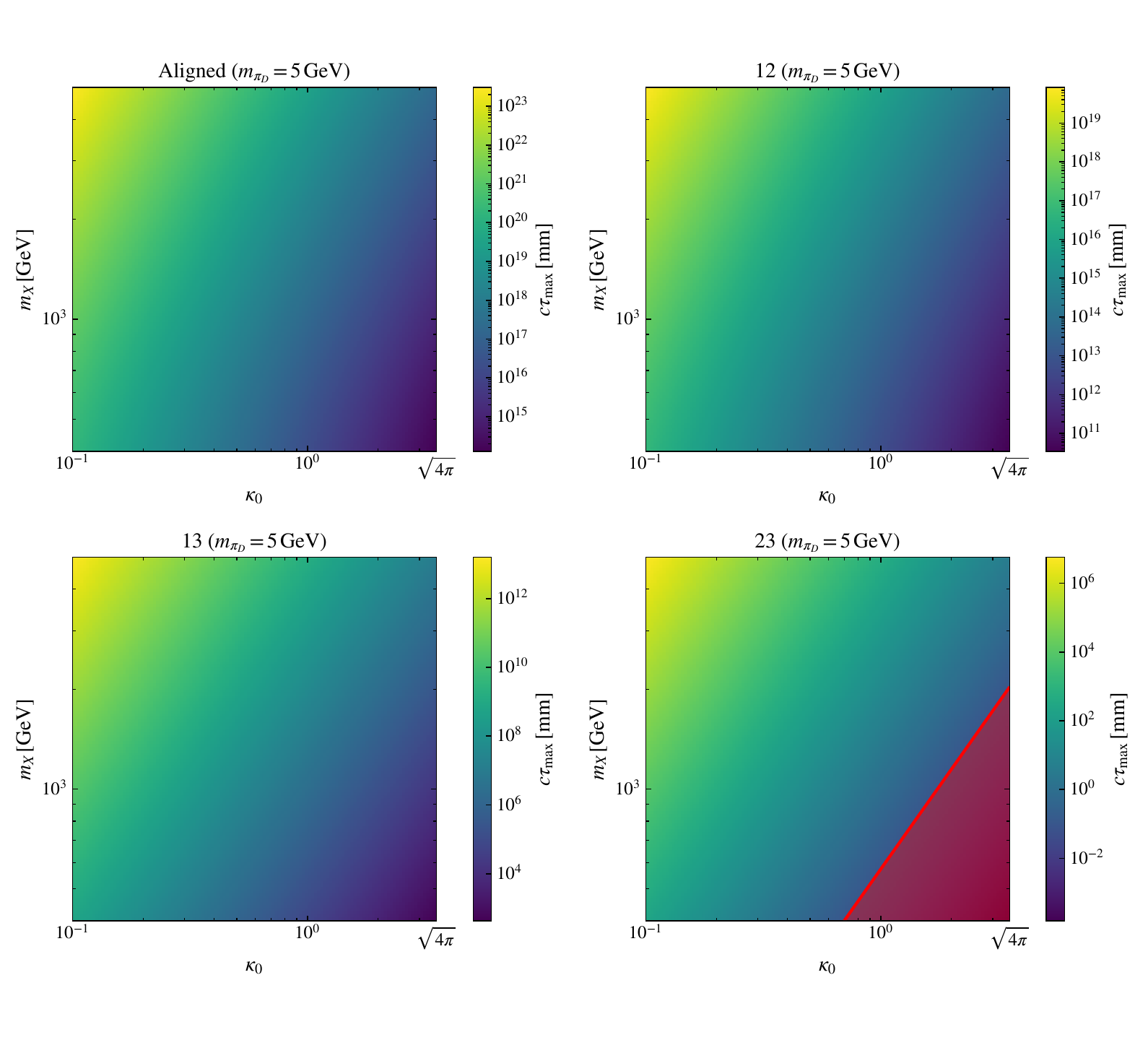}
\caption{
    Heatmaps of the maximum dark pion proper decay length,
    $c\tau_{\max}$ [mm], in the $(m_X,\kappa_0)$ plane
    for $m_{\pi_D}=5$~GeV.
    The panels show the Aligned, ``12'', ``13'', and ``23''
    scenarios from top-left to bottom-right.
    In scenario~23, the solid red contour indicates
    $c\tau_{\max}=0.1$~mm, while the shaded region
    corresponds to the parameter space where all dark
    pions satisfy the prompt decay criterion
    ($c\tau_{\max}<0.1$~mm).
}
\label{fig:mx_kappa_mpi5}
\end{figure}

\begin{figure}[tbp]
  \centering
  \includegraphics[width=0.96\textwidth]{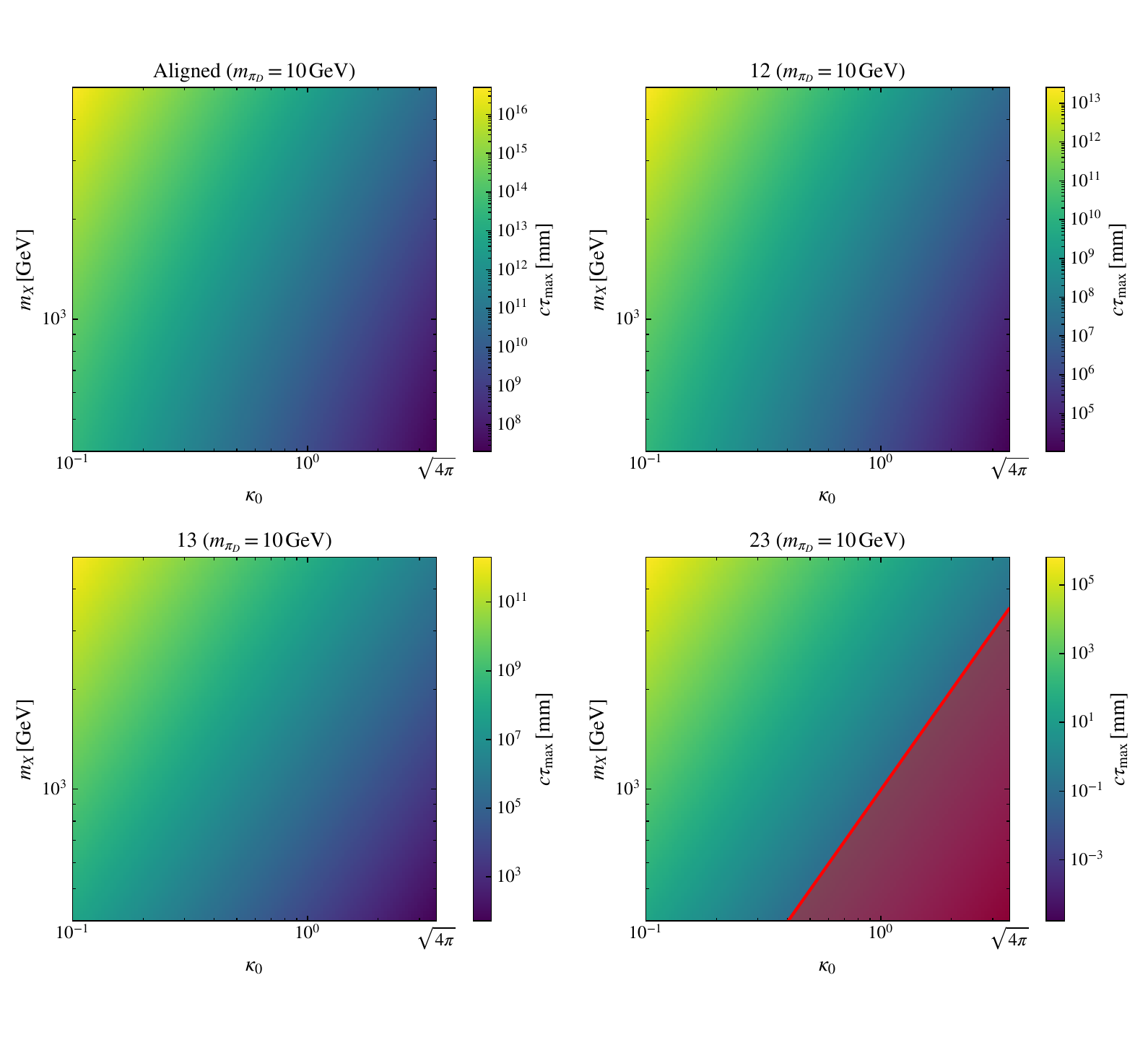}
\caption{
    Same as Fig.~\ref{fig:mx_kappa_mpi5}, but for $m_{\pi_D}=10$~GeV.
}
  \label{fig:mx_kappa_mpi10}
\end{figure}

To bridge the phenomenological signatures with the
fundamental theory, we map the maximum proper dark pion 
decay length, $c\tau_{\max}$, to the parameter space
defined by the mediator mass $m_X$ and the overall
coupling strength $\kappa_0$.
Figures~\ref{fig:mx_kappa_mpi5} and
\ref{fig:mx_kappa_mpi10} illustrate these mappings for
$m_{\pi_D}=5$ and $10$~GeV, respectively, across the
four flavoured scenarios (Aligned, ``12'', ``13'',
and ``23'').
The dark pion decay lengths are calculated from their
total decay widths, including the $m_X$ dependence
of the loop-induced contributions.

The maximum proper decay length $c\tau_{\max}$ is used
to identify the parameter region in which all dark
pion species satisfy the adopted prompt decay criterion.
The solid red contour marks the boundary
$c\tau_{\max}=0.1$~mm, and the shaded region corresponds
to $c\tau_{\max}<0.1$~mm. 
For both dark pion masses, only scenario~23 exhibits
a region in which all dark pions satisfy the prompt
decay criterion within the plotted parameter range.
This region occurs at sufficiently large $\kappa_0$
and small $m_X$.
In contrast, the Aligned, ``12'', and ``13'' scenarios
retain at least one dark pion species with a proper
decay length exceeding $0.1$~mm throughout the
plotted parameter range.

As a consistency check, the maximum dark pion
width-to-mass ratios over the sampled parameter range
($400\leq m_X/\mathrm{GeV}\leq5000$ and
$0.1\leq\kappa_0\leq\sqrt{4\pi}$)
are found to be $1.47\times10^{-8}$ and
$6.50\times10^{-8}$ for $m_{\pi_D}=5$ and $10$~GeV,
respectively, supporting the narrow-width approximation
even at large portal couplings.

% --- Figure for m_pi = 10 GeV ---

% % NWA of Xv
% For the scalar mediator $X$, the corresponding
% tree-level width-to-mass ratio is approximately
% \begin{equation}
%   \frac{\Gamma_X}{m_X}
%   \simeq
%   \frac{\operatorname{Tr}(\kappa^\dagger\kappa)}
%        {16\pi},
% \end{equation}
% neglecting final-state quark masses.
% This ratio remains below $0.07$ for $\kappa_0\leq1$
% in all four flavoured benchmarks.
% At larger couplings, the narrow-width approximation
% for the mediator is not guaranteed.

\section{Emerging-jet selections and validation}
\label{appendix:EJ_validation}

\subsection{Unflavoured EJ selection and validation of tagging observables}
\label{appendix:EJ_selection_validation}

This appendix describes our implementation of the
model-agnostic unflavoured EJ selection in the
$138~\mathrm{fb}^{-1}$ CMS search at
$\sqrt{s}=13~\mathrm{TeV}$~\cite{CMS:2024gxp}.
We validate the tagging observables using mediator pair
production in the CMS unflavoured $d$-quark benchmark.
The validation uses \texttt{PYTHIA~8.240} and the
corresponding dark-sector parameters.
These samples are distinct from the $u$- and $c$-quark
portal samples used for the sensitivity calculations
in the main text.

In our simulation, jets are reconstructed with a radius
parameter of $0.4$.
Analysis jets must satisfy $p_T>100~\mathrm{GeV}$
and $|\eta|<2.0$.
Charged particles with $p_T>1~\mathrm{GeV}$ and
$r_{\mathrm{prod}}<600~\mathrm{mm}$ are retained as
track candidates before the tracking efficiency
prescription is applied.
Here, $r_{\mathrm{prod}}$ denotes the transverse
production radius measured from the beam axis.
The retained tracks are associated with jets within
$\Delta R<0.4$ and must satisfy the tag-dependent
requirement $|d_z|<d_z^{\max}$.
At least four analysis jets must contain an associated
track.
We further require that more than 10\% of the tracks
associated with the selected jets satisfy
$|d_z|<0.01~\mathrm{cm}$.
This requirement follows the CMS strategy for suppressing
events with a poorly reconstructed primary vertex (PV).

We approximate the trigger selection by
$H_T>1050~\mathrm{GeV}$.
Here, $H_T$ is the scalar sum of the transverse momenta
of the reconstructed jets retained in the event.
All five offline selection sets impose a higher
threshold on the same quantity. 

The unflavoured EJ tag uses two observables constructed
from the tracks associated with each jet.
The first is their median unsigned transverse impact
parameter,
\begin{equation}
  \langle IP_{2D}\rangle
  =
  \operatorname{median}_{k\in\mathcal{T}_j}
  |d_{xy,k}|,
  \label{eq:ej_ip2d}
\end{equation}
where $\mathcal{T}_j$ denotes the associated track collection.
This observable corresponds to $\langle d_{xy}\rangle$
in Ref.~\cite{CMS:2024gxp} and characterizes the typical
transverse displacement of the jet-associated tracks.

The second observable, $\alpha_{3D}$, measures the fraction
of the scalar track $p_T$ sum carried by tracks compatible
with the PV,
\begin{equation}
  \alpha_{3D}
  =
  \frac{\sum_{D_N<D_N^{\max}}p_T^{\mathrm{track}}}
       {\sum p_T^{\mathrm{track}}}.
  \label{eq:ej_alpha_138}
\end{equation}
Both sums run over $\mathcal{T}_j$, with the numerator
restricted to tracks satisfying $D_N<D_N^{\max}$.
The displacement pseudo-significance is defined as
\begin{equation}
  D_N
  =
  \sqrt{
    \left(\frac{d_z}{0.01~\mathrm{cm}}\right)^2
    +
    \left(\frac{d_{xy}}{\sigma(d_{xy})}\right)^2
  },
  \label{eq:ej_DN}
\end{equation}
where $d_z$ and $d_{xy}$ are the longitudinal and
transverse impact parameters relative to the PV.
The quantity $\sigma(d_{xy})$ denotes the uncertainty
in the transverse impact parameter.
All tracks entering these observables satisfy the
tag-dependent requirement $|d_z|<d_z^{\max}$.
EJ candidates are identified by requiring a large
$\langle IP_{2D}\rangle$ and a small $\alpha_{3D}$.

We adopt the five sets of EJ tagging criteria in
Table~3 of Ref.~\cite{CMS:2024gxp}, denoted by
\texttt{u-tag 1} through \texttt{u-tag 5}.
The first three tags all impose the requirement
$\alpha_{3D}<0.25$.
Their respective values of $d_z^{\max}$ are
$(0.5,1.0,5.0)~\mathrm{cm}$, and their values of
$D_N^{\max}$ are $(4,8,8)$.
The corresponding lower thresholds on
$\langle IP_{2D}\rangle$ are
$(10^{-1.6},10^{-1.4},10^{-1.2})~\mathrm{cm}$.
The last two tags both require $|d_z|<5.0~\mathrm{cm}$,
use $D_N^{\max}=12$, and impose $\alpha_{3D}<0.15$.
Their lower thresholds on $\langle IP_{2D}\rangle$
are $10^{-1.2}~\mathrm{cm}$ for \texttt{u-tag 4}
and $10^{-1.0}~\mathrm{cm}$ for \texttt{u-tag 5}. 

These tags are paired with the five event selection
sets in Table~6 of Ref.~\cite{CMS:2024gxp}.
Each \texttt{u-set} uses the correspondingly numbered
\texttt{u-tag}.
At least two of the four leading analysis jets must
pass the assigned tag.
The first three sets all require
$H_T>1600~\mathrm{GeV}$.
For jets ordered by decreasing $p_T$, \texttt{u-set 1}
requires $p_T>(275,250,250,150)~\mathrm{GeV}$.
The corresponding thresholds are
$(200,200,150,150)~\mathrm{GeV}$ for \texttt{u-set 2}
and $(200,150,100,100)~\mathrm{GeV}$ for \texttt{u-set 3}.
The last two sets retain the jet $p_T$ thresholds
of \texttt{u-set 3}.
They require $H_T>1500~\mathrm{GeV}$ for
\texttt{u-set 4} and $H_T>1200~\mathrm{GeV}$
for \texttt{u-set 5}.
The prefix \texttt{u} denotes the unflavoured selection
and is independent of the SM quark flavour of the portal.

To validate the tagging observables, we compare our
simulated signal distributions with those in Fig.~2
of Ref.~\cite{CMS:2024gxp}.
The comparison uses $m_{X}=1600~\mathrm{GeV}$,
$m_{\pi_D}=10~\mathrm{GeV}$, and the same dark pion
proper decay lengths as the CMS benchmarks.
Events must satisfy $H_T>1200~\mathrm{GeV}$ and
contain at least four jets with
$p_T>100~\mathrm{GeV}$ and $|\eta|<2.0$.
We use $D_N^{\max}=4$ when calculating the
$\alpha_{3D}$ distribution for this comparison.

\begin{figure}[tbp]
  \centering
  \includegraphics[width=0.95\linewidth]
  {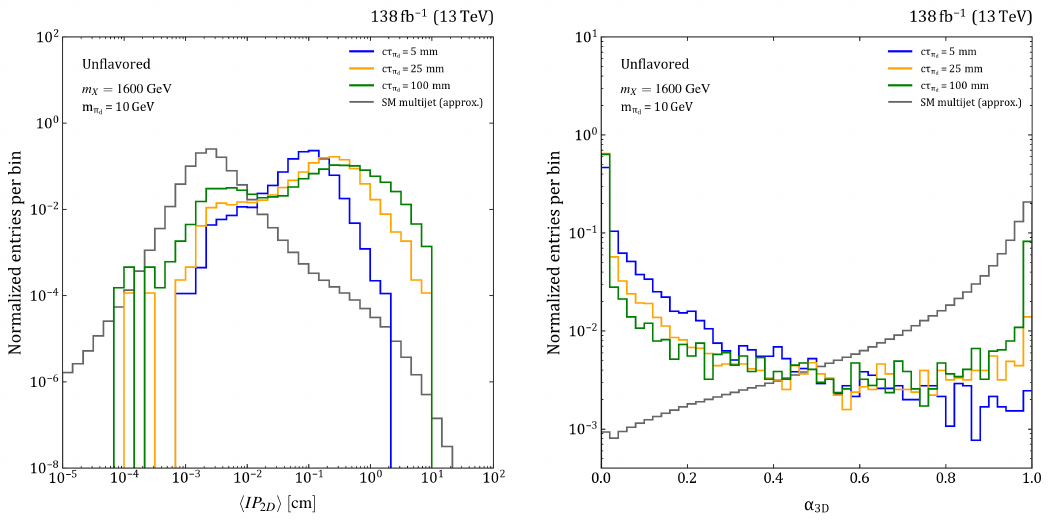}
  \caption{
    Normalized jet-level distributions of
    $\langle IP_{2D}\rangle$ (left) and
    $\alpha_{3D}$ with $D_N^{\max}=4$ (right)
    for the CMS unflavoured $d$-quark benchmarks.
    The masses are $m_{X}=1600~\mathrm{GeV}$
    and $m_{\pi_D}=10~\mathrm{GeV}$.
    Our results using the $R$ tracking prescription
    are compared with the CMS signal distributions
    in Fig.~2 of Ref.~\cite{CMS:2024gxp}.
    Events satisfy $H_T>1200~\mathrm{GeV}$ and
    contain at least four jets with
    $p_T>100~\mathrm{GeV}$ and $|\eta|<2.0$.
    Each distribution is normalized to unity.
  }
  \label{fig:ej_variables_validation}
\end{figure}

Figure~\ref{fig:ej_variables_validation} shows the
jet-level distributions obtained with the $R$
tracking prescription.
Each distribution is normalized to unity, allowing
a comparison of its shape with the CMS prediction.
Our results reproduce the overall shapes of both
tagging observables.
The absolute selection efficiencies are examined
separately in Appendix~\ref{appendix:EJ_tracking},
where the $R$ and $\mathrm{It}_5$ prescriptions
are compared. 

\subsection{Displaced-track reconstruction and cutflow validation}
\label{appendix:EJ_tracking}

The reconstruction efficiency for displaced tracks affects
both jet--track association and the observables used for
EJ tagging.
Following Ref.~\cite{Carrasco:2023loy}, we compare the
$R$ and $\mathrm{It}_5$ tracking prescriptions.
% The $\mathrm{It}_5$ prescription uses a radial efficiency
% parametrization based on the CMS Iteration~5 tracking
% efficiency curve~{\color{red}\cite{?}}.
The $\mathrm{It}_5$ prescription uses a radial efficiency
parametrization based on the cumulative tracking efficiency
through Iteration~5 shown in Fig.~12 of
Ref.~\cite{CMS:2014pgm}.
The $R$ prescription assigns
$\epsilon_{\mathrm{trk}}=1$ to tracks produced at
$r_{\mathrm{prod}}<102~\mathrm{mm}$ and
$\epsilon_{\mathrm{trk}}=0$ otherwise.
All other simulation and selection settings are identical
for the two prescriptions.

% We compare the cumulative selection efficiencies with
% Additional Table~1 of Ref.~\cite{CMS:2024gxp}.
% The comparison uses the CMS unflavoured $d$-quark
% benchmark with $m_{X}=1600~\mathrm{GeV}$ and
% $m_{\pi_D}=10~\mathrm{GeV}$.
% We apply \texttt{u-set 4} at
% $c\tau_{\pi_D}=25$ and $45~\mathrm{mm}$.
% Table~\ref{tab:app_ej_2403_cutflow} compares the cumulative
% signal efficiencies for the unflavoured \texttt{u-set 4} and
% flavour-aligned \texttt{a-set 3} benchmarks. For the latter,
% we compare our $R$ recast with the $\kappa_0=0.58$ signal
% column of HEPData v2, \texttt{Table-aux\_3}
% (\href{https://doi.org/10.17182/hepdata.147271.v2/t62}
% {DOI: 10.17182/hepdata.147271.v2/t62

Table~\ref{tab:app_ej_2403_cutflow} compares our cumulative
signal selection efficiencies with the CMS reference values
for the unflavoured \texttt{u-set 4} and flavour-aligned
\texttt{a-set 3} benchmarks at $m_X=1600~\mathrm{GeV}$
and $m_{\pi_D}=10~\mathrm{GeV}$.
For the unflavoured $d$-quark benchmark, we compare
both tracking prescriptions with Additional Table~1 of
Ref.~\cite{CMS:2024gxp} at $c\tau_{\pi_D}=25$ and
$45~\mathrm{mm}$.
For the flavour-aligned benchmark, we compare the $R$ recast
with the $\kappa_0=0.58$ signal column of HEPData v2,
\texttt{Table-aux\_3}
(\href{https://doi.org/10.17182/hepdata.147271.v2/t62}
{DOI: 10.17182/hepdata.147271.v2/t62}).

% Table~\ref{tab:app_ej_2403_cutflow} lists the CMS
% reference values and our results for both prescriptions.
% All efficiencies are cumulative and normalized to the
% number of generated events.

% The CMS cutflow includes separate vertex-quality and
% $p_T^{\mathrm{miss}}$ event-quality requirements.
% Our cutflow does not provide separate efficiencies for
% these two steps, which are indicated by dashes.
% These differences in the reported steps, together with
% the simplified trigger treatment, limit comparisons
% at individual stages.

\begin{table}[tbp]
  \centering
  \small
  \begingroup
  \renewcommand{\arraystretch}{1.2}
  \setlength{\tabcolsep}{3pt}
  \caption{
    Cumulative signal selection efficiencies at $\sqrt{s}=13~\mathrm{TeV}$
    for $m_X=1600~\mathrm{GeV}$ and $m_{\pi_D}=10~\mathrm{GeV}$.
    The unflavoured CMS values are from Additional Table~1
    of Ref.~\cite{CMS:2024gxp}, and the flavour-aligned CMS values
    are from HEPData v2, \texttt{Table-aux\_3}.
    All efficiencies are normalized to the generated event count.
    For \texttt{a-set 3}, the recast includes $\bar{\tau}_{2/1}>0.5$
    at the jet--track association stage, while CMS includes it with
    the {\color{blue}EJ} candidate requirements.
  }
  \label{tab:app_ej_2403_cutflow}

   % \begin{tabular}{@{}lcccccccc@{}}
   \begin{tabular}{@{}lcccccc@{\hspace{12pt}}cc@{}}
    \hline
    & \multicolumn{6}{c}{Unflavoured \texttt{u-set 4}}
    & \multicolumn{2}{c}{Flavour-aligned \texttt{a-set 3}} \\
    \cline{2-7}\cline{8-9}
    \multirow{2}{*}{Cut level}
    & \multicolumn{3}{c}{$c\tau_{\pi_D}=25~\mathrm{mm}$}
    & \multicolumn{3}{c}{$c\tau_{\pi_D}=45~\mathrm{mm}$}
    & \multicolumn{2}{c}{$\kappa_0=0.58$} \\
    \cline{2-4}\cline{5-7}\cline{8-9}
    & CMS & $R$ & $\mathrm{It}_5$ & CMS & $R$ & $\mathrm{It}_5$
    & CMS & $R$ \\
    \hline
    All events
    & 1.000 & 1.0000 & 1.0000 & 1.000 & 1.0000 & 1.0000 & 1.000000 & 1.0000 \\
    Pass $H_T$ trigger
    & 0.997 & 0.9884 & 0.9884 & 0.997 & 0.9884 & 0.9884 & 0.998058 & 0.9927 \\
    Four jets with $p_T>100~\mathrm{GeV}$
    & 0.901 & 0.9390 & 0.9390 & 0.884 & 0.9390 & 0.9390 & 0.892883 & 0.9166 \\
    Additional $H_T$ requirement
    & 0.895 & 0.9102 & 0.9102 & 0.876 & 0.9102 & 0.9102 & 0.883156 & 0.9147 \\
    Four jets with associated tracks
    & 0.836 & 0.8776 & 0.8993 & 0.803 & 0.8226 & 0.8964 & 0.685070 & 0.7549 \\
    Additional jet $p_T$ requirements
    & 0.836 & 0.8776 & 0.8993 & 0.803 & 0.8226 & 0.8964 & 0.464431 & 0.6097 \\
    At least one EJ
    & 0.728 & 0.7710 & 0.8502 & 0.712 & 0.7273 & 0.8551 & 0.240895 & 0.3270 \\
    At least two EJs
    & 0.395 & 0.3860 & 0.5267 & 0.420 & 0.3673 & 0.5556 & 0.050538 & 0.0654 \\
    \hline
  \end{tabular}
  \endgroup
\end{table}

%The two prescriptions give identical efficiencies before track association because they use the same event and jet selection.
The predictions of two prescriptions differ once track association and
EJ tagging are applied.
After requiring at least two EJs, the CMS efficiencies
are $0.395$ and $0.420$ for
$c\tau_{\pi_D}=25$ and $45~\mathrm{mm}$, respectively.
The corresponding $R$ efficiencies are $0.3860$
and $0.3673$, giving relative differences of
approximately $-2.3\%$ and $-12.5\%$.
The $\mathrm{It}_5$ efficiencies are $0.5267$
and $0.5556$, giving relative differences of
approximately $+33.3\%$ and $+32.3\%$.
All relative differences are evaluated with respect
to the corresponding CMS efficiency. 
For both benchmarks, $R$ therefore reproduces the
final CMS selection efficiency more closely than
$\mathrm{It}_5$.
Together with the tagging-variable distributions in
Appendix~\ref{appendix:EJ_selection_validation},
this comparison supports our use of $R$ for the
unflavoured EJ recast.
The observed level of agreement applies to the tested
$d$-quark benchmarks and does not define a uniform
acceptance uncertainty over the full parameter scan.

For the flavour-aligned benchmark, the $R$ recast differs from
the HEPData reference by less than $4\%$ through the additional
$H_T$ requirement. The efficiency is $10.2\%$ higher at the
reported jet--track association stage and $31.3\%$ higher after
the additional jet $p_T$ requirements. The different placement
of $\bar{\tau}_{2/1}>0.5$ in the two cutflows affects these
intermediate comparisons. At the stages requiring at least one
and at least two tagged EJs, the recast efficiencies are
$35.7\%$ and $29.4\%$ higher than the corresponding HEPData
values, respectively. 

% \subsection{Choice of lifetime coordinate for the flavoured EJ analysis}
\subsection{Choice of lifetime coordinate for the flavoured
dark-shower analysis}
\label{appendix:flavoured_ej_lifetime}

The analyses of flavoured dark QCD scenario in the main text
use the shortest dark pion proper decay length,
$c\tau_{\min}$, to parameterize the lifetime scan.
For comparison, we consider mediator pair production in the
Aligned up-type portal benchmark at $m_{\pi_D}=5$ and $10~\mathrm{GeV}$,
using the longest proper decay length, $c\tau_{\max}$, as in the CMS
flavour-aligned analysis~\cite{CMS:2024gxp}. For each benchmark
at fixed $m_X$, the relative proper decay lengths of the dark pion species are fixed.
The two coordinates are related by
\begin{equation}
  c\tau_{\max}=\rho\,c\tau_{\min},
  \qquad
  \rho\equiv\frac{c\tau_{\max}}{c\tau_{\min}}.
  \label{eq:app_flavoured_lifetime_mapping}
\end{equation}
The ratio $\rho$ is evaluated for each mediator mass and
dark pion mass. At a fixed physical point, both coordinates describe
the same set of species lifetimes and give the same acceptance
for a given event selection.

For the $c\tau_{\max}$ scans at $\sqrt{s}=13~\mathrm{TeV}$, we use
the same $R$ recast setup as for the flavour-aligned cutflow
in Table~\ref{tab:app_ej_2403_cutflow}. We apply the CMS
model-agnostic flavour-aligned EJ selection to the Aligned
up-type portal samples~\cite{CMS:2024gxp}. The tagger uses the displaced-track
multiplicity and jet girth. Tracks associated with the jet satisfy
$p_{\mathrm{T}}>1~\mathrm{GeV}$, $|d_z|<0.5~\mathrm{cm}$,
and $\Delta R<0.8$. EJ candidates must also satisfy
$\bar{\tau}_{2/1}>0.5$ to reduce misidentification from nearby
jets. We use the four \texttt{a-tag} working points and five
\texttt{a-set} event selections specified in Tables~4 and~6 of
Ref.~\cite{CMS:2024gxp}.

The central background yields from Table~10 of
Ref.~\cite{CMS:2024gxp} are
\begin{equation}
  \bigl(N_b^1,\ldots,N_b^5\bigr)_{138}
  = (8.8,\;1.67,\;1.97,\;2.30,\;10.2)
  \label{eq:app_flavoured_ej_bkg}
\end{equation}
for \texttt{a-set 1} through \texttt{a-set 5} at
$138~\mathrm{fb}^{-1}$. For the luminosity-only projection
to $3000~\mathrm{fb}^{-1}$, we hold the signal acceptances fixed
and scale the background yields by $3000/138$. We obtain the
$Z_{\max}=1.96$ contours using Eq.~\eqref{eq:ej_significance}. 

\begin{figure}[tbp]
  \centering
  \includegraphics[width=\linewidth]{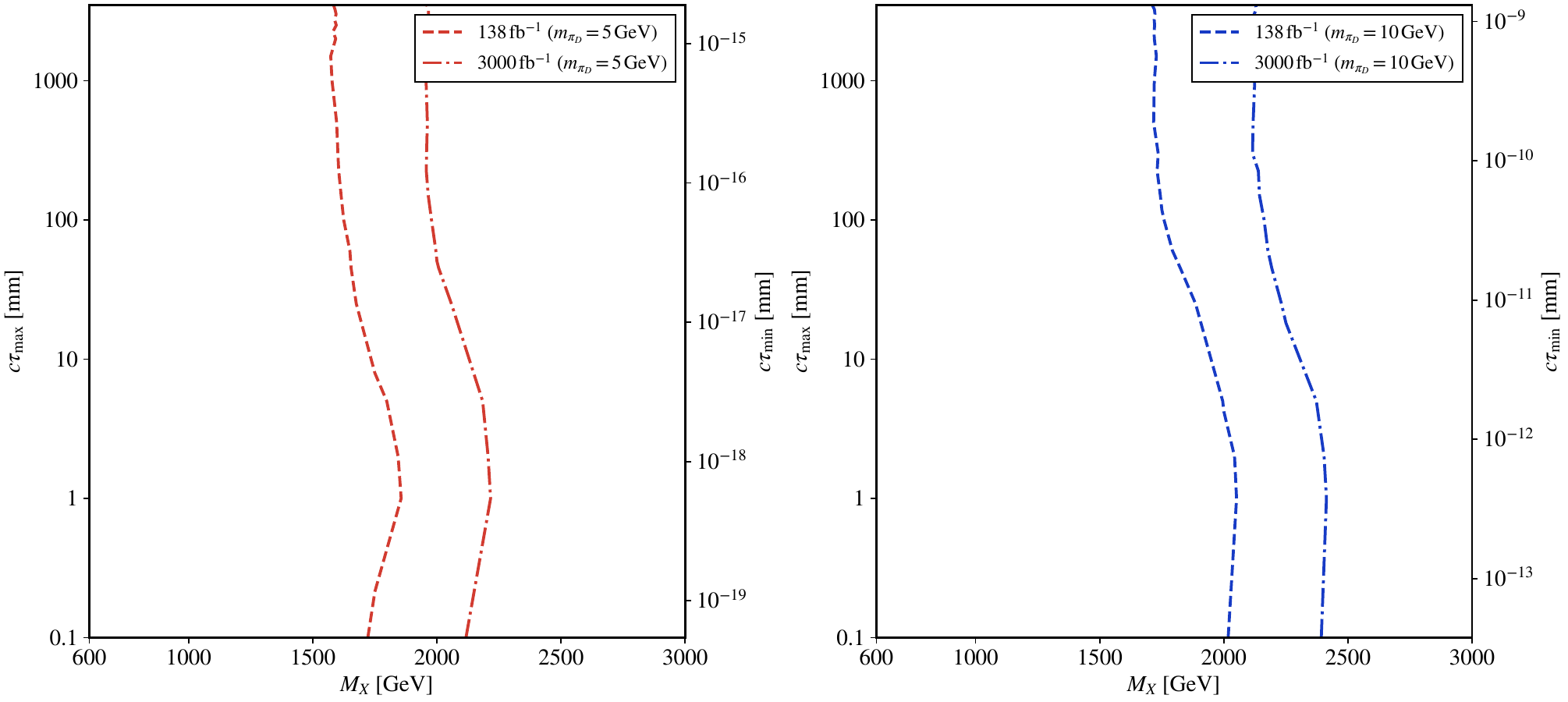}
  \caption{EJ sensitivity contours at $Z_{\max}=1.96$ for mediator
    pair production in the Aligned up-type portal benchmark at
    $\sqrt{s}=13~\mathrm{TeV}$. The left and right panels show
    $m_{\pi_D}=5$ and $10~\mathrm{GeV}$, respectively, using the CMS
    flavour-aligned selection. 
    In each panel, the left vertical axis gives 
    $c\tau_{\max}$, while the right vertical axis illustrates 
    the corresponding $c\tau_{\min}$ values at $m_X=1000\,\mathrm{GeV}$ 
    using Eq.~\eqref{eq:app_flavoured_lifetime_mapping}.
    The dashed and dash-dotted curves correspond to
    $138$ and $3000~\mathrm{fb}^{-1}$, respectively.}
  \label{fig:flavoured_ej_ctaumax}
\end{figure}

% The secondary axes in Fig.~\ref{fig:flavoured_ej_ctaumax}
% allow comparison with the $13~\mathrm{TeV}$ Aligned contours in
% the upper panels of Fig.~\ref{fig:ej_flavoured_aligned12}.
% The hierarchy between $c\tau_{\max}$ and $c\tau_{\min}$ is
% larger at $m_{\pi_D}=5~\mathrm{GeV}$. Over the displayed
% $c\tau_{\max}$ range, the corresponding $c\tau_{\min}$ values
% for this mass lie below $0.1~\mathrm{mm}$, the lower boundary
% of the main-text plots. For $m_{\pi_D}=10~\mathrm{GeV}$,
% the upper end of the converted range overlaps with the lower
% end of the main-text range. 
The secondary axes in Fig.~\ref{fig:flavoured_ej_ctaumax}
illustrate the conversion to $c\tau_{\min}$ at
$m_X=1000~\mathrm{GeV}$ and facilitate comparison
with corresponding results in the main text.
The hierarchy between $c\tau_{\max}$ and $c\tau_{\min}$
is larger at $m_{\pi_D}=5~\mathrm{GeV}$.
For both dark pion masses, the corresponding
$c\tau_{\min}$ values over the displayed
$c\tau_{\max}$ range lie below $0.1~\mathrm{mm}$,
the lower boundary of the main-text plots.
% The smallest inferred values of $c\tau_{\min}$
% also lie outside the narrow-width regime of the
% dark pions. The corresponding results are retained
% for phenomenological comparison.
% The EJ selections also differ:
% this appendix uses \texttt{a-tag}/\texttt{a-set}, while the
% main text uses \texttt{u-tag}/\texttt{u-set}.

At small $c\tau_{\min}$, decays of the shortest-lived
species tend to occur closer to the PV
at a given boost, reducing their contribution to
the displaced-track multiplicity.
The longer-lived species can still contribute to EJ tagging.
In the main text, we instead parameterize the
lifetime scan by $c\tau_{\min}$ to explore the regime
in which even the shortest-lived species can produce
displaced decays, while retaining the full lifetime hierarchy.
For the $13~\mathrm{TeV}$ analysis, we adopt the
\texttt{u-tag}/\texttt{u-set} strategy to provide
a common reference sensitivity to the displaced
visible component across the flavour benchmarks.
The choice of $c\tau_{\min}$ also provides a common
lifetime coordinate for comparing the complementary
sensitivities of the tracker, CSC, and far-detector searches.

\section{Supplementary figures for the collider analysis}
\label{appendix:collider_supplementary_figures}

\begin{figure}[tbp]
  \centering
  \includegraphics[width=0.60\linewidth]{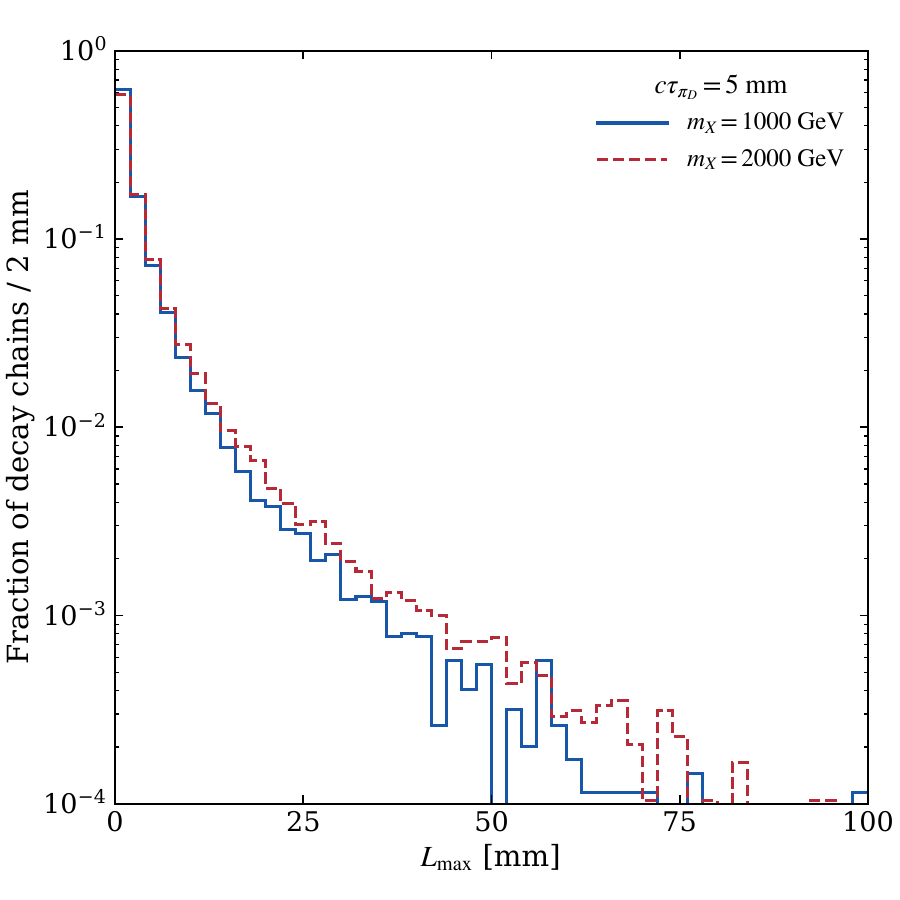}
  \caption{Distribution of the maximum three-dimensional distance
    $L_{\max}$ between the dark pion decay vertex and the decay
    vertices of its weakly decaying $D$-meson descendants.
    Each distribution is normalized to the number of
    dark pion decay chains containing at least one
    weak $D$-meson decay.
    The solid blue and dashed red histograms correspond to
    $m_X=1000$ and $2000~\mathrm{GeV}$, respectively, with
    $m_{\pi_D}=5~\mathrm{GeV}$ and
    $c\tau_{\pi_D}=5~\mathrm{mm}$ in both cases.}
  \label{fig:dist}
\end{figure}

% unflavoured c-quark portal
Figure~\ref{fig:dist} shows the distribution of $L_{\max}$ for
the two charm-quark portal benchmarks discussed in
Sec.~\ref{sec:simulation} with representative benchmarks: 
$m_X=1000$ and $2000~\mathrm{GeV}$,
$m_{\pi_D}=5~\mathrm{GeV}$, and
$c\tau_{\pi_D}=5~\mathrm{mm}$. Compared with the $u$-quark portal, 
the $c$-quark portal features additional displaced vertices (DVs)
arising from the weak decays of SM charm hadrons
produced in dark pion decay chains.
To quantify this additional displacement, we define
$L_{\max}$ as the maximum three-dimensional distance
between the dark pion decay vertex and the decay
vertices of its weakly decaying $D$-meson descendants
within the same decay chain. 
%Figure~\ref{fig:dist} shows the distribution of $L_{\max}$ for representative benchmarks with $m_X=1000$ and $2000~\mathrm{GeV}$, $m_{\pi_D}=5~\mathrm{GeV}$, and $c\tau_{\pi_D}=5~\mathrm{mm}$.
The distributions are concentrated at small distances,
with approximately $80\%$ of the selected decay chains
lying within the range $0$--$4~\mathrm{mm}$,
and fall rapidly at larger distances.
These results indicate that, for the benchmarks
considered, the decay vertices of the $D$-meson
descendants are generally located close to the
corresponding dark pion decay vertices.
The additional displacement is expected to have
a limited impact on the geometrical acceptance
of the CSC and far-detector searches, given their
macroscopic detector dimensions.

%EJ 14TeV HT pT met distributions

\begin{figure}[tbp]
  \centering
  \includegraphics[width=0.92\linewidth,height=0.73\textheight,keepaspectratio]
    {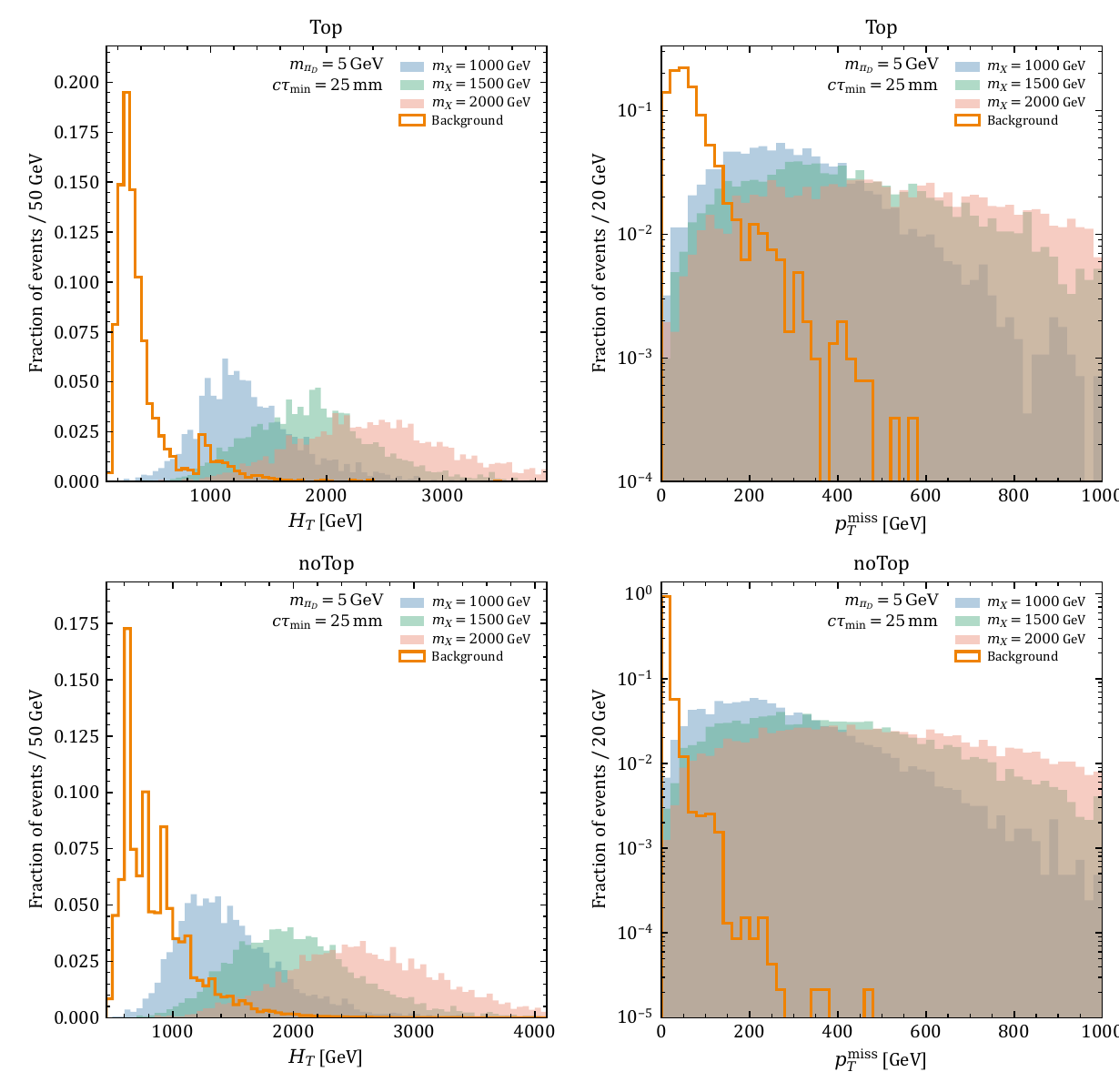}
  \caption{Signal and background distributions of $H_T$ (left)
    and $p_T^{\mathrm{miss}}$ (right) at $\sqrt{s}=14~\mathrm{TeV}$.
    The upper and lower rows show the Top and noTop channels,
    respectively. The signal samples have $m_X=1000$, $1500$,
    and $2000~\mathrm{GeV}$ at $m_{\pi_D}=5~\mathrm{GeV}$ and
    $c\tau_{\min}=25~\mathrm{mm}$.}
  \label{fig:flavoured_ej_ht_met_14tev}
\end{figure}

\begin{figure}[tbp]
  \centering
  \includegraphics[width=0.90\linewidth,height=0.73\textheight,keepaspectratio]
    {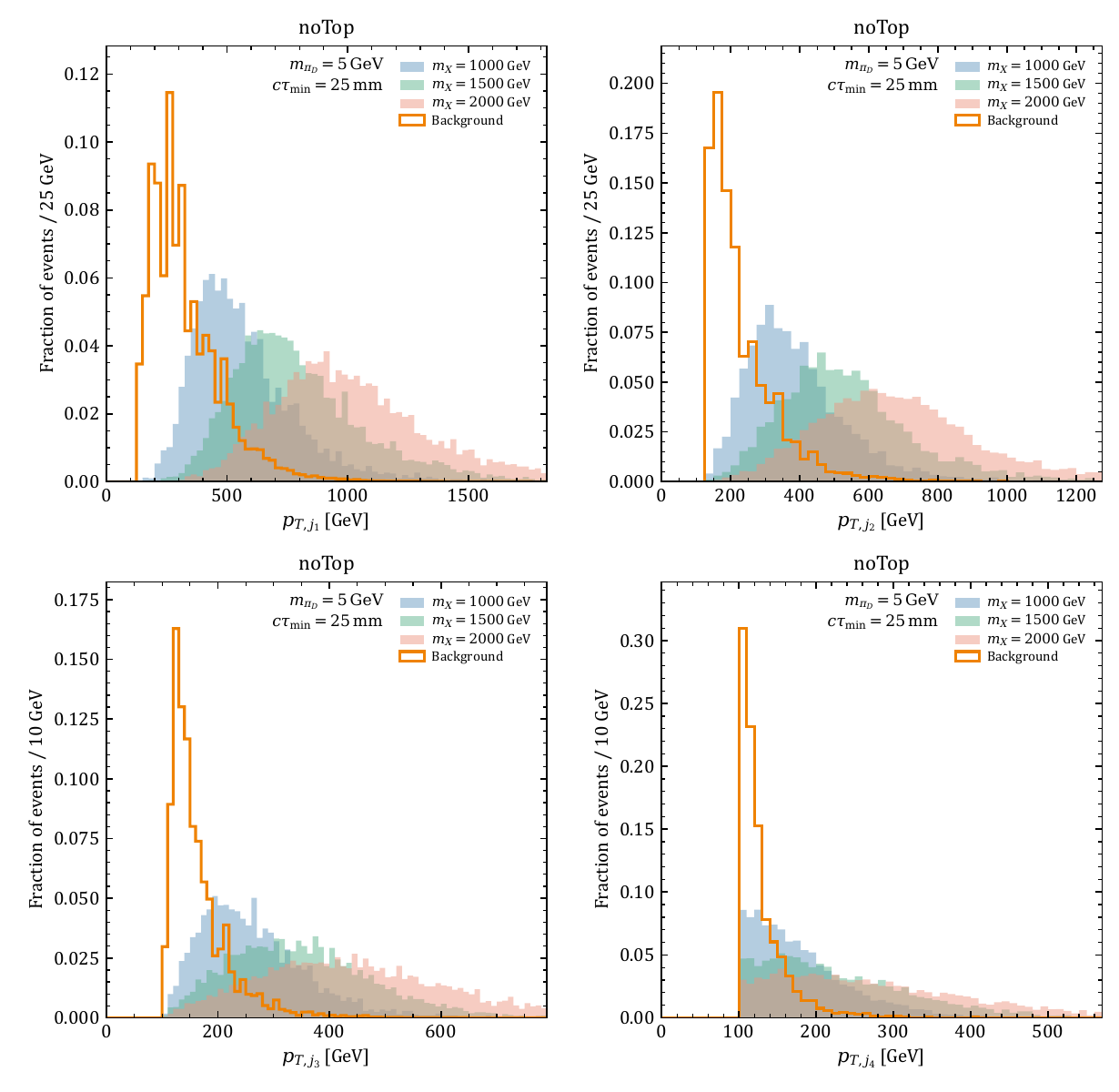}
  \caption{$p_T$ distributions of the four leading
    analysis jets in the noTop channel at $\sqrt{s}=14~\mathrm{TeV}$.
    Jets are ordered by decreasing $p_T$. The signal samples have
    $m_X=1000$, $1500$, and $2000~\mathrm{GeV}$ at
    $m_{\pi_D}=5~\mathrm{GeV}$ and $c\tau_{\min}=25~\mathrm{mm}$.}
  \label{fig:flavoured_ej_jetpt_noTop_14tev}
\end{figure}

\begin{figure}[tbp]
  \centering
  \includegraphics[width=0.90\linewidth,height=0.73\textheight,keepaspectratio]
    {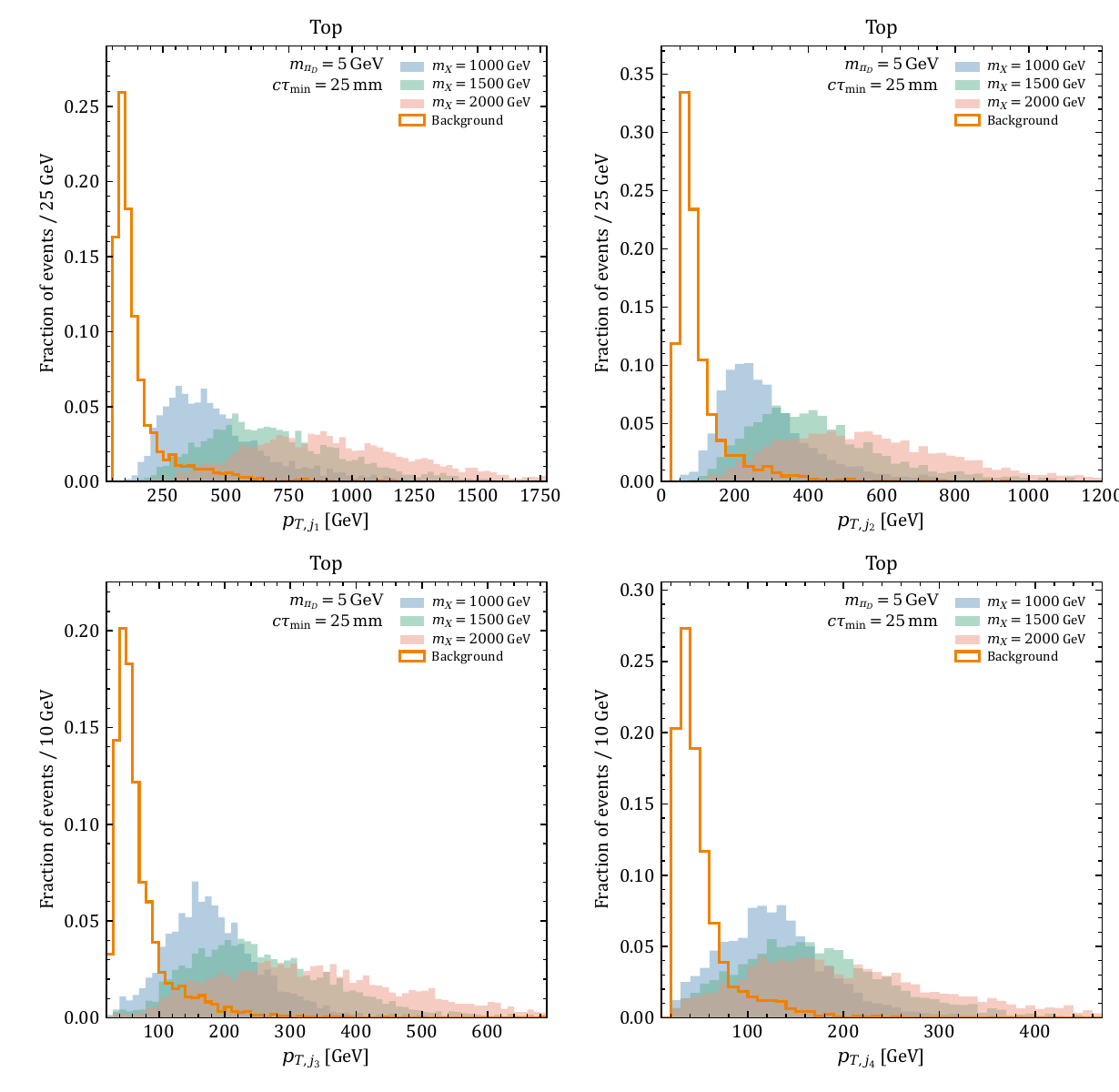}
  \caption{$p_T$ distributions of the four leading
    analysis jets in the Top channel at $\sqrt{s}=14~\mathrm{TeV}$.
    Jets are ordered by decreasing $p_T$. The signal samples have
    $m_X=1000$, $1500$, and $2000~\mathrm{GeV}$ at
    $m_{\pi_D}=5~\mathrm{GeV}$ and $c\tau_{\min}=25~\mathrm{mm}$.}
  \label{fig:flavoured_ej_jetpt_top_14tev}
\end{figure}

Figures~\ref{fig:flavoured_ej_ht_met_14tev},
\ref{fig:flavoured_ej_jetpt_noTop_14tev}, and
\ref{fig:flavoured_ej_jetpt_top_14tev} show the distributions used
to define the kinematic selection sets in
Table~\ref{tab:selection-sets}. We compare the simulated signal
and SM backgrounds in the Top and noTop channels.
All signal samples shown have $m_{\pi_D}=5~\mathrm{GeV}$ and
$c\tau_{\min}=25~\mathrm{mm}$. The $H_T$, $p_T^{\mathrm{miss}}$,
and noTop jet $p_T$ panels show $m_X=1000$, $1500$, and
$2000~\mathrm{GeV}$. The Top jet $p_T$ panels also include
$m_X=2500~\mathrm{GeV}$.

%flavorResults EJ mpi10

\begin{figure}[tbp]
   \centering
  % % 第一行：Aligned+12
  % \begin{subfigure}[b]{0.485\textwidth}
  %   \centering
  %   \includegraphics[width=\textwidth]{EJ-Aligned-mpi10.pdf}
  % \end{subfigure}
  % \hfill
  % \begin{subfigure}[b]{0.485\textwidth}
  %   \centering
  %   \includegraphics[width=\textwidth]{EJ-12-mpi10.pdf}
  % \end{subfigure}
  % \\[1em]
  % % \vspace{-15pt} % 缩短行间距
  % % 第二行：13+23
  % \begin{subfigure}[b]{0.485\textwidth}
  %   \centering
  %   \includegraphics[width=\textwidth]{EJ-13-mpi10.pdf}
  % \end{subfigure}
  % \hfill
  % \begin{subfigure}[b]{0.485\textwidth}
  %   \centering
  %   \includegraphics[width=\textwidth]{EJ-23-mpi10.pdf}
  % \end{subfigure}
   \includegraphics[width=\linewidth,height=0.8\textheight,keepaspectratio]%
    {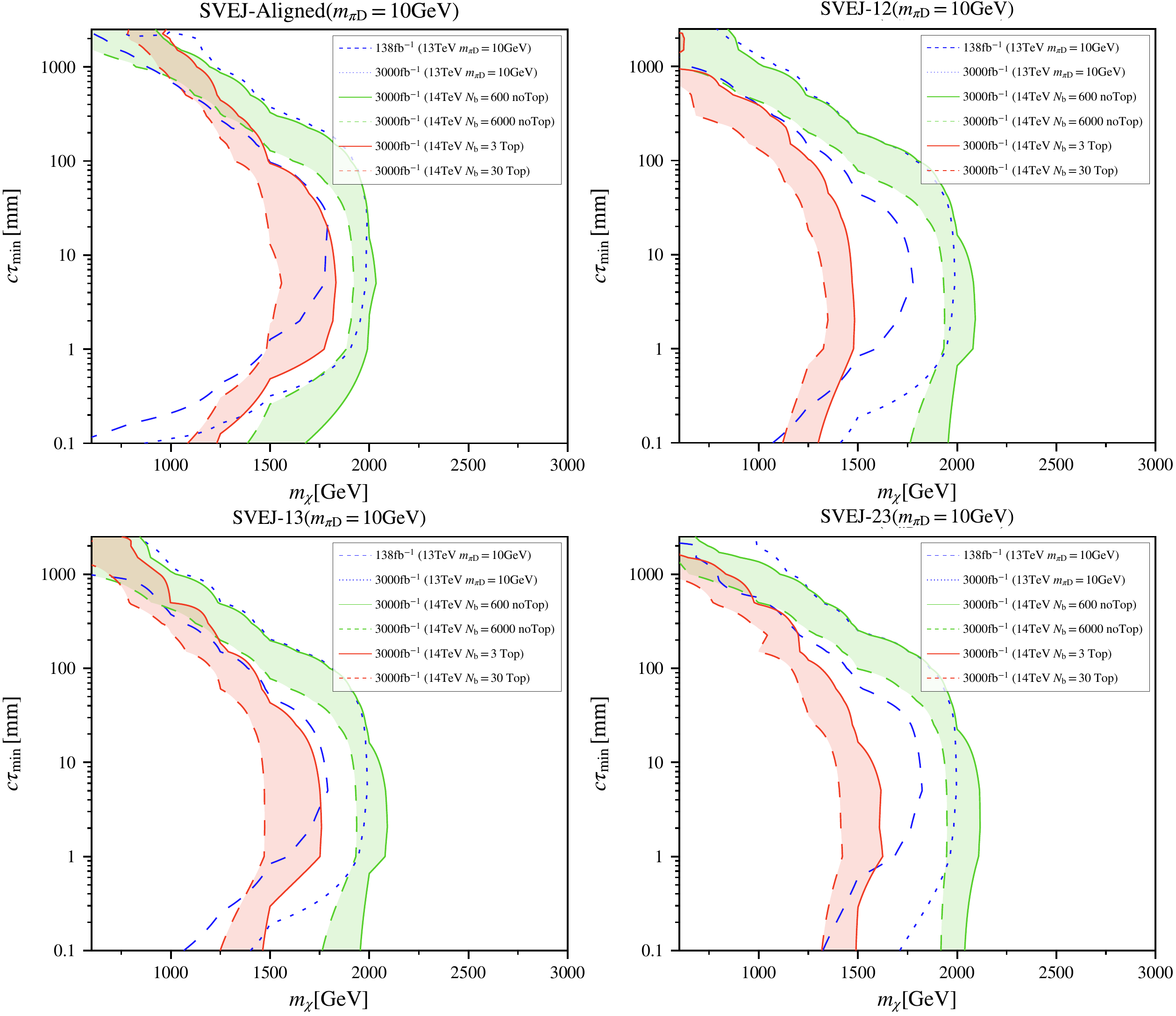}
  
\caption{SVEJ sensitivity to mediator pair production at
    $Z_{\max}=1.96$ for $m_{\pi_D}=10~\mathrm{GeV}$.
    The panel ordering, colors, luminosities, and background
    benchmarks follow Fig.~\ref{fig:ej_flavoured_mpi5}.}
  \label{fig:ej_flavoured_mpi10}
\end{figure}

Figure~\ref{fig:ej_flavoured_mpi10} complements the
$m_{\pi_D}=5~\mathrm{GeV}$ results in
Fig.~\ref{fig:ej_flavoured_mpi5}. We apply the same EJ selections,
luminosities, and background benchmarks for $m_{\pi_D}=10~\mathrm{GeV}$. The change in $m_{\pi_D}$ affects the contour shapes, while the maximum mediator
mass reach remains similar for the two masses considered.

\end{document}